\documentclass[a4paper,11pt]{article}

\usepackage[dvipsnames]{xcolor}
\usepackage{graphicx,color}
\usepackage{jheppub} 
\usepackage{enumitem}
\usepackage{braket}
\usepackage{slashed}
\usepackage[utf8]{inputenc}
\usepackage{hyperref}
\usepackage{float}
\usepackage{caption}
\usepackage{subcaption}
\usepackage{appendix}
\usepackage{makecell}
\usepackage{multirow}
\usepackage{epsfig}
\usepackage{amsmath,amssymb}
\usepackage[normalem]{ulem}
\usepackage{tikz}
\usetikzlibrary{shapes.geometric, arrows}

\hypersetup{
	colorlinks=true,
	citecolor=black,
	filecolor=black,
	linkcolor=blue,
	urlcolor=blue
}

\definecolor{AWG}{RGB}{212,175,55} 
\definecolor{JMLB}{RGB}{4, 55, 242}

\newcommand{\MP}{M_{\rm P}}

\title{Flattened Axion Monodromy Inflation in the Large Volume Scenario}

\author[a,b]{Michele~Cicoli,}
\author[c]{Francesco~Cominelli,}
\author[d]{Alexander~Westphal}

\affiliation[a]{\footnotesize Dipartimento di Fisica e Astronomia, Universit\`a di Bologna, via Irnerio 46, 40126 Bologna, Italy}

\affiliation[b]{\footnotesize INFN, Sezione di Bologna, viale Berti Pichat 6/2, 40127 Bologna, Italy}

\affiliation[c]{\footnotesize Centro de Análise Matemática, Geometria e Sistemas Dinâmicos, Departamento de Matemática, Instituto Superior Técnico, Universidade de Lisboa, Av. Rovisco Pais 1, 1049-001 Lisbon, Portugal}

\affiliation[d]{\footnotesize Deutsches Elektronen-Synchrotron DESY, Notkestr. 85, 22607 Hamburg, Germany}

\emailAdd{michele.cicoli@unibo.it}
\emailAdd{francesco.cominelli@tecnico.ulisboa.pt}
\emailAdd{alexander.westphal@desy.de}

\abstract{We embed axion monodromy inflation in the type IIB Large Volume Scenario which provides a mechanism to stabilise all K\"ahler moduli. We derive the backreaction of the K\"ahler moduli on the inflationary dynamics, showing that it causes a flattening of the linear inflaton potential. We analyse the effect of this flattening on CMB observables, finding a considerable reduction of the tensor-to-scalar ratio from $r\simeq 0.07$ to $r\simeq 0.047$ for $n_s\simeq 0.965$, close to the allowed $2\sigma$ region. We check our results numerically for different uplifting contributions, and show with a scan over the underlying UV parameters that this prediction is robust. Successful moduli stabilisation and flattening improve the theoretical robustness of axion monodromy inflation and its accordance with current observational bounds.}

\preprint{DESY-26-190}

\begin{document} 
\maketitle
\flushbottom

\section{Introduction}

An early epoch of cosmological inflation, driving about 50-60 e-folds of quasi-exponential accelerated expansion of the very early universe, remains one of the best candidates to address various initial condition problems of the hot Big Bang~\cite{Guth:1980zm,Linde:1981mu,Albrecht:1982wi}. At the same time, inflationary vacuum quantum fluctuations provide a mechanism for generating phase-coherent primordial curvature perturbations as seeds of structure formation~\cite{Mukhanov:1981xt,Hawking:1982cz,Starobinsky:1982ee,Guth:1982ec,Bardeen:1983qw} which have been tested by various combinations of CMB, LSS and type Ia supernovae data~\cite{Planck:2018jri,BICEP:2021xfz,DESI:2025zgx}.

In its simplest version, inflation is driven by the quasi-constant positive vacuum energy from a real scalar field undergoing slow-roll in a positive scalar potential satisfying the conditions of slow-roll dynamics. The smallness of the slow-roll parameters, which characterizes the conditions required for successful and sustained slow-roll inflation, is sensitive to quantum corrections induced by couplings to heavy states~\cite{Baumann:2014nda}. From a bottom-up perspective, suppressing this UV sensitivity requires controlling dimension-six operators in small-field inflationary models, characterized by a sub-Planckian field excursion, $\Delta\phi\lesssim \MP$, over the 50-60 observable e-folds of slow-roll inflation~\cite{Lyth:1996im}. Conversely, large-field models of inflation are subject to an infinite series of higher-dimensional corrections, whose suppression effectively requires a shift symmetry of the inflaton field. This symmetry should be softly broken, predominantly by the inflaton potential itself~\cite{Linde:1983gd,Freese:1990rb}, ensuring that the smallness of higher-order corrections is technically natural.

From these considerations, it is clear that, particularly in the context of large-field inflation, the crucial shift symmetry, softly broken by the inflationary potential, cannot simply be postulated \emph{ad hoc}. Rather, it must emerge in a controlled approximation from an appropriate UV-complete construction within a candidate theory of quantum gravity~\cite{Westphal:2014ana,Cicoli:2023opf}. Such a construction should provide a framework for understanding how the shift symmetry arises as an approximate feature of the low-energy theory, while consistently accounting for corrections induced both by gravity itself and by couplings to the heavy states of the theory.

We choose axion monodromy inflation~\cite{Silverstein:2008sg,McAllister:2008hb,Kaloper:2008fb} as a benchmark example of a mechanism that allows for large-field axion inflation. At the level of the underlying mechanism, large-field inflation arises from background flux-induced Chern-Simons (CS) couplings~\cite{Kaloper:2008fb,Dong:2010in,Marchesano:2014mla,Blumenhagen:2014gta,Hebecker:2014eua,McAllister:2014mpa} and/or supersymmetry-breaking branes~\cite{Silverstein:2008sg,McAllister:2008hb}, which generate a multi-branched scalar potential for a string axion. On each branch, the scalar potential is a monotonic, non-periodic power-law function, hence the term \emph{monodromy}. The concrete implications of realising this mechanism in string theory, a promising candidate theory of quantum gravity, are best investigated through explicit, semi-realistic model constructions implementing the underlying mechanism. To this end, we focus on a model of $5$-brane axion monodromy inflation driven by a Ramond-Ramond (RR) $2$-form $C_2$ closed string axion~\cite{McAllister:2008hb,Flauger:2009ab}. At tree level, the axion acquires a scalar potential from an NS5-brane wrapping the minimal-volume representative of a homology class of $2$-cycles located at the IR ends of a bifurcated warped throat~\cite{McAllister:2008hb,Retolaza:2015sta} of an orientifolded Calabi-Yau (CY) compactification of type IIB string theory.

The moduli of such a type IIB flux compactification are assumed to be stabilised by $3$-form fluxes in the complex structure moduli plus axio-dilaton sector~\cite{Giddings:2001yu}, while we take the K\"ahler (or volume) moduli to be frozen using the mechanism of the Large Volume Scenario (LVS)~\cite{Balasubramanian:2005zx,Conlon:2005ki,Cicoli:2008va}.
This allows us to quantitatively study the backreaction of the heavy and stabilised K\"ahler moduli induced by the vacuum energy of the rolling $C_2$-axion inflaton \cite{Buchmuller:2015oma,Pajer:2024ckd}, and to compute the resulting flattening~\cite{Dong:2010in,McAllister:2014mpa,Landete:2017amp} of the effective axion monodromy potential relative to the tree-level linear potential arising from the NS5-brane action alone.

This paper is organised as follows. In Sec. \ref{Sec2} we review LVS K\"ahler moduli stabilisation in type IIB warped CY orientifold flux compactifications, while in Sec. \ref{Sec3} we outline the core mechanism of $5$-brane axion monodromy inflation. Sec. \ref{Sec4} combines these two sectors and computes the resulting joint scalar potential describing $5$-brane axion monodromy coupled to LVS volume moduli stabilisation. In Sec. \ref{Sec5} we compute the effective inflaton potential, fully accounting for the backreaction of the inflationary energy density on the dynamics of LVS K\"ahler moduli stabilisation. This allows us to quantify the resulting flattening of the inflaton potential relative to the asymptotically linear potential obtained in the NS5-brane probe approximation. Taking this flattening into account, we then assess the stability of the initial conditions required for 60 e-folds of inflation against quantum vacuum fluctuations of the lightest volume modulus direction. In Sec.~\ref{Sec6} we show, using several benchmark points and their corresponding parameter values, that the spectral index of the resulting flattened $5$-brane axion monodromy potential is redder than in the pure NS5-brane monodromy scenario. In particular, the resulting values of the scalar spectral index $n_s$ at CMB scales can lie within the ranges compatible with measurements by the Planck satellite~\cite{Planck:2018jri} and the Advanced ACT observatory~\cite{AtacamaCosmologyTelescope:2025blo,AtacamaCosmologyTelescope:2025nti}. Furthermore, in all benchmark scenarios considered, we find that the flattening induced by the backreaction of LVS moduli stabilisation reduces the tensor-to-scalar ratio from the value $r\simeq 0.07$ characteristic of pure NS5-brane axion monodromy~\cite{McAllister:2008hb} to approximately 
$r\simeq 0.047 - 0.056$. Overall, these results show that the flattening arising from the backreaction of the LVS moduli stabilisation sector can bring the model close to compatibility with current CMB constraints at the $2\sigma$ level. In Sec.~\ref{Sec:UVscan} we scan the UV parameter space of the model, showing that $n_s$ and $r$ depend on the UV parameters only through a single combination and the decompactification point, so that the lowest tensor-to-scalar ratio compatible with all theoretical constraints is $r\simeq 0.047$ for $n_s\simeq 0.965$. Finally, we conclude and discuss our results in Sec.~\ref{Concl}.

\section{Large Volume Scenario}
\label{Sec2}

\subsection{Conventions and general formulae}

Let us consider type IIB string theory compactified on an orientifolded CY threefold $X$, which gives $\mathcal{N}=1$ supergravity in 4D \cite{Grimm:2004uq}. Recall that the massless states of the 4D effective field theory are in one-to-one correspondence with harmonic forms. Since the orientifold action combines worldsheet parity with an isometric and holomorphic involution $\sigma$, the harmonic forms can be even or odd under $\sigma$. This translates into a splitting in the cohomology groups of the manifold, which can be even or odd under the involution: $H^{p,q}(X)= H^{p,q}_{+}(X) \oplus H^{p,q}_{-}(X)$. Let us consider the following basis of the relevant cohomology groups:
\begin{equation*}
    \begin{array}{cl}
(\mu_\alpha, \nu_a)& \text{even/odd $2$-forms} \\
         (\tilde{\mu}_\alpha, \tilde{\nu}_a)& \text{even/odd $4$-forms}\\
         (a_K, b^J), (\mathcal{A}_\Lambda, \mathcal{B}^\Delta) & \text{even/odd symplectic $3$-forms}
    \end{array}
    \quad \text{where }\quad
    \begin{aligned}
        \begin{cases}
            \alpha &= 1, \dots, h^{1,1}_{+}(X) \\
        a &= 1, \dots, h^{1,1}_{-}(X) \\
        K,J &= 1, \dots, h^{2,1}_{+}(X) \\
        \Lambda, \Delta &= 1, \dots, h^{2,1}_{-}(X)
        \end{cases}
    \end{aligned}
\end{equation*}
Let us also use the following short-hand notation:
\begin{eqnarray}
\int_{X} \mu_\alpha \wedge \mu_\beta \wedge \mu_\gamma &=& k_{\alpha \beta \gamma} \qquad \int_{X} \mu_\alpha \wedge \nu_a \wedge \nu_b = \hat{k}_{\alpha a b} \nonumber \\
\int_{X} \mu_\alpha \wedge \tilde{\mu}^{\beta} &=& \delta_\alpha{}^\beta \quad \int_{X} \nu_a \wedge \tilde{\nu}^b = \delta_a{}^b \quad \int_{X} a_K \wedge b^J = \delta_K{}^J \quad \int_{X} \mathcal{A}_\Lambda \mathcal{B}^\Delta = \delta_\Lambda{}^\Delta \nonumber
\end{eqnarray}
Then we are able to express the K\"ahler form $J$, the $2$-forms $B_2$, $C_2$ and the RR $4$-form $C_4$ as follows:
\begin{eqnarray}
J &=& t^\alpha \mu_\alpha\,,\qquad B_2 = b^a\nu_a\,,\qquad C_2 = c^a \nu_a\,,\nonumber \\
C_4 &=&\rho_\alpha \tilde{\mu}^\alpha + V^K \wedge a_K - V_K \wedge b^K + D^\alpha_2 \wedge \mu_\alpha\,, 
\end{eqnarray}
where $(V^K,V_K)$ form a dual pair of $1$-forms, while the $2$-forms $D^\alpha_2$ are dual to the axions $\rho_\alpha$. Following our conventions, we can write the characteristic holomorphic CY $3$-form $\Omega_3$ as:
\begin{equation}
\Omega_3 = \mathcal{X}^\Lambda \mathcal{A}_\Lambda - \mathcal{F}_\Lambda \mathcal{B}^\Lambda
\end{equation}        
where:
\begin{equation}
\mathcal{X}^\Lambda = \int_{X} \Omega_3 \wedge \mathcal{B}^\Lambda \qquad\text{and}\qquad \mathcal{F}_\Lambda = \int_{X} \Omega_3 \wedge \mathcal{A}_\Lambda\,.
\end{equation}
Let us now introduce a suitable set of chiral variables~\cite{Grimm:2004uq,Cicoli:2021tzt}:
\begin{equation}
    \begin{aligned}
\begin{cases}
            & U^i = v^i+ {\rm i}\,u^i \\
            & S = C_0+{\rm i}\,e^{-\phi}= c_0+{\rm i}\,s \\
            & G^a = c^a +S b^a \\
& T_\alpha = \left( \rho_\alpha + \hat{k}_{\alpha a b} c^a b^b + \frac{1}{2}S \hat{k}_{\alpha a b} b^a b^b \right) - \frac{\rm i}{2} k_{\alpha \beta \gamma}t^\beta t^\gamma
        \end{cases}
    \end{aligned}
\end{equation}
In order to simplify the notation, we define the following auxiliary variables:
\begin{equation}
    \begin{aligned}
\begin{cases}
\hat{c}^a &= c^a + c_0b^a \\
\hat{\rho}_\alpha &= \rho_\alpha + \hat{k}_{\alpha a b} c^a b^b + \frac{1}{2}c_0 \hat{k}_{\alpha a b} b^a b^b \\
            \tau_\alpha &= -\frac{1}{2} s\hat{k}_{\alpha a b} b^a b^b+ \frac{1}{2}\hat{k}_{\alpha \beta\gamma} t^\beta t^\gamma
        \end{cases}
    \end{aligned}
    \qquad \Rightarrow \qquad
    \begin{aligned}
        \begin{cases}
            G^a &= \hat{c}^a +{\rm i}\, sb^a\\
            T_\alpha &= \hat{\rho}_\alpha -{\rm i}\, \tau_\alpha
        \end{cases}
    \end{aligned}
\end{equation}
The F-term $\mathcal{N}=1$ scalar potential is written in terms of the K\"ahler potential $\mathcal{K}$ and the superpotential $W$ as follows:
\begin{equation}
    V= e^{\mathcal{K}}\left( \mathcal{K}^{\mathcal{A} \bar{\mathcal{B}}} D_{\mathcal{A}}W \bar{D}_{\bar{\mathcal{B}}}\bar{W} - 3|W|^2 \right)
    \qquad \text{where}\quad \mathcal{A} \in \{ U^i, S, T_\alpha, G^a; c.c. \}
\end{equation}
where $D_{\mathcal{A}}$ corresponds to the covariant derivative:
\begin{equation}
D_{\mathcal{A}}W= \partial_{\mathcal{A}}W + (\partial_{\mathcal{A}}\mathcal{K}) W =  W_{\mathcal{A}} + \mathcal{K}_{\mathcal{A}} W
\end{equation}
The K\"ahler potential splits into two pieces:
\begin{equation}
\mathcal{K}(U^i, S, T_\alpha, G^a; c.c.)= \mathbb{K}(U^i; c.c.)+ K(S, T_\alpha, G^a; c.c.)
\end{equation}
where:
\begin{equation}
    \begin{aligned}
        \begin{cases}
& \mathbb{K}= -\ln\left({\rm i}\int_{X} \Omega_3 \wedge \bar{\Omega}_3\right) = -\ln \left[{\rm i}\left(\bar{\mathcal{X}}^\Lambda \mathcal{F}_\Lambda - \mathcal{X}^\Lambda \bar{\mathcal{F}}_\Lambda \right) \right]\\
& K = -\ln\left[-{\rm i}(S-\bar{S})\right]- 2\ln \mathcal{Y} 
        \end{cases}
    \end{aligned}
\end{equation}
Including the leading order $\alpha'^3$ correction \cite{Becker:2002nn}, $\mathcal{Y}$ corresponds to the $\alpha^\prime$-corrected CY volume:
\begin{equation}
\mathcal{Y} = \mathcal{V}+ \frac{\xi}{2}\left( \frac{S-\bar{S}}{2{\rm i}} \right)^{3/2} = \frac{1}{6}k_{\alpha \beta \gamma} t^\alpha t^\beta t^\gamma + \frac{\xi}{2}\left( \frac{S-\bar{S}}{2{\rm i}} \right)^{3/2}   \end{equation}
with:
\begin{equation}
\xi = -\frac{\zeta(3)\chi(X)}{2(2\pi)^3} \quad \text{and} \quad t^{\alpha}= t^{\alpha}(S, T_\alpha, G^a; c.c.)
\end{equation}
This splitting in the K\"ahler potential leads to a block-diagonal K\"ahler metric:
\begin{equation}
    \mathcal{K}_{\mathcal{A} \mathcal{B}}= \left(
    \begin{array}{cc}
        \mathbb{K}_{i\bar{\jmath}}(U^i) & 0 \\
        0 & K_{A \bar{B}}(S, T_\alpha, G^a)
    \end{array}
    \right) \qquad \mathcal{K}^{\mathcal{A} \mathcal{B}}= \left(
    \begin{array}{cc}
        \mathbb{K}^{i\bar{\jmath}}(U^i) & 0 \\
        0 & K^{A \bar{B}}(S, T_\alpha, G^a)
    \end{array}
    \right)
\end{equation}
In the present work, we will assume that all complex structure moduli can be stabilised at tree-level by $3$-form fluxes, and can be safely integrated out. Hence, from now on, we will focus just on the K\"ahler moduli dependent part of the metric. 

From the definition of the chiral coordinates, we find:
\begin{equation}
k_\alpha = k_{\alpha \beta \gamma} t^\beta t^\gamma = {\rm i}\left[\left( T_\alpha -\bar{T}_\alpha \right) - \frac{\hat{k}_{\alpha a b} (G^a-\bar{G}^a)(G^b-\bar{G}^b)}{2(S-\bar{S})}\right]
\end{equation}
and the volume $\mathcal{V}$ of the CY threefold $X$ becomes:
\begin{equation}
\mathcal{V}= \frac{1}{6}k_\alpha t^\alpha = \frac{{\rm i}\,t^\alpha}{6}\left[\left( T_\alpha -\bar{T}_\alpha \right) - \frac{\hat{k}_{\alpha a b} (G^a-\bar{G}^a)(G^b-\bar{G}^b)}{2(S-\bar{S})}\right]
\end{equation}
Let us now introduce the following short-hand notation, which will simplify the calculations:
\begin{eqnarray}
\hat{\xi}&=& s^{3/2} \xi \qquad\qquad\,\, k_\alpha= k_{\alpha \beta} t^\beta \qquad \quad k_{\alpha \beta}= k_{\alpha \beta \gamma} t^\gamma \nonumber \\
k_0 &=& k_{\alpha \beta \gamma}t^\alpha t^\beta t^\gamma \qquad \hat{k}_\alpha= \hat{k}_{\alpha a b} b^a b^b  \qquad \hat{k}_{a b} = \hat{k}_{\alpha a b} t^\alpha \\
\hat{k}_0 &=& \hat{k}_{\alpha a b}t^\alpha b^a b^b \qquad\,\, k_a= \hat{k}_{\alpha a b} t^\alpha b^b \qquad \hat{k}_{\alpha a}= \hat{k}_{\alpha a b} b^b \nonumber
\end{eqnarray}
Assuming a stabilised axio-dilaton in a regime of perturbative control, we have $S-\bar{S}= 2{\rm i} s = 2{\rm i} g_s^{-1} \gg 1$ (for $g_s\ll 1$). Hence, in order to compute the K\"ahler metric, we just have to consider:
\begin{equation}
\partial_{G^a} \mathcal{Y} = -{\rm i}\frac{\hat{k}_a}{4} \qquad\text{and}\qquad \partial_{T_\alpha} \mathcal{Y} = {\rm i}\frac{t^\alpha}{4}
\end{equation}
Let us now introduce the following notation:
\begin{equation}
    \begin{aligned}
        \begin{cases}
            \mathcal{G}_{\alpha \beta} &\equiv 9\left[\frac{k_{\alpha} k_{\beta}}{\mathcal{Y}\left(k_{0}-2 \mathcal{Y}\right)}-\frac{k_{\alpha \beta}}{\mathcal{Y}}\right]\\
            \mathcal{G}^{\alpha \beta} &\equiv \frac{t^{\alpha} t^{\beta}}{18}-\frac{\mathcal{Y} k^{\alpha \beta}}{9}
        \end{cases}
    \end{aligned}
    \qquad
    \begin{aligned}
        \begin{cases}
            \mathcal{G}^{a b} &\equiv -4 \mathcal{Y} \hat{k}^{a b}\\
            \mathcal{G}_{a b} &\equiv -\frac{\hat{k}_{a b}}{4 \mathcal{Y}}
        \end{cases}
    \end{aligned}
\end{equation}
Then we can express the first derivatives of the K\"ahler potential as:
\begin{equation}
    \partial_{G^a}K = K_{G^a}= -2{\rm i}\mathcal{G}_{a b}b^b \qquad \partial_{T_\alpha} K = K_{T_\alpha}= -{\rm i}\frac{t^\alpha}{2\mathcal{Y}}
\end{equation}
Thus, we find that the K\"ahler metric components take the form:
\begin{equation}
    \begin{aligned}
        \begin{cases}
            K_{G^{a} \bar{G}^{b}} &=\frac{\mathcal{G}_{a b}}{s}+\frac{9 \mathcal{G}^{\alpha \beta} \hat{k}_{\alpha a} \hat{k}_{\beta b}}{4 \mathcal{Y}^{2}}, \\
            K_{T_{\alpha} \bar{G}^{a}} &=-\frac{9 \mathcal{G}^{\alpha \beta} \hat{k}_{\beta a}}{4 \mathcal{Y}^{2}}=K_{G^{a} \bar{T}_{\alpha}}, \\
            K_{T_{\alpha} \bar{T}_{\beta}} &=\frac{9}{4 \mathcal{Y}^{2}} \mathcal{G}^{\alpha \beta}
        \end{cases}
    \end{aligned}
\end{equation}
Before inverting this metric, let us introduce the following notation:
\begin{equation}
    \gamma_{1}\equiv \frac{s^{2}(4 \mathcal{V}-\hat{\xi})}{(\mathcal{V}-\hat{\xi})} \qquad \gamma_{2}\equiv \frac{3 s \hat{\xi}}{(\mathcal{V}-\hat{\xi})} \qquad \Rightarrow \quad \gamma_{1}-s \gamma_{2}=4 s^{2}
\end{equation}
Then the inverse K\"ahler metric becomes:
\begin{equation}
    \begin{aligned}
        \begin{cases}
            K^{G^{a} \bar{G}^{b}} & =s \mathcal{G}^{a b}+\gamma_{1} b^{a} b^{b} \\
            K^{T_{\alpha} \bar{G}^{a}} & =s \mathcal{G}^{a b} \hat{k}_{\alpha b}+\frac{\left(\gamma_{1} \hat{k}_{\alpha}+\gamma_{2} k_{\alpha}\right) b^{a}}{2}=K^{G^{a} \bar{T}_{\alpha}}, \\
            K^{T_{\alpha} \bar{T}_{\beta}} & =\frac{4}{9} \mathcal{Y}^{2} \mathcal{G}_{\alpha \beta}+s \mathcal{G}^{a b} \hat{k}_{\alpha a} \hat{k}_{\beta b}+\frac{\left(\gamma_{1} \hat{k}_{\alpha}+\gamma_{2} k_{\alpha}\right)\left(\gamma_{1} \hat{k}_{\beta}+\gamma_{2} k_{\beta}\right)}{4 \gamma_{1}}
        \end{cases}
    \end{aligned}
\end{equation}
Now that we have the inverse K\"ahler metric, we just have to specify the form of the superpotential in order to obtain the F-term scalar potential. Due to non-renormalisation theorems~\cite{Burgess:2005jx}, the superpotential can only receive non-perturbative corrections beyond tree-level:
\begin{equation}
W= W_{\rm tree}(S, U^i)+ W_{\rm np}(S, U^i, T_\alpha)
\end{equation}
where $W_{\rm tree}$ is the flux generated tree-level superpotential~\cite{Gukov:1999ya} and we ignore a possible dependence of $W_{\rm np}$ on $G^a$, as in the case of fluxed E3-instantons. We shall assume a two-step moduli stabilisation procedure, where at tree-level $S$ and $U^i$ are stabilised supersymmetrically, while $T_\alpha$ and $G^a$ remain flat because of the no-scale cancellation. We shall denote the vacuum expectation value of $W_{\rm tree}$ as $W_0=\langle W_{\rm tree}\rangle \neq 0$. After integrating out the axio-dilaton and the complex structure moduli, we are left with the following superpotential:
\begin{equation}
W= W_0+ W_{\rm np}(T_\alpha)
\end{equation}
Ref. \cite{Cicoli:2021tzt} has shown that a $T$-dependent $W_{\rm np}$ induces a potential for the $b^a$ fields (i.e. $(G^a-\bar{G}^a)$) which are stabilised at $\langle b^a\rangle=0$ $\forall a=1,...,h^{1,1}_-$. Hence from now on we shall set all the $b$-fields to zero. On the other hand, the $c^a$ axions remain flat at this stage, but we will see their key role in the rest of the work.

\subsection{LVS potential}

All the formulae of the previous section are valid for any choice of orientifold. However, in order to provide a concrete realisation of inflation due to the $C_2$ axion, we consider a CY threefold $X$ with $h^{1,1}(X)=3$ and an orientifold involution with $h_{+}^{1,1}=2$ and $h_{-}^{1,1}=1$. We will focus on a Swiss cheese CY with a big $4$-cycle that is invariant under the orientifold involution, and two small blow-up modes which are exchanged. Explicit constructions of similar CY orientifolds can be found in \cite{Cicoli:2012vw,Cicoli:2013mpa,Cicoli:2013cha}.
We denote the two Greek indices (since $h_{+}^{1,1}=2$) as $\alpha=\{b,+\}$, while the single Latin index (since $h_{-}^{1,1}=1$) as $a=-$. The label $b$ denotes the big cycle, while $+$ the combination of small blow-up modes that is invariant under the orientifold involution. The CY volume takes the form:
\begin{equation}
\mathcal{V}= \alpha\left( \tau_b^{3/2}- \gamma\tau_1^{3/2}- \gamma\tau_2^{3/2} \right),
\end{equation}
where:
\begin{equation}
\alpha=\frac13\sqrt{\frac{2}{k_{bbb}}}\qquad \gamma=\sqrt{\frac{k_{bbb}}{k_{111}}}\qquad k_{222}=k_{111}\qquad t_b>0\qquad t_1<0\qquad t_2<0
\end{equation}
The orientifold involution exchanges the two blow-up modes with volumes $\tau_1$ and $\tau_2$, so that the invariant combination has volume $\tau_+=\tau_1+\tau_2=2\tau_1$. In the new basis, the only non-zero intersection numbers are $k_{bbb}$ and $k_{+++}=k_{+--}=2 k_{111}$. The final expression for the volume of the orientifolded CY is:
\begin{equation}
\mathcal{V}= \alpha\left( \tau_b^{3/2}- \gamma_+\tau_{+}^{3/2} \right)\simeq \alpha\tau_b^{3/2}\qquad\gamma_+=\frac{\gamma}{\sqrt{2}}\,,
\end{equation}
where $\tau_\alpha \equiv\frac12\,k_\alpha=\frac{{\rm i}}{2} \left(T_\alpha-\overline{T}_\alpha\right)$ and we work in the regime $\tau_b \gg \tau_{+}>1$. 

As discussed in the previous section, the superpotential consists of a tree-level part and a non-perturbative contribution of the form:
\begin{equation}
W = W_0 + A_{+}\,e^{-{\rm i} a_{+} T_{+}}
\end{equation}
where we are ignoring higher instanton contributions, for $a_+\tau_+\gg 1$, as well as subdominant $T_b$-dependent non-perturbative effects. At fixed $S$ and $U$-moduli, $A_{+}$ is expected to be an $\mathcal{O}(1)$ constant, while $a_+ = 2\pi/N$ (where $N$ is the rank of the condensing $SU(N)$ gauge group for gaugino condensation or $N=1$ for E3-instantons).

In the large volume limit, $\mathcal{V}\simeq \alpha\tau_b^{3/2} \gg 1$, the K\"ahler potential can be approximated as:
\begin{equation}
    \mathcal{K} = \mathbb{K} - \ln \left(\frac{2}{g_{s}}\right)-2 \ln \mathcal{Y} = \tilde{K} -2 \ln \left(\mathcal{V}+\frac{\hat{\xi}}{2}\right) \simeq \tilde{K} -2 \ln \mathcal{V}
\end{equation}
where we have defined $\tilde{K} \equiv \mathbb{K} - \ln \left(\frac{2}{g_{s}}\right)$. Taking into the account all these approximations, the final expression of the leading order F-term scalar potential is \cite{Balasubramanian:2005zx,Conlon:2005ki,Cicoli:2008va}:
\begin{equation}
V_{\rm LVS} = e^{\tilde{K}} \left( \frac{8 a_{+}^2A_{+}^2}{3\alpha\gamma_+\mathcal{V}} \sqrt{\tau_{+}}\,e^{-2a_{+}\tau_{+}} - \frac{4 a_+  A_{+} |W_0|}{\mathcal{V}^2}\,\tau_{+}\,e^{-a_{+}\tau_{+}} + \frac{3 \hat{\xi}|W_0|^2}{4\mathcal{V}^3} \right)+ \mathcal{O}\left(\frac{1}{\mathcal{V}^4}\right)
\label{VLVS}
\end{equation}
where we have fixed $(T_++\overline{T}_+)$ taking, without loss of generality, $A_+$ real and positive. This is the starting point of the present work. In the following, we will add to $V_{\rm LVS}$ an additional contribution which will lift the $c$-axion and drive inflation.

\section{Axion monodromy inflation}
\label{Sec3}

\subsection{Axion monodromy}

Being a leading order flat direction, the $c$-axion is a promising inflaton candidate. It can develop a potential by two effects:
\begin{itemize}
\item \textit{Fluxed E3-instantons}: These effects would introduce a dependence of $W_{\rm np}$ on $G^-$, breaking the continuous shift symmetry down to a discrete one \cite{McAllister:2008hb,Flauger:2009ab}. The $c$-axion develops a periodic cosine potential which is, however, not suitable to drive inflation since the resulting decay constant $f$ turns out to be sub-Planckian (unless one focuses on hilltop inflation tuning the initial axion position close to the maximum of its potential);

\item \textit{Wrapped NS5-branes}: Spacetime-filling NS5-branes wrapping internal $2$-cycles couple to $C_2$-axions in the DBI action. This coupling would break the shift symmetry and the axion periodicity completely, generating the typical linear potential of NS5-brane axion monodromy inflation \cite{McAllister:2008hb,McAllister:2014mpa}:\footnote{Note that, in the 4D effective field theory, axion monodromy inflation can also be described in terms of a $4$-form field strength coupled to an axion~\cite{Kaloper:2008fb}.}
\begin{equation}
V_{\rm NS5}(\phi) = \mu_\epsilon\, \phi\,,
\label{LinPot}
\end{equation}
where $\phi$ is the canonically normalised $c$-axion and $\mu_\epsilon$ depends on the stabilised CY volume $\mathcal{V}$ and the warp factor. 
\end{itemize}

In what follows, we shall focus just on the axion monodromy potential, assuming that instanton corrections generate just a subdominant cosine modulation. Note that a linear potential could be generated also for a $b$-type axion coupled to a D5-brane. However this model would suffer from the $\eta$-problem \cite{Kachru:2003sx,McAllister:2008hb} since the non-perturbative potential used to fix the K\"ahler moduli lifts also the $b$-axion, yielding an $\mathcal{O}(1)$ contribution to the inflationary parameter $\eta$.

\begin{figure}[!htbp]
\centering
\input{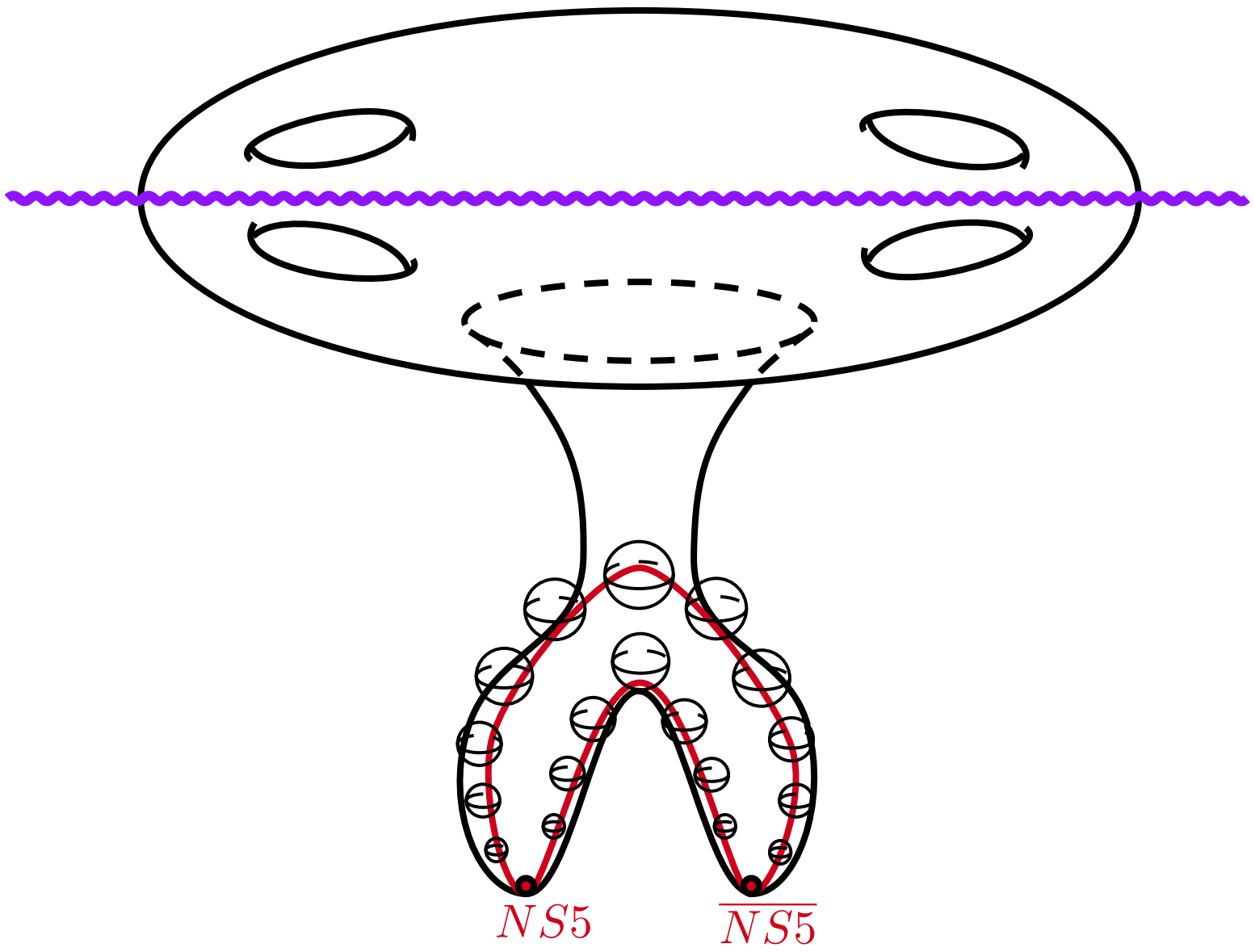}
\caption{Pictorial representation of the brane setup and the compactification geometry needed for a successful realisation of axion monodromy inflation.}
\label{Fig1}
\end{figure}

As pointed out above, the prefactor of the linear potential has to depend on a warp factor. The reason for the need to lower the inflationary scale is twofold: $(i)$ to make all moduli except for the inflaton heavier than the Hubble scale during inflation, so that the inflationary dynamics does not destabilise them; $(ii)$ to reproduce the observed amplitude of density perturbations, which requires $\mu_\epsilon\sim 10^{-10}\,M_P^3$. Hence the CY threefold $X$ has to feature a highly warped region. Moreover, in order to ensure charge cancellation, the NS5-brane has to wrap a $2$-cycle that is homologous to another $2$-cycle wrapped by an anti-NS5-brane. To avoid annihilation, these cycles should, however, be kept at a distance. A compactification which realises this goal should feature a bifurcated warped throat where the two $5$-branes wrap homologous $2$-cycles localised at the two maximally warped regions \cite{McAllister:2008hb,Retolaza:2015sta}. As shown in Fig. \ref{Fig1}, the \emph{daughter} bifurcated throat should originate at the IR end of a \emph{parent} throat which is needed to suppress the backreaction effect found in \cite{Conlon:2011qp}.

\subsection{Axion normalisation}

Let us consider the correct normalisation for the axion field which comes from the axion kinetic terms in the Lagrangian. Let us take into account the axion $c$ which enters in the $2$-form decomposition:
\begin{equation}
C_2 = c(x)\, \nu_-\qquad\text{with}\qquad G(x) = c(x) + S b(x)
\end{equation}
Its kinetic terms around the minimum, where $b=0$, are given by:
\begin{equation}
\mathcal{L}_{\rm kin} = K_{G\overline{G}}\,\partial_\mu c(x) \partial^\mu  c(x) 
\end{equation}
Introducing appropriate factors of the reduced Planck mass $M_P$, the canonically normalised axion looks like~\cite{Grimm:2004uq,Cicoli:2021gss}:
\begin{equation}
\phi = \left(2\pi f\right) c\qquad\text{with}\qquad \left(\frac{f}{M_P}\right)^2 = \frac{K_{G\overline{G}}}{2\pi^2} = -\frac{g_s}{8\pi^2}\frac{k_{\alpha--}t^\alpha}{\mathcal{V}}
\end{equation}
With this definition of the decay constant $f$, $\phi$ has periodicity $2\pi f$ since $c$ is periodic under $c+1$. As specified above, we consider a CY threefold with two identical del Pezzo divisors, with volumes $\tau_1$ and $\tau_2$, which are exchanged under the orientifold involution~\cite{Cicoli:2012vw,Cicoli:2013mpa,Cicoli:2013cha}. After identifying their volumes, we have $\tau_+ =\frac12 k_{+++} t_+^2$ with $t_+<0$, $k_{+--}=k_{+++}=2 k_{111}$ and $k_{b--}=0$. Thus, in the unwarped case we have:
\begin{equation}
\left(\frac{f}{M_P}\right)^2=  \frac{\sqrt{k_{111}\tau_+}}{(2\pi)^2} \frac{g_s}{\mathcal{V}}\,,
\end{equation}
and the canonically normalised $C_2$-axion field becomes:
\begin{equation}
c = \frac{\phi}{2\pi f}= \frac{1}{\left(k_{111}\tau_+\right)^{1/4}}\sqrt{\frac{\mathcal{V}}{g_s}} \left( \frac{\phi}{M_P} \right)
\end{equation}
The above result applies to the case without warping. In the presence of warping, the decay constant becomes~\cite{McAllister:2008hb}:
\begin{equation}
\left(\frac{f}{M_P}\right)^2= \frac{\sqrt{k_{111}\tau_+}}{(2\pi)^2} \frac{g_s}{\mathcal{V}^{2/3}}\,e^{-2\rho}
\end{equation}
where $e^{-2\rho}\ll 1$ denotes the warp factor at the IR end of the parent throat. Then the canonically normalised $C_2$-axion field becomes:
\begin{equation}
c = \frac{\phi}{2\pi f}= \frac{1}{\left(k_{111}\tau_+\right)^{1/4}}\frac{e^\rho\,\mathcal{V}^{1/3}}{\sqrt{g_s}} \left( \frac{\phi}{M_P} \right)
\end{equation}

\subsection{5-brane potential}

Let us now derive the NS5-brane potential for the canonically normalised $C_2$-axion $\phi$. Recall that the DBI action for a generic NSp-brane in Einstein frame coupled to the $2$-form $C_2$ for an unwarped metric is \cite{Polchinski:1998rq,Polchinski:1998rr,McAllister:2008hb}:
\begin{equation}
S_{\rm NSp}= -\int \frac{(\alpha')^{-\frac{p+1}{2}}}{(2\pi)^p}\, d^{p+1}\xi  \sqrt{\det\big\{(G_{MN}+g_s^2\,C_{MN})\,\partial_\alpha X^M \partial_\beta X^N\big\}}
\label{DBINsp}
\end{equation}
where $G_{MN}$ is the 10D metric, $C_{MN}$ the RR $2$-form and $\xi$ are the brane coordinates labelled by $\alpha$ and $\beta$. Let us now focus on the case of an NS5-brane with a warped metric of the form~\cite{Giddings:2001yu}:
\begin{equation}
ds^2 = e^{2A(y)} g_{\mu \nu}dx^\mu dx^\nu + e^{-2A(y)}\, g_{mn}^{(0)}\, dy^m dy^n
\end{equation}
where $g_{mn}^{(0)}$ is a fiducial metric with unit CY volume. Following \cite{Giddings:2005ff}, we express the solution of the 10D equation for the warp factor explicitly in terms of the Einstein frame CY volume in string units $\mathcal{V}$ as:
\begin{equation}
e^{-4 A(y)} =e^{-4 A_0(y)} + \mathcal{V}^{2/3}\,.
\end{equation}
After rescaling the 4D metric to make it asymptote to the usual flat metric for $\mathcal{V}\to \infty$, we obtain:
\begin{equation}
ds^2 =  \left(1+ \frac{e^{-4 A_0(y)}}{\mathcal{V}^{2/3}}\right)^{-1/2}\eta_{\mu \nu}dx^\mu dx^\nu + \sqrt{1+ \frac{e^{-4 A_0(y)}}{\mathcal{V}^{2/3}}}\,g_{mn}\, dy^m dy^n 
\label{metricAns}
\end{equation}
where $g_{mn}=\mathcal{V}^{1/3}\,g_{mn}^{(0)}$. The CY bulk, far from localised sources, is characterised by $e^{-4 A_0(y)}\ll \mathcal{V}^{2/3}$, while in warped throat-like regions $e^{-4 A_0(y)}\gg \mathcal{V}^{2/3}$. The warp factor takes its maximal value at the tip of the daughter throats where $e^{-A_0}\simeq e^{\frac{2\pi K}{3g_s M}}\equiv e^{\rho'}\gg 1$, with $K$ and $M$ the quantised values of $F_3$ and $H_3$ on the A- and B-cycles at the tip of the respective resolved throats~\cite{Klebanov:2000hb,Giddings:2001yu}.

Let us now consider the case of an NS5-brane wrapping a $2$-cycle of volume $|t_+|=\sqrt{\frac{\tau_+}{k_{111}}} M_s^{-2}$ localised in a region of strong warping. Using the metric ansatz (\ref{metricAns}), the corresponding DBI action (\ref{DBINsp}) yields the following 4D scalar potential (using $M_s^4\simeq M_P^4/\mathcal{V}^2$):
\begin{equation}
V_{\rm NS5} = M_s^4\, \mathcal{V}^{1/3} e^{2 A_0} \sqrt{\frac{\tau_+}{k_{111}}} \simeq \frac{M_P^4}{\mathcal{V}^{5/3}}\,e^{-2 \rho'} \sqrt{\frac{\tau_+}{k_{111}}}
\end{equation}
where $e^{-2\rho'}$ denotes the warp factor at the IR end of the daughter throat. Including the dependence on the $c$-axion, the NS5-potential reads \cite{McAllister:2008hb}:
\begin{equation}
V_{\rm NS5}(c) = \frac{e^{-2\rho'}}{\mathcal{V}^{5/3}} \sqrt{\frac{\tau_+}{k_{111}} + (g_s c)^2}\qquad\text{with}\quad e^{-2\rho'}\ll 1
\end{equation}
After axion canonical normalisation, the NS5-brane potential can be expressed as:
\begin{equation}
V_{\rm NS5}(\phi) = \frac{e^{-2\rho'}}{\mathcal{V}^{5/3}}\sqrt{\frac{\tau_+}{k_{111}}} \sqrt{1 + \frac{\sqrt{k_{111}} g_s\, e^{2\rho} \mathcal{V}^{2/3}}{\tau_+^{3/2}} \,\phi^2}
\end{equation}
The condition on the two warp factors of the parent and daughter throats is: $e^{-2\rho'}<e^{-2\rho}\ll 1$. In order to neglect the backreaction effect studied in \cite{Conlon:2011qp}, which is a loop effect at the tip of the parent throat, one has to make sure approximately that $g_s^2 e^{-2\rho}\ll e^{-2\rho'}$. Combining the two conditions we have:
\begin{equation}
g_s^2 \,e^{-2\rho}\ll e^{-2\rho'}<e^{-2\rho}\ll 1\,.
\label{Ineq}
\end{equation}
To keep the notation concise, we shall set $e^{-2\rho} =\sqrt{k_{111}}\epsilon$ and $e^{-2\rho'} =\sqrt{k_{111}}\epsilon' = \sqrt{k_{111}} g_s \epsilon$. This scaling would satisfy (\ref{Ineq}) which would become $g_s^2 \,\epsilon\ll g_s\epsilon\ll \epsilon\ll 1$ for $g_s\ll 1$ and $\sqrt{k_{111}}\sim \mathcal{O}(1)$. Hence the potential becomes (restoring powers of $M_P$):\footnote{Note that, if the 
$b$-field were not stabilised, it would enter this contribution to the potential quadratically. Therefore, even when considering the full potential, the $b$-axion is indeed stabilised at $\langle b\rangle = 0$.}
\begin{equation}
V_{\rm NS5}(\phi) = \frac{g_s\,\epsilon\,\sqrt{\tau_+}}{\mathcal{V}^{5/3}} M_P^4\sqrt{1 + \frac{g_s\,  \mathcal{V}^{2/3}}{\epsilon\,\tau_+^{3/2}}\left(\frac{\phi}{M_P}\right)^2}
\label{VNS5}
\end{equation}
For $\mathcal{V}\gg 1$, $\epsilon \ll1$ and $\phi> M_P$ (in what follows we shall start inflation around $\phi_{\rm in}\sim 11\,M_P$), $V_{\rm NS5}(\phi)$ can very well be approximated by a linear potential as (\ref{LinPot}): 
\begin{equation}
V_{\rm NS5}(\phi) = \mu_\epsilon\,\phi\qquad\text{with}\qquad \mu_\epsilon=\frac{1}{\tau_+^{1/4}} \left(\frac{g_s^{3/2}\,\sqrt{\epsilon}}{\mathcal{V}^{4/3}}\right) M_P^3\ll M_P^3\,.
\end{equation}

\section{LVS axion monodromy}
\label{Sec4}

We now have all the ingredients to write the full potential of our model which is obtained by combining the LVS contribution (\ref{VLVS}) with the NS5-term (\ref{VNS5}).  
Setting, for definiteness, $e^{\tilde{K}} = 1$, $a_{+}= \pi$ (corresponding to gaugino condensation in an $SU(2)$ gauge theory) and $k_{bbb}=k_{111}=1$, we have:
\begin{equation}
V= \frac{8 \pi^2 A_{+}^2}{\mathcal{V}} \sqrt{\tau_{+}}e^{-2\pi \tau_{+}}-\frac{4\pi |W_0| A_{+}}{\mathcal{V}^2} \tau_{+} e^{-\pi\tau_{+}}+ \frac{3\hat{\xi}|W_0|^2}{4\mathcal{V}^3} + \frac{g_s\,\epsilon\,\sqrt{\tau_+}}{\mathcal{V}^{5/3}} \sqrt{1 + \frac{g_s\,  \mathcal{V}^{2/3}}{\epsilon\,\tau_+^{3/2}} \,\phi^2}
\label{Vtot}
\end{equation}

\subsection{Minimisation}
\label{Sec4.1}

At this point, one might attempt to stabilise the volume $\mathcal{V}$ and $\tau_+$ by imposing that their derivatives vanish, since we do not want the CY to decompactify during inflation:
\begin{equation}
    \frac{\partial V}{\partial \mathcal{V}}=\frac{\partial V}{\partial \tau_{+}}=0
\end{equation}
This is a reasonable strategy; however, these equations cannot be solved analytically, so we proceed differently. Note that in the $\epsilon\to 0$ limit we recover the LVS potential. For sufficiently small $\epsilon$, we can therefore use, as a first-order approximation, the LVS stabilisation which yields an exponential relation between $\mathcal{V}$ and $\tau_+$~\cite{Balasubramanian:2005zx,Conlon:2005ki}. For consistency, the NS5-brane contribution to the stabilisation of $\mathcal{V}$ and $\tau_+$ should be negligible. This is guaranteed by the fact that the NS5-brane sits at the bottom of the daughter throat.

Let us therefore minimise the LVS part of the potential. We simplify the notation by introducing
\begin{equation}
\lambda \equiv 8\pi^2 A_{+}^2 \qquad
\mu \equiv 4\pi |W_0| A_{+} \qquad  \nu \equiv \frac{3\hat{\xi} |W_0|^2}{4}
\end{equation}
The LVS contribution to the potential then reads
\begin{equation}
V_{\text{LVS}}(\mathcal{V}, \tau_{+}) = \frac{\lambda}{\mathcal{V}}\,\sqrt{\tau_{+}}\, e^{-2\pi \tau_{+}}- \frac{\mu}{\mathcal{V}^2}\,\tau_{+}\, e^{-\pi \tau_{+}}+ \frac{\nu}{\mathcal{V}^3}
\end{equation}
We can find its minimum by imposing
\begin{equation}
    \frac{\partial V_{\text{LVS}}}{\partial \mathcal{V}}=\frac{\partial V_{\text{LVS}}}{\partial \tau_{+}}=0
\end{equation}
From the derivative with respect to $\mathcal{V}$ we find
\begin{equation}
    \mathcal{V}=\frac{\mu}{\lambda} \sqrt{\tau_{+}} e^{\pi \tau_{+}}\left(1 \pm \sqrt{1-\frac{3 \nu \lambda}{\mu^{2} \tau_{+}^{\frac{3}{2}}}}\right)
\end{equation}
while from the derivative with respect to $\tau_{+}$ we obtain
\begin{equation}
    \frac{\lambda \mathcal{V}\,e^{-\pi \tau_{+}}}{\sqrt{\tau_{+}}}\left(\frac{1}{2}-2\pi \tau_{+}\right)-\mu\left(1-\pi \tau_{+}\right)=0
    \label{dtauLVS}
\end{equation}
Combining the two equations gives
\begin{equation}
    \left(1 \pm \sqrt{1-\frac{3 \nu \lambda}{\mu^2 \tau_{+}^{\frac{3}{2}}}}\right)\left(\frac{1}{2}-2\pi \tau_{+}\right)=\left(1-\pi \tau_{+}\right)
\end{equation}
To simplify the solution, we impose $a_{+}\tau_{+}\gg 1$, which is the assumption used throughout to neglect higher instanton corrections. Solving the system yields an AdS minimum at:
\begin{equation}
\tau_{+} \simeq \left(\frac{4 \nu \lambda}{\mu^{2}}\right)^{\frac{2}{3}} \qquad \mathcal{V}(\tau_+) \simeq  \frac{\mu}{2 \lambda}  \sqrt{\tau_{+}}\, e^{\pi \tau_{+}}\qquad V\simeq -\frac{\nu}{\mathcal{V}(\tau_+)^3}\frac{1}{2\pi\tau_+}
\label{LVSMin}
\end{equation}
These stabilised values of $\mathcal{V}$ and $\tau_+$ can be substituted in the total potential (\ref{Vtot}) to find just a function of $\phi$. In the approximation where $V_{\rm NS5}\ll |V_{\rm LVS}|$, that would guarantee a stable inflationary trajectory, the vacuum energy would turn out to be negative since the LVS potential features an AdS vacuum. This would forbid the possibility to realise inflation. In the next section we will therefore add an inflaton-independent uplifting contribution which can set the leading order vacuum energy close to zero. 

For the parameter values considered below, we find $a_+\tau_+\simeq 8$, so that the leading-order expression for $\mathcal{V}(\tau_+)$ in (\ref{LVSMin}) is accurate only at the $10\%$ level. In the numerical analysis we therefore use the exact solution of (\ref{dtauLVS}):
\begin{equation}
\mathcal{V}(\tau_+) = \frac{\mu}{2\lambda}\,\sqrt{\tau_+}\,e^{\pi\tau_+}\frac{\left(1-\frac{1}{\pi\tau_+}\right)}{\left(1-\frac{1}{4\pi\tau_+}\right)}\,,
\label{VolExact}
\end{equation}
which we shall refer to as the LVS relation. As we will show in Sec.~\ref{Sec5}, with (\ref{VolExact}) the LVS approximation reproduces the full minimisation in both $\mathcal{V}$ and $\tau_+$ to high accuracy. 

For illustrative purposes, we show that using the NS5-potential as an uplifting contribution at $\phi=0$ would spoil inflation, as the K\"ahler moduli would become destabilised very rapidly once $\phi$ is displaced from the origin. To do so, we substitute the LVS relation (\ref{VolExact}) in the total potential (\ref{Vtot}) which we now denote by $V^{\rm (LVS)}$:
\begin{eqnarray}
V^{\rm (LVS)}(\phi,\tau_+) &=& \frac{\lambda}{\mathcal{V}(\tau_+)}\sqrt{\tau_{+}}\,e^{-2\pi \tau_{+}}-\frac{\mu}{\mathcal{V}(\tau_+)^2}\,\tau_{+}\, e^{-\pi\tau_{+}}+ \frac{\nu}{\mathcal{V}(\tau_+)^3} \nonumber \\
&+& \frac{\epsilon \, g_s \sqrt{\tau_+}}{\mathcal{V}(\tau_+)^{5/3}} \sqrt{1 + \frac{g_s\,  \mathcal{V}(\tau_+)^{2/3}}{\epsilon\,\tau_+^{3/2}} \,\phi^2}
\end{eqnarray}
We first fix $\phi=0$ and require $\tau_+$ to minimise the potential with a vanishing vacuum energy
\begin{equation}
\partial_{\tau_+}V^{\rm (LVS)}(\phi=0,\tau_+)=V^{\rm (LVS)}(\phi=0,\tau_+)=0
\label{Conditions}
\end{equation}
Let us stress that in this case $V_{\rm NS5}$ would be comparable in magnitude to $V_{\rm LVS}$ in the vacuum. One may therefore wonder whether neglecting $V_{\rm NS5}$ when determining the relation $\mathcal{V}=\mathcal{V}(\tau_+)$ in (\ref{VolExact}) is justified. This is indeed consistent since the LVS potential is in general dominant over the NS5 contribution, while only its vacuum energy becomes of order $V_{\rm NS5}$ due to a leading order cancellation.

\begin{figure}[h]
\centering
\includegraphics[width=0.75\textwidth]{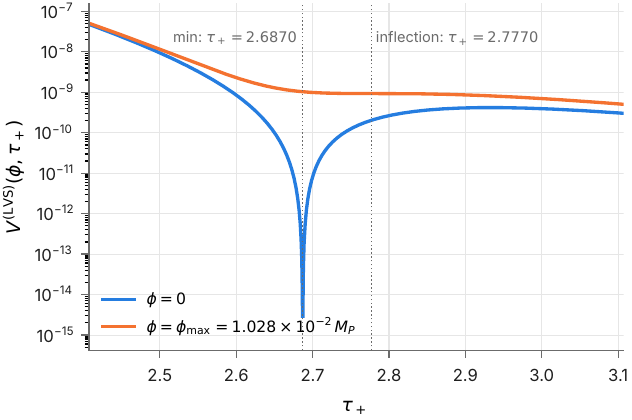}
\caption{Logarithmic plot of $V^{\rm (LVS)}(\tau_{+}, \phi)$ for $\phi = 0$ (blue line), and for $\phi = \phi_{\rm max}=1.028 \times 10^{-2}$ (orange line). The minimum, located at $\tau_+=2.687$ for $\phi=0$, turns into an inflection point at $\tau_+=2.777$ for $\phi=\phi_{\rm max}$.}
\label{fig:1}
\end{figure}

For fixed UV parameters $A_+$, $|W_0|$, $\xi$ and $g_s$, the condition (\ref{Conditions}) uniquely determines the warp factor $\epsilon$. We then displace $\phi$ from the origin, thereby increasing the NS5-potential, until the minimum in the $\tau_+$ direction disappears, rendering the model unstable against decompactification.  We denote by $\phi_{\rm max}$ the value of $\phi$ at which decompactification first occurs. Recall that, to realise around $60$ e-folds of inflation, we need a field excursion of around $11$ Planck units. As shown in Fig. \ref{fig:1}, for $A_{+}=2.531$, $|W_0|=5$, $g_s=0.25$ and $\xi=0.32$ (as for the explicit CY example of \cite{Cicoli:2013cha}), we find:
\begin{equation}
\epsilon = 1.44 \times 10^{-3}\qquad \phi_{\rm max}=1.03 \times 10^{-2}\,.
\end{equation}
We therefore conclude that inflation cannot occur in this setup. As mentioned above, enlarging the field range requires introducing an additional contribution that replaces the uplifting provided by the NS5-brane, thereby rendering the NS5 contribution negligible for K\"ahler moduli stabilisation.

\subsection{Uplifting}
\label{Sec4.2}

A simple way to address the shortcomings of the potential proposed above is to add an uplifting term of the form:
\begin{equation}
V^{(a)}_{\rm up} = \frac{u}{\mathcal{V}^a}\,,
\end{equation}
where $a$ can be $4/3$, $2$ or $8/3$, depending on the underlying effect, and $u$ is a small tunable parameter satisfying $\epsilon \ll u \ll 1$. From the literature:
\begin{itemize}
\item[(i)] $a=4/3$ for an $\overline{\mathrm{D3}}$-brane at the tip of a different Klebanov-Strassler throat \cite{Kachru:2002gs,Kachru:2003aw,Kachru:2003sx,Crino:2020qwk};

\item[(ii)] $a=2$ for non-zero F-terms of the complex structure moduli \cite{Gallego:2017dvd,Cicoli:2022vny} or D-term uplifting \cite{Burgess:2003ic};

\item[(iii)] $a=8/3$ for magnetised D7-branes in T-brane configurations \cite{Cicoli:2012vw,Cicoli:2015ylx}.
\end{itemize}
We therefore define the uplifted potential as:
\begin{equation}
V_{(a)} = \frac{\lambda}{\mathcal{V}}\sqrt{\tau_{+}}e^{-2\pi \tau_{+}}-\frac{\mu}{\mathcal{V}^2} \tau_{+} e^{-\pi\tau_{+}}+ \frac{\nu}{\mathcal{V}^3} + \frac{\epsilon \, g_s \sqrt{\tau_+}}{\mathcal{V}^{5/3}} \sqrt{1 + \frac{g_s\,  \mathcal{V}^{2/3}}{\epsilon\,\tau_+^{3/2}} \,\phi^2}+V^{(a)}_{\rm up}
\end{equation}
We now discuss the case of $a = 4/3$, while the cases of $a=2$ and $a=8/3$ can be found in App.~\ref{app:V(2)_up} and~\ref{app:V(8/3)_up} respectively.

Let us consider the following potential, initially assuming the LVS relation (\ref{VolExact}):
\begin{eqnarray}
V_{(4/3)}^{\rm (LVS)}(\phi, \tau_+) &=& \frac{\lambda}{\mathcal{V}(\tau_+)}\sqrt{\tau_{+}}\,e^{-2\pi \tau_{+}}-\frac{\mu}{\mathcal{V}(\tau_+)^2} \tau_{+}\, e^{-\pi\tau_{+}}+ \frac{\nu}{\mathcal{V}(\tau_+)^3} \nonumber \\
&+& \frac{\epsilon \, g_s \sqrt{\tau_+}}{\mathcal{V}(\tau_+)^{5/3}} \sqrt{1 + \frac{g_s\,  \mathcal{V}(\tau_+)^{2/3}}{\epsilon\,\tau_+^{3/2}} \,\phi^2}+\frac{u}{\mathcal{V}(\tau_+)^{4/3}}
\end{eqnarray}
For this computation, we keep $A_+=2.531$, $|W_0|=5$, $g_s=0.25$ and $\xi=0.32$ as in Sec.~\ref{Sec4.1} and fix the decompactification point at $\phi=10.85$. These values are chosen such that the model reproduces the observed scalar amplitude $A_s\simeq 2.1\times 10^{-9}$ and the Planck central value of the spectral index $n_s\simeq 0.965$ \cite{Planck:2018jri}. This allows us to determine $\epsilon$ and $u$. More explicitly, we solve the system:
\begin{eqnarray}
&&V_{(4/3)}^{\rm (LVS)}\big(0, \tau_+(\phi=0)\big)=\partial_{\tau_+}V_{(4/3)}^{\rm (LVS)}\big(0, \tau_+(\phi=0)\big)=0  \nonumber \\
&&\partial_{\tau_+}V_{(4/3)}^{\rm (LVS)}\big(10.85, \tau_+(\phi=10.85)\big)=\partial^2_{\tau_+}V_{(4/3)}^{\rm (LVS)}\big(10.85, \tau_+(\phi=10.85)\big)=0
\label{eq:LVS43Up}
\end{eqnarray}
where the last line encodes the decompactification condition: when the local minimum is lost, the stationary point becomes an inflection point where  both the first and second derivatives vanish.

\begin{figure}[!htbp]
    \centering
    \begin{subfigure}[b]{0.45\textwidth}
        \includegraphics[width=\linewidth]{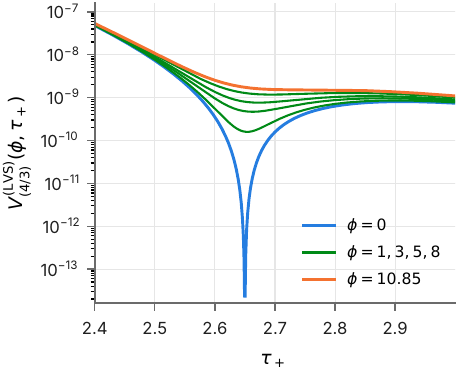}
        \subcaption{The blue line shows $V_{(4/3)}^{\rm (LVS)}(\phi=0, \tau_+)$, and the orange line corresponds to $V_{(4/3)}^{\rm (LVS)}(\phi=10.85, \tau_+)$. The remaining green lines correspond, from bottom to top, to $V_{(4/3)}^{\rm (LVS)}(\phi=1,3,5,8 \,\, , \tau_+)$.}
    \label{fig:Plot2}
    \end{subfigure}
    \hfill
    \begin{subfigure}[b]{0.47\textwidth}
        \includegraphics[width=\linewidth]{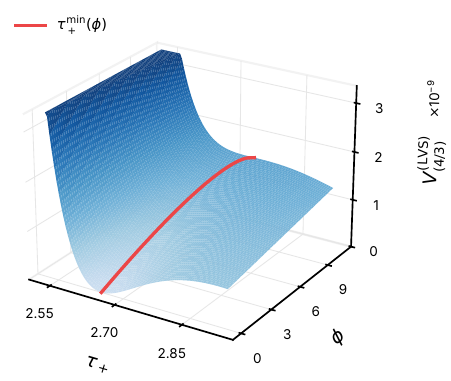}
        \caption{Plot of the potential $V_{(4/3)}^{\rm (LVS)}$ as a function of the cycle volume $\tau_+$ and the axion $\phi$. The red line follows the minimum $\tau_+^{\rm min}(\phi)$.}
        \label{fig:VLVS433D}
    \end{subfigure}
    \caption{Plots of the potential $V_{(4/3)}^{\rm (LVS)}$ for $n_s\simeq 0.965$}
\end{figure}

The numerical results are summarised as:
\begin{equation*}
    \begin{array}{ccc}
        \epsilon & = & 2.3910 \times 10^{-10}\\
        u & = & 5.8633 \times 10^{-5}
    \end{array} \qquad
    \begin{array}{rclcrcl}
        \tau_{+}(\phi=0)& \simeq & 2.650 & & \;\;\;\;\;\;\mathcal{V}(\phi=0) & \simeq & 957.2\\
        \tau_{+}(\phi=10.85)& \simeq & 2.751 & & \;\;\;\;\;\;\mathcal{V}(\phi=10.85) & \simeq & 1344.2
    \end{array}
\end{equation*}
The minimisation for different values of $\phi$ is shown in Figs.~\ref{fig:Plot2} and \ref{fig:VLVS433D}.

\section{Inflation and flattening}
\label{Sec5}

\subsection{Flattening}

After moduli stabilisation, once all constants in the potential are fixed, the previously flat directions turn into a valley along which the inflaton field $\phi$ can slow-roll and drive inflation, as shown in Fig.~\ref{fig:VLVS433D}.

Let us now see how this is related to the \emph{flattening} \cite{Dong:2010in, Landete:2017amp}. When we are referring to flattening in the context of axion monodromy, we refer to the fact that the``inflation valley''  that we have seen before is not a straight line, as we expect from an asymptotically linear potential, but it is slightly curved. 

The reason behind this phenomenon is the backreaction of the inflaton energy on the K\"ahler moduli. In the regime where it is linear in $\phi$, the NS5-brane term scales as $\mu_\epsilon\,\phi$ with $\mu_\epsilon=g_s^{3/2}\sqrt{\epsilon}\,\tau_+^{-1/4}\mathcal{V}^{-4/3}$, and therefore acts as an additional, $\phi$-dependent uplift (with the same volume dependence as $V_{\rm up}^{(4/3)}$). As $\phi$ increases, this contribution pushes the minimum towards larger values of $\tau_+$, until the minimum disappears at the decompactification point. Since $\mathcal{V}\propto e^{a_+\tau_+}$, a small shift of $\tau_+$ produces a sizeable growth of the volume: for the $a=4/3$ benchmark, $\tau_+$ increases by about $4\%$ between $\phi=0$ and $\phi=10.85$, while $\mathcal{V}$ increases by about $40\%$. To be more precise, indicating with $\tau_{+}^{\rm min}$ the value of $\tau_{+}$ which minimises the potential, we have:
\begin{equation}
\tau_{+}^{\rm min}= \tau_{+}^{\rm min}(\phi) \qquad \text{and} \qquad V(\tau_{+}, \phi)= V(\tau_{+}^{\rm min}(\phi), \phi)= V(\phi)
\end{equation}
Hence, effectively we have defined a potential that just depends on the value of the axion field $\phi$. Since $\partial_{\tau_+}V=0$ along the valley, its slope is simply the coefficient of the NS5-brane term evaluated at the backreacted moduli:
\begin{equation}
\frac{{\rm d}V(\phi)}{{\rm d}\phi}=\left.\frac{\partial V}{\partial\phi}\right|_{\tau_+=\tau_+^{\rm min}(\phi)}\simeq \mu_\epsilon(\tau_+^{\rm min}(\phi)) = \frac{g_s^{3/2}\sqrt{\epsilon}}{\tau_+^{\rm min}(\phi)^{1/4}\,\mathcal{V}\big(\tau_+^{\rm min}(\phi)\big)^{4/3}}\,.
\label{eq:slope}
\end{equation}
The growth of $\mathcal{V}$ along the valley therefore reduces the slope of the potential by about $37\%$ between $\phi=0$ and the decompactification point, almost entirely through the factor $\mathcal{V}^{-4/3}$, while the factor $\tau_+^{-1/4}$ contributes less than $1\%$. This is the origin of the flattening.

\begin{figure}[!htbp]
    \centering
    \includegraphics[width=0.75\textwidth]{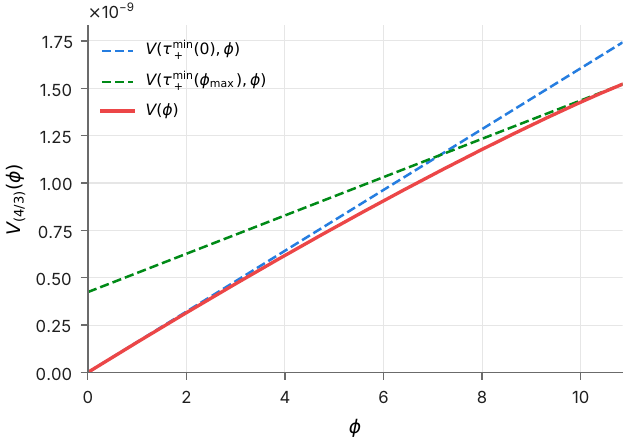}
    \caption{Plot of the potential $V_{(4/3)}(\phi)$ viewed as a function of $\phi$ only. The red curve is obtained by interpolating the potential evaluated at different values of $\phi$, with $\tau_+$ fixed at its minimum. The blue dashed curve corresponds to $V^{\rm (LVS)}_{(4/3)}\big(\tau_+(0),\phi\big)$, while the green dashed curve corresponds to $V^{\rm (LVS)}_{(4/3)}\big(\tau_{+}(\phi_{\rm max}),\phi\big)$.}
    \label{fig:Plot4}
\end{figure}

We will discuss the case of  $a=4/3$, which is analogous to the other cases of $a=2$ and $a=8/3$ that can be found in App.~\ref{app:Flattening}.
In Fig.~\ref{fig:Plot4}, we clearly see the flattening effect by comparing $V(\phi)$ (red) with the blue dashed curve, i.e.\ $V\big(\tau_{+}^{\rm min}(0),\phi\big)$. In other words, the effective linear coefficient changes from the one associated with the blue dashed curve to the one associated with the green dashed curve, obtained at $V\big(\tau_{+}^{\rm min}(\phi_{\max}),\phi\big)$, where $\phi_{\max}$ is the decompactification value chosen at the beginning of the minimisation procedure. More precisely, the red curve is constructed by fixing $\phi$, computing the value of $\tau_+$ that minimises the potential, and then evaluating the potential at the resulting pair $(\phi,\tau_+)$. We now analyse this flattening effect in detail.

\subsection{Checking the LVS approximation}

So far we have assumed that the LVS approximation remains reliable even in the presence of uplifting, i.e.\ we have used $\mathcal{V}=\mathcal{V}(\tau_+)$. We now justify why this approximation is reasonable for our parameter choices.

\begin{figure}[!htbp]
    \centering
\includegraphics[width=\textwidth]{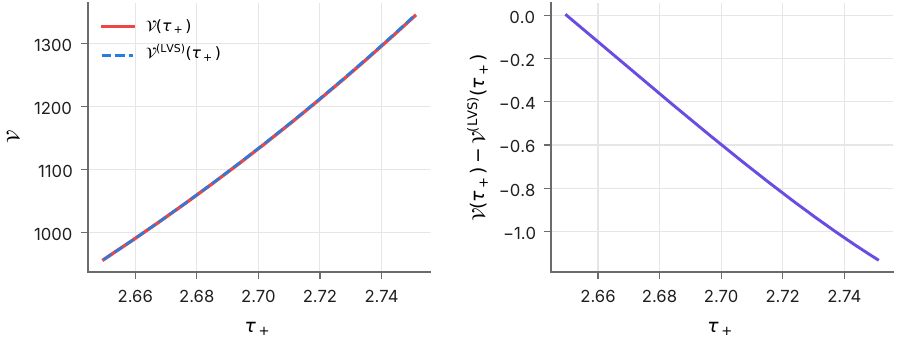}
\caption{Plots of the value of the CY volume $\mathcal{V}$ at the minimum for $V_{(4/3)}$. Left: $\mathcal{V}(\tau_+)$ (red) compared to $\mathcal{V}^{\rm (LVS)}(\tau_+)$ (blue dashed). Right: Difference $\mathcal{V}(\tau_+) - \mathcal{V}^{\rm (LVS)}(\tau_+)$ as a function of $\tau_+$.}
    \label{fig:Plot6}
\end{figure}

To validate the approximation, we fix the same warp parameter $\epsilon$ as before and treat $\mathcal{V}$ and $\tau_+$ as independent variables. To determine the uplift parameter $u$, we impose that the potential has a minimum in both the $\mathcal{V}$ and $\tau_+$ directions and that it vanishes at $\phi=0$:
\begin{equation}
V_{(a)}(\phi=0) =\partial_{\tau_+}V_{(a)}(\phi=0) = \partial_{\mathcal{V}}V_{(a)}(\phi=0) =0 \qquad \text{where }a = 4/3,\,2,\,8/3
\label{eq:43Up}
\end{equation}
As in the previous cases, we consider here $V^{(4/3)}_{\rm up}$, while the other cases for $a=2$ and $a=8/3$ are presented in App. \ref{app:CheckingtheLVSApproximation}. For $a=4/3$ we obtain values that agree with those found previously to the quoted precision:
\begin{equation*}
    \begin{array}{ccc}
        \epsilon & = & 2.3910 \times 10^{-10}\\
        u & = & 5.8633 \times 10^{-5}
    \end{array} \qquad
    \begin{array}{rclcrcl}
        \tau_{+}(\phi=0)& \simeq & 2.650 & & \;\;\;\;\;\;\mathcal{V}(\phi=0) & \simeq & 957.2\\
        \tau_{+}(\phi=10.85)& \simeq & 2.751 & & \;\;\;\;\;\;\mathcal{V}(\phi=10.85) & \simeq & 1344.2
    \end{array}
\end{equation*}
Clearly, these values do not differ significantly from those found in the LVS-based analysis. Indeed, as shown in Fig.~\ref{fig:Plot6}, the relation between the $\mathcal{V}$ and $\tau_+$ is reproduced at the level of one part in $10^3$. For the same value of $\tau_+$ the full minimisation yields a slightly smaller value of $\mathcal{V}$. The discrepancy is negligible at $\phi=0$: (\ref{VolExact}) is the exact solution of $\partial_{\tau_+}V_{\rm LVS}=0$, and since the uplift term does not depend on $\tau_+$, it moves the minimum along the curve (\ref{VolExact}) rather than away from it. The only correction comes from the $\tau_+$-dependence of the NS5-brane term, which at $\phi=0$ is suppressed by $\epsilon$. As $\phi$ increases, the NS5-brane term grows and the discrepancy increases, reaching about one part in $10^3$ at the decompactification point.

\begin{figure}[!htbp]
    \centering
    \includegraphics[width=\textwidth]{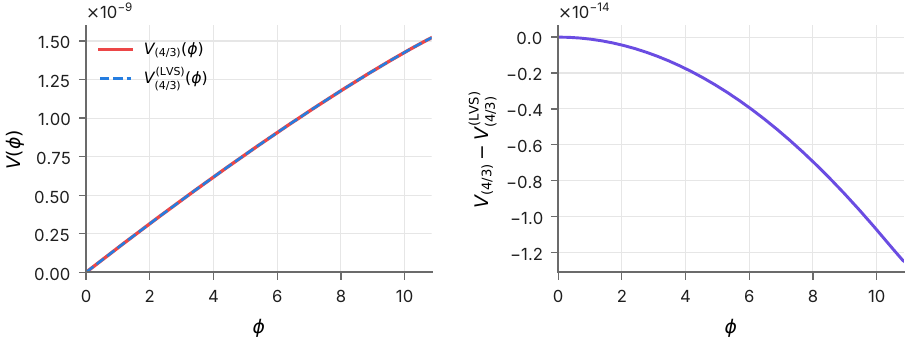}
    \caption{Left: $V_{(4/3)}(\phi)$ (red) compared to $V_{(4/3)}^{\rm (LVS)}(\phi)$ (blue dashed). Right: Difference $V_{(4/3)}(\phi) - V_{(4/3)}^{\rm (LVS)}(\phi)$ as a function of $\phi$.}
    \label{fig:Plot5}
\end{figure}

Since $\mathcal{V}(\tau_+)$ is well approximated by the LVS relation, we also expect the axion-dependent potential to be nearly unchanged, as shown in Fig.~\ref{fig:Plot5}. As expected from the full minimisation, we find a slightly smaller potential; the discrepancy is zero at $\phi=0$ and increases with $\phi$, reaching only about one part in $10^5$.

\subsection{Stability against quantum diffusion}

Throughout our discussion we have assumed that quantum fluctuations do not trigger a runaway solution leading to decompactification. The relevant direction is the lightest modulus, which is predominantly the volume mode. Its mass, computed from the two-field Hessian in canonical normalisation turns out to be $m_{\rm light}\simeq 2.4$-$2.5\,H$ at horizon exit for the three uplift mechanisms of this section ($m_{\rm light}\simeq 4.2$-$4.5\,H$ for those of Sec.~\ref{Sec6}). Since $m_{\rm light}>3H/2$, the super-horizon fluctuations of this mode decay rather than freeze, so they do not accumulate as a random walk, and the typical displacement is set by the fluctuations generated within one Hubble time, $\delta\chi\simeq H/(2\pi)$~\cite{Linde:1982uu,Starobinsky:1982ee,Starobinsky:1986fx,Hardwick:2017fjo}. To be conservative, we nevertheless estimate the displacement as that of a massless field performing a random walk over the $N=60$ e-folds following horizon exit, with the Hubble scale evaluated at $\phi_*$:
\begin{equation}
\delta \chi \simeq \frac{H_*}{2\pi}\sqrt{N} \simeq \frac{1}{2\pi}\sqrt{\frac{N V_a(\phi_{*})}{3}} = \frac{\sqrt{20}}{2\pi}\sqrt{V_a(\phi_{*})}\,,
\end{equation}
where in the last step we used $N=60$. Since $H$ decreases and the barrier in the $\tau_+$ direction becomes wider as $\phi$ decreases, comparing this displacement with the barrier at $\phi_*$ gives an upper bound on the effect of quantum diffusion during the observable part of inflation, which overestimates the actual $H_*/(2\pi)$ effect by a factor $\sqrt{60}\simeq 7.7$.

\begin{figure}[!htbp]
    \centering
    \includegraphics[width=0.75\textwidth]{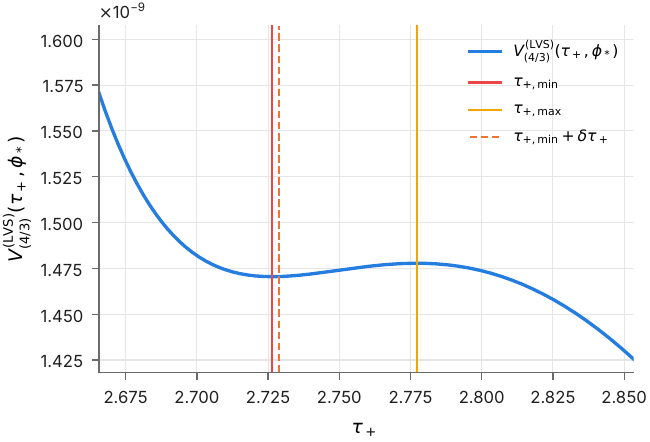}
    \caption{Plot of $V_{(4/3)}^{\rm (LVS)}(\tau_+, \phi_*)$ (blue). The local maximum and minimum are highlighted by the yellow and red vertical lines, respectively. The orange dashed line indicates $\tau_{+,{\rm min}}(\phi_*)$ shifted by the displacement $\delta\tau_+$.}
    \label{fig:Plot12}
\end{figure}

So far we have worked with the unnormalised field $\tau_{+}$, while the estimate above refers to the canonically normalised field $\chi$. To recover the correct normalisation, recall that at leading order in the large volume approximation the K\"ahler potential is $\mathcal{K}\simeq -2\ln \mathcal{V}$ and the kinetic term for $\tau_{+}$ is $\frac{1}{4}K_{\tau_+ \tau_+}\partial_\mu \tau_{+} \partial^\mu \tau_{+}$. Using $\partial_{\tau_+}^2 K \simeq \frac{3\alpha\gamma_+}{2\mathcal{V}\sqrt{\tau_+}}$, the kinetic term would be:
\begin{equation}
    \frac{1}{4}\left(\frac{3\alpha\gamma_+}{2\mathcal{V}\sqrt{\tau_+}}\right)\left(\partial\tau_+\right)^2 = \frac{1}{2}\left(\partial \chi \right)^2 \quad\Rightarrow\quad \frac{\mathrm{d}\chi}{\mathrm{d}\tau_+} \simeq \sqrt{\frac{3\alpha\gamma_+}{4\mathcal{V}}}\tau_+^{-1/4} \quad\Rightarrow\quad \delta\tau_+ \simeq \sqrt{\frac{4\mathcal{V}}{3\alpha\gamma_+}}\tau_+^{1/4}\delta\chi
\end{equation}
We can thus convert the canonical field displacement into a displacement of the unnormalised field $\tau_{+}$. Since the instability risk is expected to be larger in the LVS-approximated case than in the full numerical treatment, we show that for all three uplift mechanisms no such instability arises, as illustrated in Fig.~\ref{fig:Plot12}. The relevant numerical values are summarised in Tab. \ref{tab:placeholder}.

\begin{table}[h!]
    \centering
    \begin{tabular}{c|c|c|c|c}
& $\delta\chi_*$ & $\delta\tau_+$ & $\tau_{+,{\rm min}}(\phi_*)$ & $\tau_{+,{\rm max}}(\phi_*)$ \\
        \hline
        $V^{\rm (LVS)}_{4/3}$ & $2.73 \times 10^{-5}$ & $2.47 \times 10^{-3}$ & $2.726$ & $2.777$ \\
        \hline
        $V^{\rm (LVS)}_{2}$ & $2.78 \times 10^{-5}$ & $2.24 \times 10^{-3}$ & $2.843$ & $2.884$ \\
        \hline
        $V^{\rm (LVS)}_{8/3}$ & $2.81 \times 10^{-5}$ & $1.02 \times 10^{-3}$ & $2.688$ & $2.723$
    \end{tabular}
\caption{Displacement due to quantum diffusion for all uplifting mechanisms.}
\label{tab:placeholder}
\end{table}

We therefore conclude that the minimum is stable under fluctuations of this magnitude. Let us also stress that, before horizon exit, the field range between $\phi_*$ and the decompactification point allows for only $5$-$6$ additional e-folds ($30$-$40$ for the benchmarks of Sec.~\ref{Sec6}). In this phase the barrier shrinks and the modulus becomes lighter, but $m_{\rm light}<3H/2$ only during the last $1$-$2$ e-folds before $\phi_{\rm dec}$, and even there a single kick of size $H/(2\pi)$ displaces $\tau_+$ by only a few per cent of the barrier until $\phi$ is within $\sim 0.02$ of $\phi_{\rm dec}$. This only constrains the initial position of the inflaton, which has to lie slightly below the decompactification point, and does not affect the predictions for the observables.

\section{Inflationary observables}
\label{Sec6}

\subsection{Fitting $n_s\simeq 0.965$}

Given the backreacted single-field potential $V_a(\phi)$, we can compute numerically the inflationary observables. We first recall the slow-roll parameters:
\begin{equation}
     \epsilon_{V_a}(\phi)= \frac{1}{2}\left( \frac{V_{a,\phi}}{V_a} \right)^2 \qquad \qquad \eta_{V_a}(\phi) = \frac{V_{a,\phi\phi}}{V_a}
\end{equation}
The number of e-folds of inflation is:
\begin{equation}
     N=\int_{\phi_{\rm end}}^{\phi_*} \frac{d\phi}{\sqrt{2\epsilon_{V_a}(\phi)}}
\end{equation}
Thus requiring $N=60$ determines $\phi_*$. Inflation ends when $\epsilon_{V_a}(\phi_{\rm end})=1$, i.e.\ at $\phi_{\rm end}\simeq 1/\sqrt{2}$, since the potential is essentially linear at small $\phi$. For simplicity we integrate down to $\phi=0$, which adds $\phi_{\rm end}^2/2\simeq 0.25$ e-folds, so that our results correspond to $N_*\simeq 59.75$.\footnote{Using instead $\epsilon_{V_a}(\phi_{\rm end})=1$, and readjusting the decompactification point to keep $n_s$ fixed, lowers $r$ by less than $1\%$ (e.g.\ from $0.0473$ to $0.0470$ for $V_{(4/3)}$ with $n_s=0.965$), well within the uncertainty on $N_*$ associated with reheating.}

In the slow-roll approximation, the Hubble scale and the amplitude of scalar fluctuations take the form:
\begin{equation}
    H^2(\phi) \simeq \frac{V_a(\phi)}{3} \qquad \Rightarrow \qquad A_s = \frac{H^2(\phi_{*})}{8\pi^2 \epsilon(\phi_{*})} \simeq \frac{V_a(\phi_{*})}{24\pi^2 \epsilon_{V_a}(\phi_{*})}
\end{equation}
The spectral index $n_s$ and the tensor-to-scalar ratio $r$ are instead given by:
\begin{equation}
    n_s=1-2\epsilon_{*} - \eta_{*} =1- 6 \epsilon_{V_a}(\phi_{*}) + 2\eta_{V_a}(\phi_{*}) \qquad\qquad r = 16 \epsilon_* = 16 \epsilon_{V_a}(\phi_{*})
\end{equation}
We report in Tab.~\ref{tab:96inf} the numerical results for all three uplifting scenarios, both in the LVS approximation and for the full minimisation.

\begin{table}[h!]
    \centering
    \begin{tabular}{c|c|c|c|c}
        & $\phi_*$ & $A_s$ & $n_s$ & $r$ \\
        \hline
        $V^{\rm (LVS)}_{4/3}$ & $10.3794$ & $2.10 \times 10^{-9}$ & $0.965$ & $0.047$ \\
        \hline
        $V_{4/3}$ & $10.3794$ & $2.10 \times 10^{-9}$ & $0.965$ & $0.047$ \\
        \hline
        $V^{\rm (LVS)}_{2}$ & $10.4489$ & $2.10 \times 10^{-9}$ & $0.965$ & $0.049$ \\
        \hline
        $V_{2}$ & $10.4489$ & $2.10 \times 10^{-9}$ & $0.965$ & $0.049$ \\
        \hline
        $V^{\rm (LVS)}_{8/3}$ & $10.4964$ & $2.10 \times 10^{-9}$ & $0.965$ & $0.050$ \\
        \hline
        $V_{8/3}$ & $10.4964$ & $2.10 \times 10^{-9}$ & $0.965$ & $0.050$
    \end{tabular}
    \caption{Main cosmological observables for all uplifting mechanisms, with the decompactification point $\phi=10.85$ chosen to reproduce $n_s\simeq 0.965$ at $N\simeq 59.75$.}
    \label{tab:96inf}
\end{table}

The LVS approximation and the full numerical treatment agree to all the digits shown, since the differences found above affect the potential only at the level of one part in $10^5$. The decompactification point $\phi=10.85$ has been chosen such that all three uplifts reproduce the Planck central value $n_s\simeq 0.965$~\cite{Planck:2018jri}, while $A_+$ has been fixed by the observed amplitude of density perturbations $A_s\simeq 2.1\times 10^{-9}$. For all three uplifts the tensor-to-scalar ratio lies in the range $r\simeq 0.047$-$0.050$.

\subsection{Fitting $n_s\simeq 0.973$}

So far, we have considered the value of the spectral index $n_s \simeq 0.965$. However, recent analyses combining CMB datasets (Planck, ACT, SPT)~\cite{Planck:2018vyg,AtacamaCosmologyTelescope:2025blo,SPT-3G:2025bzu} with DESI BAO measurements~\cite{DESI:2025zgx} show a systematic upward shift in $n_s$ \cite{McDonough:2025lzo}. Including CMB lensing, the final value for the spectral index was found to be:
\begin{equation}
    n_s = 0.9730 \pm 0.0026 \quad (\text{CMB-SPA+lensing+DESI})
    \label{eq:spectralindex}
\end{equation}
Although one may argue that the inclusion of DESI data is not entirely justified in view of recent discussions concerning its data analysis~\cite{Ferreira:2025lrd}, we nevertheless consider it in order to test whether our model can be pushed towards larger values of $n_s$. 

In order to fit this value, we need to reduce the flattening of the inflationary potential. As discussed in Sec.~\ref{Sec5}, the flattening arises because the volume grows along the inflationary valley, so that the slope of the potential, which scales as $\mathcal{V}^{-4/3}$, decreases at large $\phi$. The potential is therefore concave, with $\eta_V<0$ at horizon exit. The flattening also lowers $\epsilon_V$, which on its own would raise $n_s=1-6\epsilon_V+2\eta_V$, but the negative contribution of $\eta_V$ dominates. For the benchmarks of Sec.~\ref{Sec5} we find $\epsilon_V\simeq 0.003$ and $\eta_V\simeq -0.009$ at $\phi_*$, which lower $n_s$ from the value $n_s\simeq 0.975$ of the unflattened linear potential to $n_s\simeq 0.965$. A larger spectral index therefore requires a potential closer to a linear one. We obtain it by moving the decompactification point to larger values of the field, further away from horizon exit, while keeping $g_s$, $|W_0|$ and $\xi$ fixed. The price to pay is a larger value of $\epsilon_V$, and hence of $r$. To keep the scalar amplitude $A_s$ at its observed value, we instead slightly increase $A_+$. More specifically, in this section we present only the plots for $a=4/3$, while the other cases can be found in App.~\ref{app:Extending the Region of Validity of the Model}. For $a=4/3$ we keep $g_s=0.25$, $|W_0|=5$ and $\xi=0.32$ as in the Planck case, set $A_+=2.794$ and fix the decompactification point at $\phi=13.19$. For completeness, we present in Tab. \ref{tab:97min43} the results obtained from minimising the potential using the LVS approximation and from the full minimisation without assuming any approximation, while keeping the same warp factor $\epsilon$.

\begin{table}[!h]
    \centering
    \setlength{\tabcolsep}{2.5pt}
    \renewcommand{\arraystretch}{1.2}
    \begin{tabular}{c|c|c|c|c|c|c}
        & $\epsilon$ & $u$ & $\tau_+(\phi=0)$ & $\tau_+(\phi=13.19)$ & $\mathcal{V}(\phi=0)$ & $\mathcal{V}(\phi=13.19)$ \\
        \hline
        $V^{\rm (LVS)}_{4/3}$ & \multirow{2}{*}{$2.2493 \times 10^{-10}$} & $6.9136 \times 10^{-5}$ & $2.650$ & $2.751$ & $867.1$ & $1217.7$ \\
        \cline{1-1}\cline{3-7}
        $V_{4/3}$ & & $6.9136 \times 10^{-5}$ & $2.650$ & $2.751$ & $867.1$ & $1217.7$
    \end{tabular}
\caption{Results of the minimisation of $V_{(4/3)}$ for $n_s\simeq 0.973$ ($A_+=2.794$, $\phi_{\rm dec}=13.19$), in the LVS approximation and for the full minimisation with the same warp factor $\epsilon$.}
    \label{tab:97min43}
\end{table}

\begin{figure}[!htbp]
    \centering
    \begin{subfigure}[b]{0.46\textwidth}
        \includegraphics[width=\linewidth]{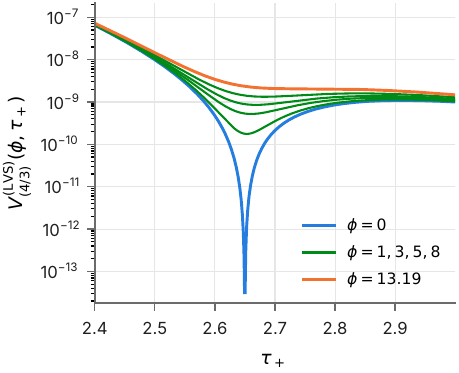}
        \subcaption{The blue line shows $V_{(4/3)}^{\rm (LVS)}(\phi=0, \tau_+)$, and the orange line corresponds to $V_{(4/3)}^{\rm (LVS)}(\phi=13.19, \tau_+)$. The remaining green lines correspond, from bottom to top, to $V_{(4/3)}^{\rm (LVS)}(\phi=1,3,5,8 \,\, , \tau_+)$.}
    \end{subfigure}
    \hfill
    \begin{subfigure}[b]{0.46\textwidth}
        \includegraphics[width=\linewidth]{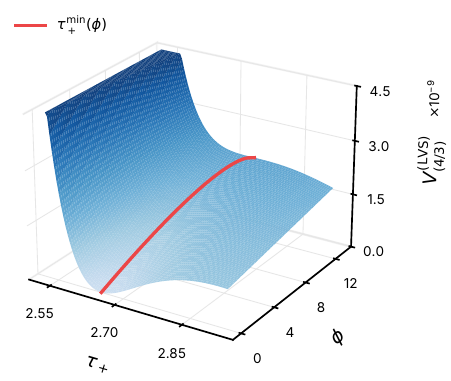}
        \caption{Plot of the potential $V_{(4/3)}^{\rm (LVS)}$ as a function of the cycle volume $\tau_+$ and the axion $\phi$. The red line follows the minimum $\tau_+^{\rm min}(\phi)$.}
    \end{subfigure}
    \caption{Plots of the potential $V_{(4/3)}^{\rm (LVS)}$ for $n_s\simeq 0.973$}
    \label{fig:9743Plot2}
\end{figure}

\begin{figure}[!htbp]
    \centering
    \includegraphics[width=\textwidth]{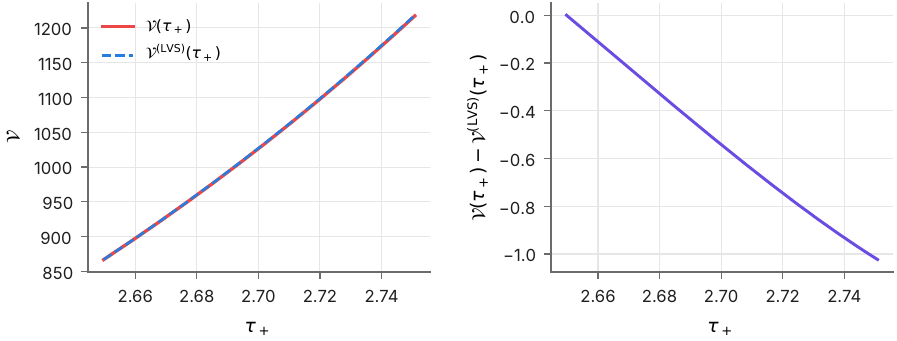}
    \caption{Plots of the value of the CY volume $\mathcal{V}$ at the minimum for $V_{(4/3)}$ for $n_s\simeq 0.973$. Left: $\mathcal{V}(\tau_+)$ (red) compared to $\mathcal{V}^{\rm (LVS)}(\tau_+)$ (blue dashed). Right: Difference $\mathcal{V}(\tau_+) - \mathcal{V}^{\rm (LVS)}(\tau_+)$.}
    \label{fig:9743Plot6}
\end{figure}

The procedure used to calculate these values is analogous to the one described in the previous sections. As in the previous cases, the LVS approximation is accurate, since the differences with respect to the full minimisation are very small. Fig.~\ref{fig:9743Plot2} summarises the results of the LVS minimisation, while Fig.~\ref{fig:9743Plot6} compares the relation between $\tau_{+}$ and $\mathcal{V}$ obtained in the LVS approximation with that obtained from the full minimisation.

\begin{figure}[!htbp]
    \centering
    \includegraphics[width=0.75\textwidth]{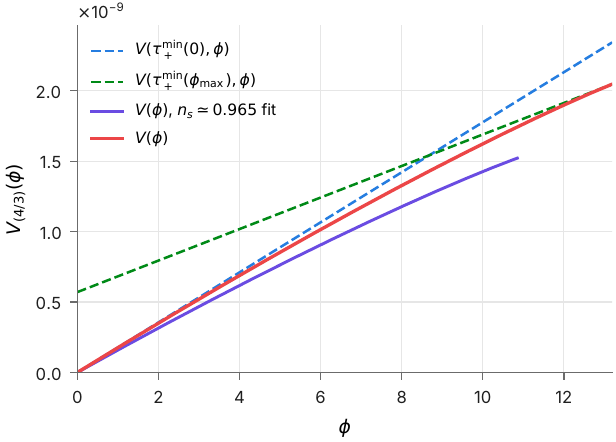}
\caption{Plot of the potential $V_{(4/3)}(\phi)$ viewed as a function of $\phi$ only. The red curve is obtained by interpolating the potential evaluated at different values of $\phi$, with $\tau_+$ fixed at its minimum. The blue dashed curve corresponds to $V^{\rm (LVS)}_{(4/3)}\big(\tau_+(0),\phi\big)$, the green dashed curve corresponds to $V^{\rm (LVS)}_{(4/3)}\big(\tau_{+}(\phi_{\rm max}),\phi\big)$, while the purple curve corresponds to $V_{(4/3)}(\phi)$ fitting $n_s\simeq 0.965$.}
    \label{fig:9743Plot3}
\end{figure}

Once the parameters in the potential are fixed, the potential can be expressed solely as a function of the inflaton field $\phi$. Fig.~\ref{fig:9743Plot3} shows that we obtain a steeper potential (red curve), with less flattening compared to the previous case (purple curve).

\begin{figure}[!htbp]
    \centering
    \includegraphics[width=\textwidth]{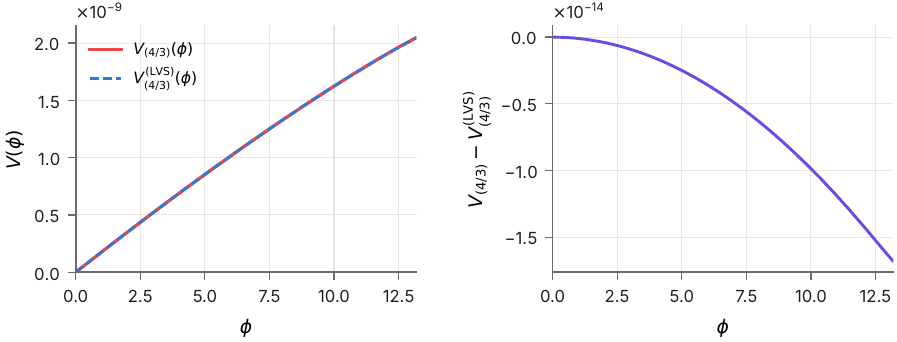}
    \caption{Left: $V_{(4/3)}(\phi)$ (red) compared to $V_{(4/3)}^{\rm (LVS)}(\phi)$ (blue dashed). Right: Difference $V_{(4/3)}(\phi) - V_{(4/3)}^{\rm (LVS)}(\phi)$.}
    \label{fig:9743Plot5}
\end{figure}

The comparison between the LVS result and the full minimisation is presented in Fig. \ref{fig:9743Plot5}.

As already pointed out, the fact that horizon exit occurs now in a region where the potential is closer to a linear potential, causes an increase in the tensor-to-scalar ratio $r$. The inflationary observables predicted by our model are shown Tab. \ref{tab:97inf} for all three uplift mechanisms considered. Note that the value of $r$ increases by approximately $0.007$ in all models compared to the previous case. 

\begin{table}[!h]
    \centering
    \begin{tabular}{c|c|c|c|c}
    & $\phi_*$ & $A_s$ & $n_s$ & $r$ \\
        \hline
        $V^{\rm (LVS)}_{4/3}$ & $10.542$ & $2.102 \times 10^{-9}$ & $0.973$ & $0.055$ \\
        \hline
        $V_{4/3}$ & $10.542$ & $2.102 \times 10^{-9}$ & $0.973$ & $0.055$ \\
        \hline
        $V^{\rm (LVS)}_{2}$ & $10.583$ & $2.099 \times 10^{-9}$ & $0.973$ & $0.056$ \\
        \hline
        $V_{2}$ & $10.583$ & $2.099 \times 10^{-9}$ & $0.973$ & $0.056$ \\
        \hline
        $V^{\rm (LVS)}_{8/3}$ & $10.612$ & $2.102 \times 10^{-9}$ & $0.973$ & $0.056$ \\
        \hline
        $V_{8/3}$ & $10.612$ & $2.102 \times 10^{-9}$ & $0.973$ & $0.056$
    \end{tabular}
        \caption{Main cosmological observables for all uplifting mechanisms, with the decompactification point chosen to reproduce $n_s\simeq 0.973$.}
        \label{tab:97inf}
\end{table}

\begin{figure}[!htbp]
    \centering
    \includegraphics[width=0.75\textwidth]{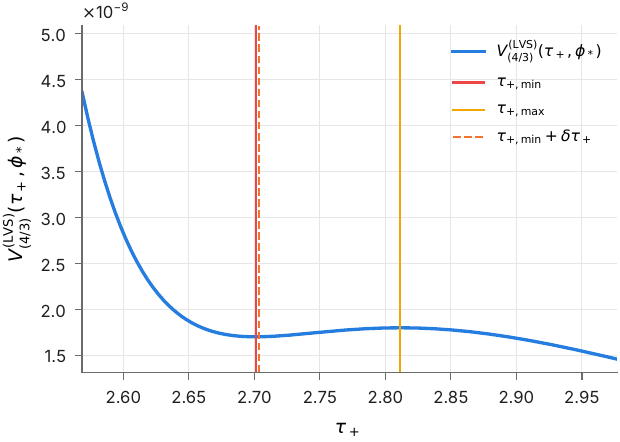}
    \caption{Plot of $V_{(4/3)}^{\rm (LVS)}(\tau_+, \phi_*)$ (blue). The local maximum and minimum are highlighted by the yellow and red vertical lines, respectively. The orange dashed line indicates $\tau_{+,{\rm min}}(\phi_*)$ shifted by the displacement $\delta\tau_+$.}
    \label{fig:9743Plot4}
\end{figure}

The model is stable against quantum diffusion, as shown in Fig.~\ref{fig:9743Plot4}, and in Tab. \ref{tab:97stab} we report the displacement values for all uplift mechanisms.

\begin{table}[!h]
    \centering
    \begin{tabular}{c|c|c|c|c}
        & $\delta\chi_*$ & $\delta\tau_+$ & $\tau_{+,{\rm min}}$ & $\tau_{+,{\rm max}}$ \\
        \hline
        $V^{\rm (LVS)}_{4/3}$ & $2.94 \times 10^{-5}$ & $2.42 \times 10^{-3}$ & $2.701$ & $2.811$ \\
        \hline
        $V^{\rm (LVS)}_{2}$ & $2.96 \times 10^{-5}$ & $2.20 \times 10^{-3}$ & $2.821$ & $2.913$ \\
        \hline
        $V^{\rm (LVS)}_{8/3}$ & $2.98 \times 10^{-5}$ & $1.01 \times 10^{-3}$ & $2.669$ & $2.748$
    \end{tabular}
\caption{Displacement due to quantum diffusion for all uplifting mechanisms.}
    \label{tab:97stab}
\end{table}

\subsection{Comparison with observations}
\label{Sec6.2}

After completing a full numerical analysis for our benchmark models, we now compare our results with the most recent data from different observations. The purpose of this comparison is to assess whether this type of construction is phenomenologically promising and whether it is worth pursuing more refined and sophisticated versions of the present model. In particular, we consider the recent analysis of \cite{Balkenhol:2025wms}, which presents combined constraints from several measurements of inflationary observables.

We find that the values of $A_s$ and $n_s$ produced by our simple model are compatible with current observational constraints. This is notable because we have used representative values for $g_s$, $A_{+}$, and $|W_0|$, together with a decompactification point at $\phi\simeq 11$-$13$, without any fine tuning.

The main issue concerns the tensor-to-scalar ratio. In all models considered, the predicted value of $r$ is close to the $2\sigma$ current experimental upper bound~\cite{BICEP:2021xfz,Balkenhol:2025wms}. One might suspect that this feature is simply due to the particular choice of parameters, such as $A_{+}$ or $|W_0|$. However, as we show in Sec.~\ref{Sec:UVscan}, scanning over all the UV parameter space of the model does not lower $r$ appreciably at fixed $n_s$. A possible way to address this problem, as discussed in the literature \cite{DAmico:2017cda,DAmico:2021vka,DAmico:2021fhz}, is to include higher-derivative kinetic terms which can further suppress the value of $r$. We leave the study of this possibility for future work.

\begin{figure}[!htbp]
    \centering
    \includegraphics[width=\textwidth]{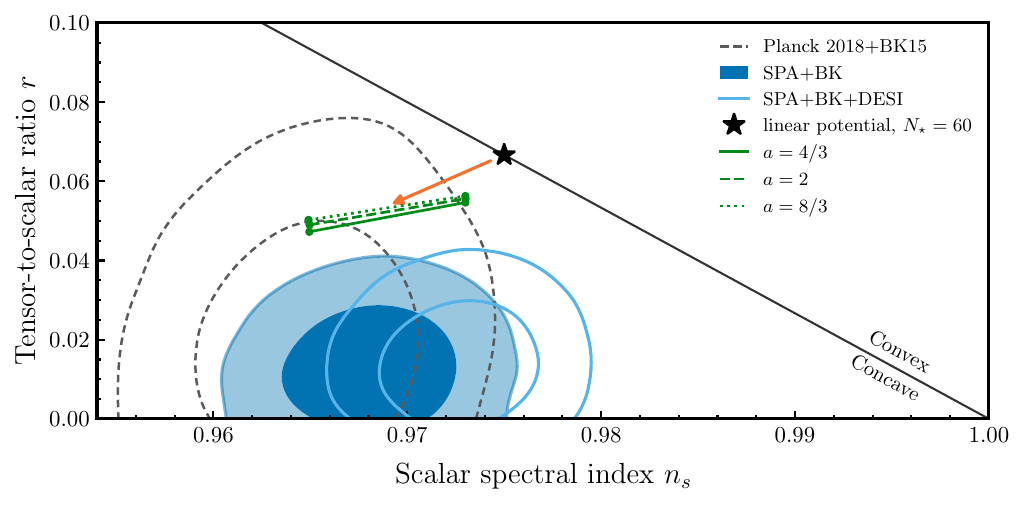}
\caption{Observational $68\%$ and $95\%$ contours from Planck 2018 temperature, polarisation and lensing data combined with BK15~\cite{Planck:2018jri} (dashed) and from the SPA+BK (filled) and SPA+BK+DESI (lines) analyses of~\cite{Balkenhol:2025wms}, the latter reproduced from Fig.~1 of that paper; in all cases $r$ is evaluated at $k=0.05\,{\rm Mpc}^{-1}$. The green lines show the predictions of our model for the three uplift mechanisms ($a=4/3$ solid, $a=2$ dashed, $a=8/3$ dotted); each line connects the baseline regime with $n_s\simeq 0.965$ to the regime with $n_s\simeq 0.973$ of Sec.~\ref{Sec6}. The star marks the unflattened linear potential with $N_\star=60$, and the arrow indicates the effect of moduli-induced flattening, which lowers the tensor-to-scalar ratio and moves the predictions closer to the observationally preferred region. The black line separates concave from convex potentials.}
    \label{fig:money_plot}
\end{figure}

It is nevertheless important to emphasize the role of the flattening effect induced by moduli stabilisation. Without this flattening, we would have obtained $r\simeq 0.067$~\cite{McAllister:2008hb}, a value that cannot be made compatible with observations by the corrections discussed above alone. As shown in Fig.~\ref{fig:money_plot}, the flattening mechanism lowers the tensor-to-scalar ratio for a given value of the spectral index. For $n_s\simeq 0.965$ the resulting predictions for $a=4/3$ and $a=2$ lie within the $68\%$ region of Planck 2018 combined with BK15 (slightly outside the $68\%$ region for $a=8/3$), but outside the $95\%$ regions of the more recent SPA+BK and SPA+BK+DESI analyses, while for $n_s\simeq 0.973$ they lie outside all these regions.

A key lesson from this class of models is that increasing $n_s$ typically comes at the price of increasing $r$. This correlation makes it difficult to simultaneously fit larger values of $n_s$ and sufficiently small values of the tensor-to-scalar ratio. Nevertheless, given the simplicity of our description, the relatively simple compactification geometry, the broad range of uplift mechanisms considered, and the small amount of fine tuning required to obtain these results, we regard the outcome as encouraging. For these reasons, this class of models remains phenomenologically relevant and worthy of further investigation.

\section{Scan of the UV parameter space}
\label{Sec:UVscan}

In the previous sections the UV parameters have been fixed to representative values. We now ask how low the tensor-to-scalar ratio can be made, within the $a=4/3$ uplift, by varying all the UV parameters of the model while reproducing the observed values of $A_s$ and $n_s$ and satisfying all theoretical constraints. The UV parameter space is 8D since we vary: 
\begin{equation}
a_+=\frac{2\pi}{N}\qquad k_{111}\qquad \xi\qquad g_s\qquad |W_0|\qquad A_+\qquad \epsilon \qquad u 
\end{equation}
The last two are traded for the Minkowski vacuum condition at $\phi=0$ and the decompactification point $\phi_{\rm dec}$ via (\ref{eq:LVS43Up}). As in Sec.~\ref{Sec5}, we require $60$ e-folds of inflation, and we use the LVS relation and $e^{\tilde K}=1$. For general $a_+$ and $k_{111}$ the coefficients of the LVS potential read:
\begin{equation}
\lambda = 8\sqrt{k_{111}}\,a_+^2 A_+^2\,,\qquad \mu = 4a_+|W_0|A_+\,,\qquad \nu=\frac{3\hat\xi|W_0|^2}{4}\,,
\end{equation}
and, using the variable $x\equiv a_+\tau_+\gg 1$, the LVS relation (\ref{VolExact}) generalises to:
\begin{equation}
\mathcal{V}(\tau_+)=\frac{\mu}{2\lambda}\,h(x)\,\sqrt{\tau_+}\,e^{a_+\tau_+}\,,\qquad h(x)\equiv\frac{1-1/x}{1-1/(4x)}\,.
\label{eq:VolExactGen}
\end{equation}

\subsection{Reduction to a single UV combination}

Substituting (\ref{eq:VolExactGen}) into the potential, the LVS part becomes:
\begin{equation}
V_{\rm LVS}=\frac{\lambda^2}{\mu}\,e^{-3x}\left[\frac{2}{h(x)}-\frac{4}{h(x)^2}+\frac{3C}{x^{3/2}h(x)^3}\right],\qquad
C\equiv \frac{a_+^{3/2}\sqrt{k_{111}}\,\xi}{g_s^{3/2}}\,.
\label{eq:Cdef}
\end{equation}
For $\phi\gg 0.01$, which holds throughout the observable part of inflation, the NS5-brane term is linear in $\phi$, $V_{\rm NS5}\simeq\sqrt{g_s^3\epsilon}\,\tau_+^{-1/4}\mathcal{V}^{-4/3}\phi$. Since the uplift term $u/\mathcal{V}^{4/3}$ has the same volume dependence, the full potential takes the form
\begin{equation}
V_{(4/3)}^{\rm (LVS)}(\phi,x)\simeq\frac{\lambda^2}{\mu}\left[e^{-3x}\left(\frac{2}{h}-\frac{4}{h^2}+\frac{3C}{x^{3/2}h^3}\right)+\frac{e^{-4x/3}}{x^{2/3}h^{4/3}}\left(\hat u+\frac{\hat\epsilon}{x^{1/4}}\,\phi\right)\right],
\label{eq:Vscaling}
\end{equation}
where $\hat\epsilon$ and $\hat u$ are fixed combinations of $\epsilon$, $u$ and the UV parameters. The conditions (\ref{eq:LVS43Up}) determine $\hat\epsilon$ and $\hat u$ in terms of $C$ and $\phi_{\rm dec}$. Hence the shape of the inflationary potential, and therefore $n_s$ and $r$, depend on the UV parameters only through $C$ and $\phi_{\rm dec}$. Equivalently, $C$ fixes the leading order value $a_+\tau_+\simeq(3C/2)^{2/3}$ of the LVS minimum. The remaining parameters only set the overall scale and the volume:
\begin{equation}
A_s\propto\frac{\lambda^2}{\mu}=\frac{16\,k_{111}\,a_+^3A_+^3}{|W_0|}\,,\qquad
\mathcal{V}=\frac{|W_0|}{4a_+^{3/2}\sqrt{k_{111}}\,A_+}\,h(x)\,\sqrt{x}\,e^{x}\,.
\label{eq:AsVolscaling}
\end{equation}
We have verified this numerically for four very different sets of UV parameters with the same value of $C$, keeping $\phi_{\rm dec}=10.85$; as shown in Tab.~\ref{tab:Ctest}, they give identical values of $\phi_*$, $n_s$ and $r$, while $A_s$ changes according to (\ref{eq:AsVolscaling}).
\begin{table}[!h]
    \centering
    \begin{tabular}{c|c|c|c|c|c|c|c|c|c}
        $N$ & $k_{111}$ & $\xi$ & $g_s$ & $A_+$ & $|W_0|$ & $\phi_*$ & $n_s$ & $r$ & $A_s$ \\
        \hline
        $2$ & $1$ & $0.3200$ & $0.25$ & $2.531$ & $5$ & $10.3794$ & $0.96495$ & $0.04725$ & $2.10\times 10^{-9}$ \\
        \hline
        $1$ & $1$ & $0.1487$ & $0.30$ & $7$ & $2$ & $10.3794$ & $0.96495$ & $0.04725$ & $8.89\times 10^{-7}$ \\
        \hline
        $3$ & $4$ & $0.2103$ & $0.20$ & $0.8$ & $9$ & $10.3794$ & $0.96495$ & $0.04725$ & $4.37\times 10^{-11}$ \\
        \hline
        $4$ & $9$ & $0.4998$ & $0.35$ & $1.5$ & $0.5$ & $10.3794$ & $0.96495$ & $0.04725$ & $4.92\times 10^{-9}$
    \end{tabular}
    \caption{Four sets of UV parameters with the same value of $C$ in (\ref{eq:Cdef}) and $\phi_{\rm dec}=10.85$. The first line is the benchmark of Sec.~\ref{Sec4}. The inflationary observables $n_s$ and $r$ coincide, while $A_s$ scales as in (\ref{eq:AsVolscaling}).}
    \label{tab:Ctest}
\end{table}

\begin{table}[!t]
    \centering
    \begin{tabular}{c|c|c}
        $a_+\tau_+(\phi=0)$ & $r\;(n_s=0.965)$ & $r\;(n_s=0.973)$ \\
        \hline
$5.02$ & $0.04695$ & $0.05445$ \\
        $5.63$ & $0.04704$ & $0.05451$ \\
        $6.63$ & $0.04715$ & $0.05458$ \\
        $8.62$ & $0.04729$ & $0.05466$ \\
        $10.62$ & $0.04738$ & $0.05472$ \\
        $16.61$ & $0.04752$ & $0.05480$ \\
        $20.61$ & $0.04757$ & $0.05483$
    \end{tabular}
\caption{Tensor-to-scalar ratio for $V_{(4/3)}$ as a function of $a_+\tau_+$, evaluated at the minimum for $\phi=0$, for the two values of $n_s$ considered in this paper. The row $a_+\tau_+=5.02$ corresponds to the benchmark of Tab.~\ref{tab:bestUV}.}
    \label{tab:rscan}
\end{table}

The scan therefore reduces to a one-parameter problem: for each value of $a_+\tau_+$, $\phi_{\rm dec}$ is fixed by $n_s$, and $A_+$ and $|W_0|$ are then fixed by $A_s$ and the desired volume. The results for $n_s=0.965$~\cite{Planck:2018jri} and for $n_s=0.973$, as in (\ref{eq:spectralindex}), are shown in Tab.~\ref{tab:rscan}. At fixed $n_s$, $r$ increases monotonically with $a_+\tau_+$, but only very mildly: over the range $5\lesssim a_+\tau_+\lesssim 21$ it changes by about $1\%$ ($1.3\%$ for $n_s=0.965$ and $0.7\%$ for $n_s=0.973$). The reason is that, for all values of $C$, the volume grows by roughly the same factor, $\mathcal{V}(\phi_{\rm dec})/\mathcal{V}(\phi=0)\simeq 1.40$, before the minimum in $\tau_+$ is lost. The flattening of the inflationary potential near the decompactification point is therefore essentially universal.

\subsection{Lowest tensor-to-scalar ratio for $n_s\simeq 0.965$ and $n_s\simeq 0.973$}

We impose the following theoretical constraints:
\begin{itemize}
\item Control over higher non-perturbative corrections: $a_+\tau_+\geq 5$ (i.e.\ $e^{-a_+\tau_+}\lesssim 0.01$), and $\tau_+\geq 1$;

\item Weak string coupling: $g_s\leq 0.3$, and natural values of the superpotential parameters, $0.1\leq A_+\leq 10$ and $0.1\leq|W_0|\leq 10$;

\item Control over the $\alpha'$ expansion: $\mathcal{V}\geq 100$ and $\hat\xi/\mathcal{V}\leq 10^{-2}$;

\item Hierarchy $\epsilon\ll u\ll 1$ of Sec.~\ref{Sec4}: implemented as $u\leq 0.1$ and $\epsilon/u\leq 0.01$;

\item Discrete UV data: $a_+=2\pi/N$ with $N\in\mathbb{N}$, $k_{111}\in\mathbb{N}$, and $\xi=\zeta(3)|\chi|/(2(2\pi)^3)$ with $\chi=2(h^{1,1}-h^{2,1})$ and $h^{1,1}=3$, so that $\xi\simeq 4.85\times 10^{-3}\,(h^{2,1}-3)$ with $h^{2,1}\in\mathbb{N}$;

\item At horizon exit $\phi_*$, all moduli heavier than the Hubble scale: $m_{\rm light}\geq\frac32 H$, where the moduli masses are computed from the full two-field Hessian in canonical normalisation, $\chi_{\mathcal V}=\sqrt{2/3}\,\ln\mathcal{V}$ and $K_{T_+\overline{T}_+}=3\alpha\gamma_+/(8\mathcal{V}\sqrt{\tau_+})=1/(8\sqrt{k_{111}\tau_+}\,\mathcal{V})$;

\item Stability against quantum diffusion (cf.\ Sec.~\ref{Sec5}): $\delta\tau_+\leq 0.1\,(\tau_{+,{\rm max}}-\tau_{+,{\rm min}})$ with $\delta\tau_+=2\,k_{111}^{1/4}\mathcal{V}^{1/2}\tau_+^{1/4}\,\delta\chi_*$, and $H\leq 0.1\,M_{\rm KK}$ with $M_{\rm KK}\sim M_P/\mathcal{V}^{2/3}$.
\end{itemize}

Since $r$ increases with $a_+\tau_+$, the lowest value is obtained at the boundary $a_+\tau_+=5$ of the instanton expansion, where we find:
\begin{equation}
r_{\rm min}\simeq 0.0470\quad (n_s=0.965)\,,\qquad\qquad r_{\rm min}\simeq 0.0545\quad (n_s=0.973)\,.
\end{equation}
This is only $0.6\%$ below the benchmark of Sec.~\ref{Sec4}, for which $a_+\tau_+\simeq 8.3$. Imposing the stronger condition $a_+\tau_+\geq 2\pi$, or requiring $A_+\geq 1$, raises the minimum only to $r\simeq 0.0471$. Even ignoring the instanton constraint, $r$ decreases only to $r\simeq 0.0465$ at $a_+\tau_+\simeq 3.2$. Within this setup, the UV parameters therefore cannot lower $r$ appreciably at fixed $n_s$.

The boundary $a_+\tau_+=5$ can be realised in several ways consistent with all the constraints. Some examples with $g_s=0.25$, $k_{111}=1$ and $\mathcal{V}\simeq 10^3$ are listed in Tab.~\ref{tab:realisations}. The requirement $A_+\geq 0.1$ selects $N\geq 3$, since at fixed volume and $a_+\tau_+$ the value of $A_+$ needed for $A_s$ scales as $A_+\propto a_+^{-3/4}k_{111}^{-1/4}\sqrt{\mathcal{V}}\,e^{a_+\tau_+}$.

\begin{table}[!t]
    \centering
    \begin{tabular}{c|c|c|c|c|c}
        $N$ & $h^{2,1}$ & $\xi$ & $A_+$ & $|W_0|$ & $r$ \\
        \hline
        $3$ & $55$ & $0.2520$ & $0.109$ & $4.64$ & $0.0470$ \\
        \hline
        $4$ & $83$ & $0.3877$ & $0.135$ & $3.74$ & $0.0470$ \\
        \hline
        $5$ & $115$ & $0.5428$ & $0.160$ & $3.16$ & $0.0470$ \\
        \hline
        $6$ & $150$ & $0.7124$ & $0.183$ & $2.76$ & $0.0470$ \\
        \hline
        $7$ & $188$ & $0.8965$ & $0.204$ & $2.46$ & $0.0470$ \\
        \hline
        $8$ & $229$ & $1.0952$ & $0.226$ & $2.23$ & $0.0470$
    \end{tabular}
    \caption{UV realisations of the lowest tensor-to-scalar ratio for $V_{(4/3)}$ with $n_s=0.965$, $A_s=2.1\times 10^{-9}$, $g_s=0.25$, $k_{111}=1$, $\phi_{\rm dec}=10.85$ and $\mathcal{V}(\phi=0)\simeq 10^3$. In all cases $a_+\tau_+(\phi=0)\simeq 5.0$ and all the constraints listed above are satisfied.}
    \label{tab:realisations}
\end{table}

We have analysed in detail the realisation with $N=5$, $h^{2,1}=115$, $g_s=0.25$ and $k_{111}=1$, for both values of $n_s$. The results are summarised in Tab.~\ref{tab:bestUV}. 
The full minimisation, with $\mathcal{V}$ and $\tau_+$ treated as independent fields, reproduces the values obtained with the LVS relation to all the digits shown. The lightest modulus, predominantly the volume mode, has $m_{\rm light}\simeq 2.4\,H$ ($4.2\,H$) at horizon exit for $n_s=0.965$ ($0.973$). The heavier one has $m\sim 10^3 H$. Quantum diffusion displaces $\tau_+$ by $2.3\%$ ($1.1\%$) of the distance to the barrier. Moreover, $\hat\xi/\mathcal{V}\simeq 4\times 10^{-3}$, $\epsilon/u\sim 5\times 10^{-6}$ and $H/M_{\rm KK}\simeq 3\times 10^{-3}$.

\begin{table}[!t]
    \centering
    \begin{tabular}{c|c|c}
         & $n_s=0.965$ & $n_s=0.973$ \\
        \hline
        $A_+$ & $0.160$ & $0.186$ \\
        $|W_0|$ & $3.16$ & $3.68$ \\
        $\phi_{\rm dec}$ & $10.85$ & $13.23$ \\
        $\epsilon$ & $3.26\times 10^{-10}$ & $4.01\times 10^{-10}$ \\
        $u$ & $6.34\times 10^{-5}$ & $8.57\times 10^{-5}$ \\
        $\tau_+(\phi=0)$ & $3.993$ & $3.993$ \\
        $\tau_+(\phi=\phi_{\rm dec})$ & $4.235$ & $4.235$ \\
        $\mathcal{V}(\phi=0)$ & $1000$ & $1002$ \\
        $\mathcal{V}(\phi=\phi_{\rm dec})$ & $1411$ & $1413$ \\
        $\phi_*$ & $10.366$ & $10.533$ \\
        $A_s$ & $2.09\times 10^{-9}$ & $2.09\times 10^{-9}$ \\
        $r$ & $0.04695$ & $0.05445$ \\
        $m_{\rm light}/H$ at $\phi_*$ & $2.4$ & $4.2$ \\
        $\delta\tau_+/(\tau_{+,{\rm max}}-\tau_{+,{\rm min}})$ & $0.023$ & $0.011$
    \end{tabular}
    \caption{Lowest-$r$ benchmark for $V_{(4/3)}$: $a_+=2\pi/5$, $k_{111}=1$, $g_s=0.25$, $\xi=0.543$ ($h^{2,1}=115$), with $a_+\tau_+(\phi=0)=5.02$.}
    \label{tab:bestUV}
\end{table}

\subsection{The $r$-$n_s$ relation}

Since $r$ depends so weakly on the UV parameters, the only significant freedom is the position of the decompactification point. For each UV point of the scan above, $\phi_{\rm dec}$ has been determined by the required value of $n_s$. Since $n_s$ increases monotonically with $\phi_{\rm dec}$, a different choice of $\phi_{\rm dec}$ corresponds to a different spectral index. Varying $\phi_{\rm dec}$ for the benchmark of Tab.~\ref{tab:bestUV}, with $A_+$ and $|W_0|$ readjusted to keep $A_s$ and $\mathcal{V}\simeq 10^3$ fixed, gives the $r$-$n_s$ relation of the model, shown in Tab.~\ref{tab:rns}.

\begin{table}[!t]
    \centering
    \begin{tabular}{c|c|c|c|c}
        $\phi_{\rm dec}$ & $n_s$ & $r$ & $m_{\rm light}/H$ & $\delta\tau_+/(\tau_{+,{\rm max}}-\tau_{+,{\rm min}})$ \\
        \hline
$10.45$ & $0.9500$ & $0.0433$ & $1.65$ & $0.042$ \\
        $10.55$ & $0.9571$ & $0.0445$ & $1.90$ & $0.033$ \\
        $10.70$ & $0.9622$ & $0.0459$ & $2.18$ & $0.026$ \\
        $10.85$ & $0.9650$ & $0.0467$ & $2.40$ & $0.023$ \\
        $11.00$ & $0.9668$ & $0.0478$ & $2.58$ & $0.020$ \\
$12.00$ & $0.9714$ & $0.0517$ & $3.46$ & $0.014$ \\
        $13.23$ & $0.9730$ & $0.0545$ & $4.20$ & $0.011$ \\
        $15.00$ & $0.9739$ & $0.0569$ & $5.03$ & $0.009$
    \end{tabular}
\caption{The $r$-$n_s$ relation for $V_{(4/3)}$, obtained by varying the decompactification point for the benchmark of Tab.~\ref{tab:bestUV} ($a_+\tau_+=5$, $\mathcal{V}\simeq 10^3$, $A_s=2.1\times 10^{-9}$). The last two columns show the mass of the lightest modulus and the quantum diffusion of $\tau_+$ at horizon exit. Up to the mild dependence on $a_+\tau_+$ shown in Tab.~\ref{tab:rscan}, the relation between $n_s$ and $r$ holds for all choices of the UV parameters.}
    \label{tab:rns}
\end{table}

As $\phi_{\rm dec}$ decreases, the flattening becomes stronger and both $n_s$ and $r$ decrease. At the same time the decompactification point approaches horizon exit, so the volume modulus becomes lighter at $\phi_*$ and quantum diffusion becomes more important. The constraint $m_{\rm light}\geq\frac32 H$ is violated for $\phi_{\rm dec}<10.40$, i.e.\ for $n_s<0.944$ and $r<0.043$. Quantum diffusion remains below $10\%$ of the distance to the barrier over the whole range. For $\phi_{\rm dec}<10.29$, inflation cannot last for 60 e-folds before the decompactification point is reached. In the opposite limit $\phi_{\rm dec}\to\infty$, the prediction of the unflattened linear potential, $n_s\simeq 0.975$ and $r\simeq 0.067$, is recovered.

If $n_s$ is only required to lie within the observational ranges, rather than at the central values, the lowest $r$ is obtained at the lower edge of the allowed interval. The corresponding values are listed in Tab.~\ref{tab:nsrange} for the Planck result $n_s=0.9649\pm 0.0042$~\cite{Planck:2018jri} and for the CMB-SPA+lensing+DESI result (\ref{eq:spectralindex}). Within $2\sigma$ we find $r\simeq 0.044$ for Planck and $r\simeq 0.049$ for CMB-SPA+lensing+DESI, with all theoretical constraints satisfied. The upper end of the CMB-SPA+lensing+DESI range cannot be reached, since $n_s<0.975$ for any finite $\phi_{\rm dec}$.

\begin{table}[!t]
    \centering
    \begin{tabular}{c|c|c|c|c|c}
        Data set & $n_s$ & $\phi_{\rm dec}$ & $r$ & $m_{\rm light}/H$ & $\delta\tau_+/(\tau_{+,{\rm max}}-\tau_{+,{\rm min}})$ \\
        \hline
        Planck, $-2\sigma$ & $0.9565$ & $10.54$ & $0.0444$ & $1.88$ & $0.034$ \\
        Planck, $-1\sigma$ & $0.9607$ & $10.64$ & $0.0454$ & $2.08$ & $0.028$ \\
        Planck, central & $0.9649$ & $10.84$ & $0.0469$ & $2.39$ & $0.023$ \\
        Planck, $+1\sigma$ & $0.9691$ & $11.33$ & $0.0494$ & $2.92$ & $0.017$ \\
        Planck, $+2\sigma$ & $0.9733$ & $13.67$ & $0.0552$ & $4.42$ & $0.010$ \\
        SPA+DESI, $-2\sigma$ & $0.9678$ & $11.12$ & $0.0485$ & $2.71$ & $0.019$ \\
        SPA+DESI, $-1\sigma$ & $0.9704$ & $11.64$ & $0.0506$ & $3.18$ & $0.015$ \\
        SPA+DESI, central & $0.9730$ & $13.23$ & $0.0545$ & $4.20$ & $0.011$
    \end{tabular}
    \caption{Predictions of $V_{(4/3)}$ for the benchmark of Tab.~\ref{tab:bestUV} when $\phi_{\rm dec}$ is chosen to reproduce the central value or the $1\sigma$ and $2\sigma$ edges of the Planck~\cite{Planck:2018jri} and CMB-SPA+lensing+DESI (\ref{eq:spectralindex}) determinations of $n_s$.}
    \label{tab:nsrange}
\end{table}

We conclude that, for the $a=4/3$ uplift, the moduli-induced flattening yields a robust prediction, $r\simeq 0.047$ for $n_s\simeq 0.965$ and $r\simeq 0.054$ for $n_s\simeq 0.973$, which is insensitive to the details of the compactification. Allowing $n_s$ to vary within the $2\sigma$ observational ranges lowers this to $r\simeq 0.044$ for Planck and $r\simeq 0.049$ for CMB-SPA+lensing+DESI. Lowering $r$ significantly would require ingredients beyond the present setup, such as a different uplifting mechanism or the higher-derivative kinetic terms discussed in Sec.~\ref{Sec6.2}.

\begin{figure}[!t]
    \centering
    \includegraphics[width=\textwidth]{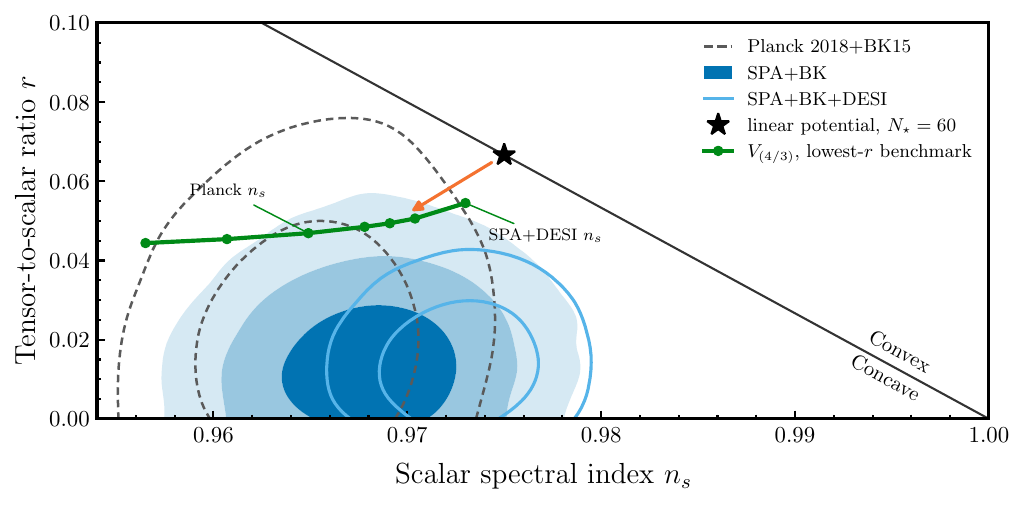}
\caption{Observational $68\%$ and $95\%$ contours from Planck 2018 temperature, polarisation and lensing data combined with BK15~\cite{Planck:2018jri} (dashed) and from the SPA+BK (filled) and SPA+BK+DESI (lines) analyses of~\cite{Balkenhol:2025wms}, the latter reproduced from Fig.~1 of that paper; for SPA+BK the $99.7\%$ region is also shown (palest shade). In all cases $r$ is evaluated at $k=0.05\,{\rm Mpc}^{-1}$. The green line shows the prediction of $V_{(4/3)}$ for the lowest-$r$ benchmark of Tab.~\ref{tab:bestUV}, with $\phi_{\rm dec}$ chosen to reproduce the values of $n_s$ in Tab.~\ref{tab:nsrange}; the labelled points correspond to the central values of $n_s$ from Planck and CMB-SPA+lensing+DESI. The star marks the unflattened linear potential with $N_\star=60$, and the arrow indicates the effect of moduli-induced flattening. The black line separates concave from convex potentials.}
    \label{fig:rns_scan}
\end{figure}

Fig.~\ref{fig:rns_scan} compares these predictions with current observational constraints in the $(n_s,r)$ plane. The prediction at the Planck central value lies within the $68\%$ region of Planck 2018 combined with BK15~\cite{Planck:2018jri}, and all the predictions from the $-1\sigma$ edge of Planck up to the $-1\sigma$ edge of CMB-SPA+lensing+DESI lie within its $95\%$ region. The more recent analysis of~\cite{Balkenhol:2025wms}, which combines Planck, SPT-3G, ACT and BK18 data, is considerably more constraining, giving $r<0.034$ at $95\%$ CL, with $95\%$ regions in the $(n_s,r)$ plane extending only up to $r\simeq 0.041$ (SPA+BK) and $r\simeq 0.043$ (SPA+BK+DESI). Even the lowest value, $r\simeq 0.044$, obtained at the $-2\sigma$ edge of Planck therefore lies outside the $95\%$ regions of both analyses. The predictions are, however, compatible with SPA+BK at $3\sigma$: the predictions for $0.965\lesssim n_s\lesssim 0.970$ lie within its $99.7\%$ region.

\section{Conclusions}
\label{Concl}

In this work we have shown, with explicit numerical calculations, that NS5-brane axion monodromy inflation can be embedded in type IIB string compactifications with full stabilisation of the K\"ahler moduli, and that the backreaction of the stabilised moduli flattens the inflaton potential. The K\"ahler moduli are stabilised within LVS~\cite{Balasubramanian:2005zx,Conlon:2005ki}, which relies on the leading $\alpha'^3$ correction to the K\"ahler potential~\cite{Becker:2002nn} and, unlike KKLT~\cite{Kachru:2003aw}, does not require the flux superpotential to be tuned to $|W_0|\ll 1$. Once the backreaction of the moduli is taken into account, the observed amplitude and spectral index of the scalar perturbations can be reproduced with natural values of the UV parameters $g_s$, $|W_0|$, $A_+$ and $\xi$, with the decompactification point chosen to reproduce $n_s$. The inflationary scale is set by the warp factor of the throat, while the uplift is tuned only to cancel the vacuum energy at the end of inflation, as in any model of inflation.

For the three uplift mechanisms, $\mathcal{V}^{-4/3}$, $\mathcal{V}^{-2}$ and $\mathcal{V}^{-8/3}$, we reproduce $A_s\simeq 2.1\times 10^{-9}$ together with $n_s\simeq 0.965$ in the baseline regime, or $n_s\simeq 0.973$ in the regime of Sec.~\ref{Sec6}, with tensor-to-scalar ratios $r\simeq 0.047$-$0.050$ and $r\simeq 0.055$-$0.056$, respectively. Hence, for all uplifts, $A_s$ and $n_s$ can be matched to observations, provided the required values of the warp factor and of the uplift parameter can be realised in an explicit flux compactification, while $r$ is slightly larger than the latest observational bounds.

The scan of the UV parameter space in Sec.~\ref{Sec:UVscan} shows that this conclusion is robust. For the $a=4/3$ uplift, $n_s$ and $r$ depend on the UV parameters only through the single combination $C$ in (\ref{eq:Cdef}) and the decompactification point, and only very mildly on $C$. Imposing all the theoretical constraints, the lowest tensor-to-scalar ratio is $r\simeq 0.047$ for $n_s\simeq 0.965$ and $r\simeq 0.054$ for $n_s\simeq 0.973$, decreasing to $r\simeq 0.044$ at the lower $2\sigma$ edge of the Planck range. The prediction at the Planck central value lies within the $68\%$ region of Planck 2018 combined with BK15, but all the predictions lie outside the $95\%$ regions of the latest SPA+BK and SPA+BK+DESI analyses~\cite{Balkenhol:2025wms}, although for $0.965\lesssim n_s\lesssim 0.970$ they remain within the $99.7\%$ region of SPA+BK.

Our results are promising, but the main limitation of our analysis lies in its simplicity. Lowering $r$ even further would require ingredients beyond the present setup, such as a different uplifting mechanism or higher-derivative kinetic terms for the inflaton~\cite{DAmico:2017cda,DAmico:2021vka,DAmico:2021fhz}, which can further suppress the tensor-to-scalar ratio. Higher instanton corrections, on the other hand, are under control in our setup, since they are suppressed by $e^{-a_+\tau_+}\lesssim 0.01$.

There is one final source of tension that we should point out. The warped bifurcated throat geometry needed to realise NS5-brane axion monodromy leads to an axion decay constant $f\sim\sqrt{\epsilon}/\mathcal{V}^{1/3}$ for the $C_2$-axion that drives inflation. Our benchmark points require a parent-throat warp factor $\sqrt{\epsilon}\sim 10^{-5}$ at a stabilised volume $\mathcal{V}\sim 10^3$ (and $\sqrt{\epsilon}\sim 10^{-6}$ at $\mathcal{V}\sim 10^2$ for $a=8/3$). Including the numerical factors of the warped decay constant, this gives $f\sim 10^{-7}M_P$ ($f\sim 10^{-8}M_P$ for $a=8/3$). Since a canonically normalised field range $\Delta\phi\simeq 10\,M_P$ is needed for 60 e-folds of slow-roll inflation, successful inflation at our benchmark points requires $\mathcal{O}(10^7$-$10^8)$ axion windings, i.e.\ $2\pi$-periods of the axion. This large winding charge controls, among other things, the induced D3-brane charge and its backreaction on the bifurcated throat geometry~\cite{McAllister:2008hb,Flauger:2009ab,Conlon:2011qp,Retolaza:2015sta,McAllister:2016vzi,Hebecker:2018yxs,Carta:2020ohw,Carta:2021uwv}, which goes beyond the backreaction from volume moduli stabilisation considered here. A wider scan for realisations with weaker warping, and hence smaller winding charge, may therefore be necessary; we leave this for future work.

Despite this open issue, our work provides, to our knowledge, the first explicit embedding of NS5-brane axion monodromy inflation in a setup with full moduli stabilisation in LVS, including the flattening of the inflaton potential induced by the backreaction of the stabilised moduli.

\acknowledgments
FC is supported by FCT-Portugal scholarship with reference No. 2024.00746.BD. Research partially funded by Fundação para a Ciência e Tecnologia (FCT), Portugal, through grant No. UID/4459/2025. AW is partially supported by the Deutsche Forschungsgemeinschaft under Germany’s Excellence Strategy - EXC 2121 “Quantum Universe” - 390833306, by the Deutsche Forschungsgemeinschaft through a German-Israeli Project Cooperation (DIP) grant “Holography and the Swampland”, and by the Deutsche Forschungsgemeinschaft through the Collaborative Research Center SFB1624  “Higher Structures, Moduli Spaces, and Integrability’'. We made use of AI (Claude Opus 5.5) to assist in particular in the parameter scan of Sec. \ref{Sec:UVscan}, but the authors take responsibility for all the results.

\newpage

\appendix

\section{Uplifting}

In this appendix we present the numerical values of the parameters for the uplift cases $a=2$ and $a=8/3$, as discussed in the main text.

\subsection{$V^{(2)}_{\rm up}$}
\label{app:V(2)_up}

Let us consider the uplifted potential for $a=2$ in the LVS approximation:
\begin{eqnarray}
V_{(2)}^{\rm (LVS)}(\phi, \tau_+) &=& \frac{\lambda}{\mathcal{V}(\tau_+)}\sqrt{\tau_{+}}\,e^{-2\pi \tau_{+}}-\frac{\mu}{\mathcal{V}(\tau_+)^2} \tau_{+}\, e^{-\pi\tau_{+}}+ \frac{\nu}{\mathcal{V}(\tau_+)^3} \nonumber \\
&+& \frac{\epsilon \, g_s \sqrt{\tau_+}}{\mathcal{V}(\tau_+)^{5/3}} \sqrt{1 + \frac{g_s\,  \mathcal{V}(\tau_+)^{2/3}}{\epsilon\,\tau_+^{3/2}} \,\phi^2}+\frac{u}{\mathcal{V}(\tau_+)^{2}}
\end{eqnarray}
For this computation, we keep $|W_0|=5$, $g_s=0.25$ and $\xi=0.32$, choose $A_+=4.811$ to reproduce the observed scalar amplitude and fix the decompactification point at $\phi=10.85$. As in the previous case, this allows us to determine $\epsilon$ and $u$ by solving the system \eqref{eq:LVS43Up} with the substitution $4/3\mapsto 2$. We find
\begin{equation*}
    \begin{array}{ccc}
        \epsilon & = & 1.3964 \times 10^{-10}\\
        u & = & 1.2158 \times 10^{-2}
    \end{array} \qquad
    \begin{array}{rclcrcl}
        \tau_{+}(\phi=0)& \simeq & 2.775 & & \;\;\;\;\;\;\mathcal{V}(\phi=0) & \simeq & 767.3\\
        \tau_{+}(\phi=10.85)& \simeq & 2.863 & & \;\;\;\;\;\;\mathcal{V}(\phi=10.85) & \simeq & 1029.9
    \end{array}
\end{equation*}
We see that a larger uplifting term is required, since the uplifting term is more strongly volume-suppressed than in the previous case. Furthermore, the larger value of $A_+$ needed to reproduce $A_s$ leads to a somewhat smaller overall volume, despite the slightly larger $4$-cycle volume. 

\begin{figure}[!t]
    \centering
    \begin{subfigure}[b]{0.45\textwidth}
        \includegraphics[width=\linewidth]{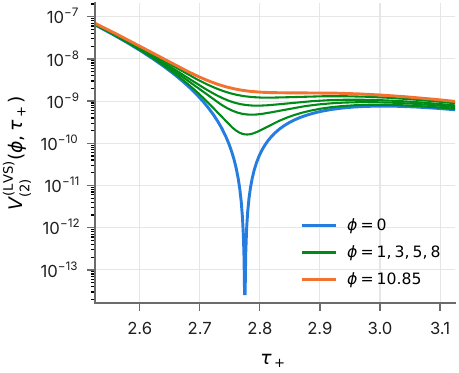}
        \caption{The blue line shows $V_{(2)}^{\rm (LVS)}(\phi=0, \tau_+)$, and the orange line corresponds to $V_{(2)}^{\rm (LVS)}(\phi=10.85, \tau_+)$. The remaining green lines correspond, from bottom to top, to $V_{(2)}^{\rm (LVS)}(\phi=1,3,5,8 \,\, , \tau_+)$.}
    \end{subfigure}
    \hfil
    \begin{subfigure}[b]{0.45\textwidth}
        \includegraphics[width=\linewidth]{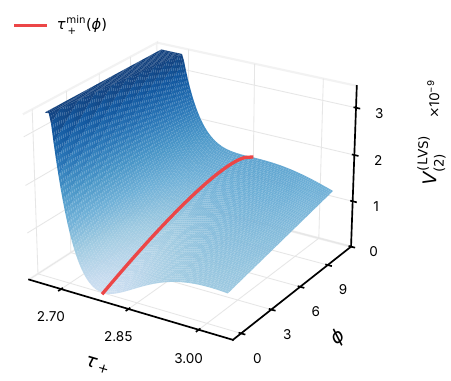}
        \subcaption{Plot of the potential $V_{(2)}^{\rm (LVS)}$ as a function of the cycle volume $\tau_+$ and the axion $\phi$. The red line follows the minimum $\tau_+^{\rm min}(\phi)$.}
    \end{subfigure}
    \caption{Plots of the potential $V_{(2)}^{\rm (LVS)}$}
    \label{fig:VLVS23D}
\end{figure}

The minimisation for different values of $\phi$ is shown in Fig.~\ref{fig:VLVS23D}.

\subsection{$V^{(8/3)}_{\rm up}$}
\label{app:V(8/3)_up}

Let us consider the uplifted potential for $a=8/3$ in the LVS approximation:
\begin{eqnarray}
V_{(8/3)}^{\rm (LVS)}(\phi, \tau_+) &=& \frac{\lambda}{\mathcal{V}(\tau_+)}\sqrt{\tau_{+}}\,e^{-2\pi \tau_{+}}-\frac{\mu}{\mathcal{V}(\tau_+)^2} \tau_{+}\, e^{-\pi\tau_{+}}+ \frac{\nu}{\mathcal{V}(\tau_+)^3} \nonumber \\
&+& \frac{\epsilon \, g_s \sqrt{\tau_+}}{\mathcal{V}(\tau_+)^{5/3}} \sqrt{1 + \frac{g_s\,  \mathcal{V}(\tau_+)^{2/3}}{\epsilon\,\tau_+^{3/2}} \,\phi^2}+\frac{u}{\mathcal{V}(\tau_+)^{8/3}}
\end{eqnarray}
Since the $\mathcal{V}^{-8/3}$ uplift scales almost like the $\alpha'^3$ correction, it shifts the minimum to significantly larger values of $\tau_+$. Keeping $g_s=0.25$ and $|W_0|=5$ would then require $u>1$ and $A_+\simeq 67$. For this computation we therefore choose $g_s=0.38$ and $|W_0|=1$ (with $\xi=0.32$), set $A_+=2.726$ to reproduce the observed scalar amplitude, and fix the decompactification point at $\phi=10.85$. As in the previous case, this allows us to determine $\epsilon$ and $u$ by solving the system \eqref{eq:LVS43Up} with the substitution $4/3\mapsto 8/3$. We find:
\begin{equation*}
    \begin{array}{ccc}
        \epsilon & = & 6.4616 \times 10^{-13}\\
        u & = & 1.9809 \times 10^{-1}
    \end{array} \qquad
    \begin{array}{rclcrcl}
        \tau_{+}(\phi=0)& \simeq & 2.626 & & \;\;\;\;\;\;\mathcal{V}(\phi=0) & \simeq & 164.2\\
        \tau_{+}(\phi=10.85)& \simeq & 2.705 & & \;\;\;\;\;\;\mathcal{V}(\phi=10.85) & \simeq & 213.8
    \end{array}
\end{equation*}
We see that a larger uplifting term is required, since the uplifting term is more strongly volume-suppressed than in the previous cases. Furthermore, the smaller value of $|W_0|$ needed to keep $u<1$ leads to a smaller overall volume, $\mathcal{V}\simeq 160$.

\begin{figure}[!t]
    \centering
    \begin{subfigure}[b]{0.45\textwidth}
        \includegraphics[width=\linewidth]{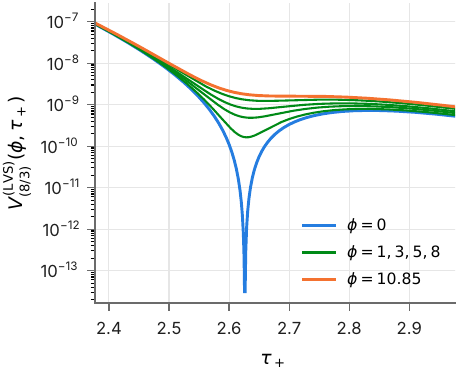}
        \subcaption{The blue line shows $V_{(8/3)}^{\rm (LVS)}(\phi=0, \tau_+)$, and the orange line corresponds to $V_{(8/3)}^{\rm (LVS)}(\phi=10.85, \tau_+)$. The remaining green lines correspond, from bottom to top, to $V_{(8/3)}^{\rm (LVS)}(\phi=1,3,5,8, \tau_+)$.}
    \end{subfigure}
    \hfill
    \begin{subfigure}[b]{0.45\textwidth}
        \includegraphics[width=\linewidth]{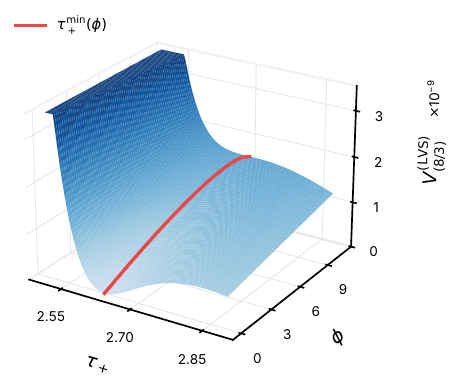}
        \subcaption{Plot of the potential $V_{(8/3)}^{\rm (LVS)}$ as a function of the cycle volume $\tau_+$ and the axion $\phi$. The red line follows the minimum $\tau_+^{\rm min}(\phi)$.}
    \end{subfigure}
    \caption{Plots of the potential $V_{(8/3)}^{\rm (LVS)}$}
    \label{fig:VLVS832D}
\end{figure}

The minimisation for different values of $\phi$ is shown in Fig.~\ref{fig:VLVS832D}.

\section{Flattening}
\label{app:Flattening}

In this appendix we present the plots illustrating the flattening effect of the uplifted potential for $a=2$ and $a=8/3$.

\begin{figure}[!htbp]
    \centering
    \begin{subfigure}[b]{0.45\textwidth}
        \centering
        \includegraphics[width=\linewidth]{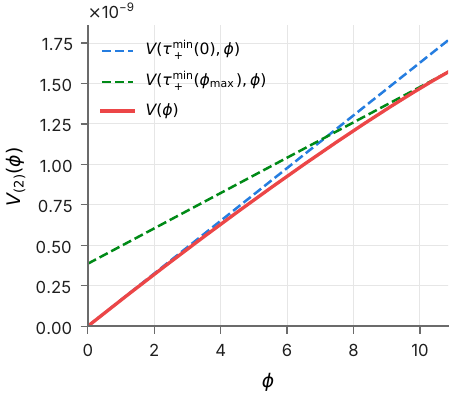}
        \caption{$V_{(2)}(\phi)$ .}
        \label{fig:Plot9}
    \end{subfigure}
    \hfill
    \begin{subfigure}[b]{0.45\textwidth}
        \centering
        \includegraphics[width=\linewidth]{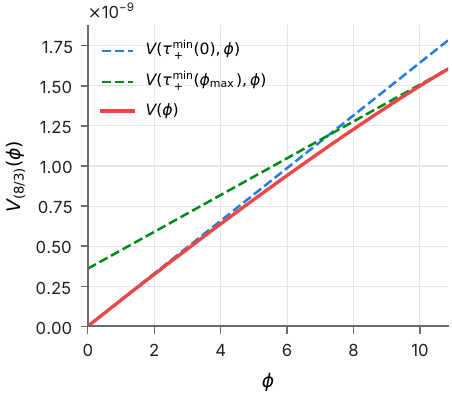}
        \subcaption{$V_{(8/3)}(\phi)$.}
    \label{fig:VLVSphi83}
    \end{subfigure}
    \caption{Plots of the potential $V_{(a)}(\phi)$ viewed as a function of $\phi$ only. The red curve is obtained by interpolating the potential evaluated at different values of $\phi$, with $\tau_+$ fixed at its minimum. The blue dashed curve corresponds to $V^{\rm (LVS)}_{(a)}\big(\tau_+(0),\phi\big)$, while the green dashed curve corresponds to $V^{\rm (LVS)}_{(a)}\big(\tau_{+}(\phi_{\rm max}),\phi\big)$.}
\end{figure}

\section{Checking the LVS approximation}
\label{app:CheckingtheLVSApproximation}

In this appendix we present numerical evidence that the LVS approximation is valid in our model with the uplift mechanisms corresponding to $a=2$ and $a=8/3$.

\subsection{$V^{(2)}_{\rm up}$}

Let us verify the validity of the LVS approximation for the potential with $V^{(2)}_{\rm up}$, fixing $u$ with \eqref{eq:43Up}, as in the main text. In this case as well, we find values that agree with the LVS results to the quoted precision:

\begin{equation*}
    \begin{array}{ccc}
        \epsilon & = & 1.3964 \times 10^{-10}\\
        u & = & 1.2158 \times 10^{-2}
    \end{array} \qquad
    \begin{array}{rclcrcl}
        \tau_{+}(\phi=0)& \simeq & 2.775 & & \;\;\;\;\;\;\mathcal{V}(\phi=0) & \simeq & 767.3\\
        \tau_{+}(\phi=10.85)& \simeq & 2.863 & & \;\;\;\;\;\;\mathcal{V}(\phi=10.85) & \simeq & 1029.9
    \end{array}
\end{equation*}

\begin{figure}[!htbp]
    \centering
    \includegraphics[width=\textwidth]{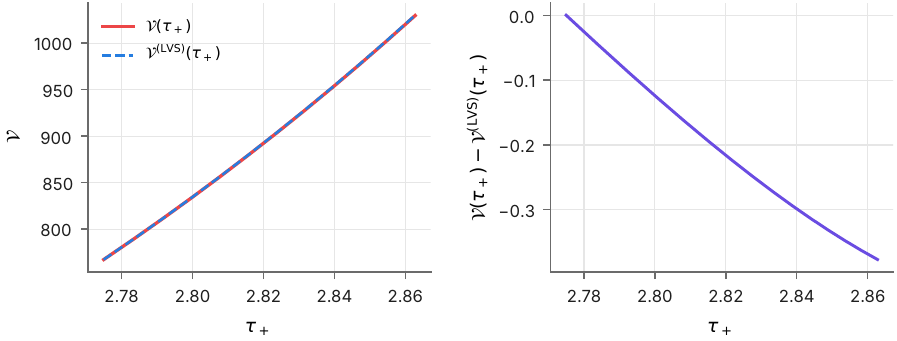}
\caption{Plots of $\mathcal{V}$ at the minimum for $V_{(2)}$. Left: $\mathcal{V}(\tau_+)$ (red) compared to $\mathcal{V}^{\rm (LVS)}(\tau_+)$ (blue dashed). Right: Difference $\mathcal{V}(\tau_+) - \mathcal{V}^{\rm (LVS)}(\tau_+)$.}
    \label{fig:Plot11}
\end{figure}

Again, the values do not differ significantly from the LVS-based results. As shown in Fig.~\ref{fig:Plot11}, the relation between the overall volume and $\tau_+$ is only mildly affected. Again, for fixed $\tau_+$, the full minimisation yields a slightly smaller $\mathcal{V}$; the discrepancy is zero at $\phi=0$ and increases with $\phi$.

\begin{figure}[!htbp]
    \centering
    \includegraphics[width=\textwidth]{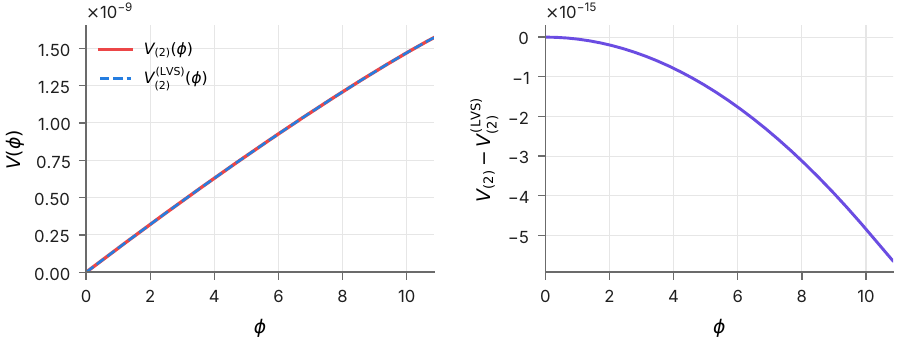}
    \caption{Left: $V_{(2)}(\phi)$ (red) compared to $V_{(2)}^{\rm (LVS)}(\phi)$ (blue dashed). Right: Difference $V_{(2)}(\phi) - V_{(2)}^{\rm (LVS)}(\phi)$.}
    \label{fig:Plot10}
\end{figure}

As confirmation that the LVS relation is a good approximation, in Fig.~\ref{fig:Plot10} we plot $V_{(2)}(\phi)$, which again changes very little with respect to the LVS approximation. As in the case of $a=4/3$, the full minimisation yields a slightly smaller potential; the discrepancy is zero at $\phi=0$ and increases with $\phi$.

\subsection{$V^{(8/3)}_{\rm up}$}

\begin{figure}[!htbp]
    \centering
    \includegraphics[width=\textwidth]{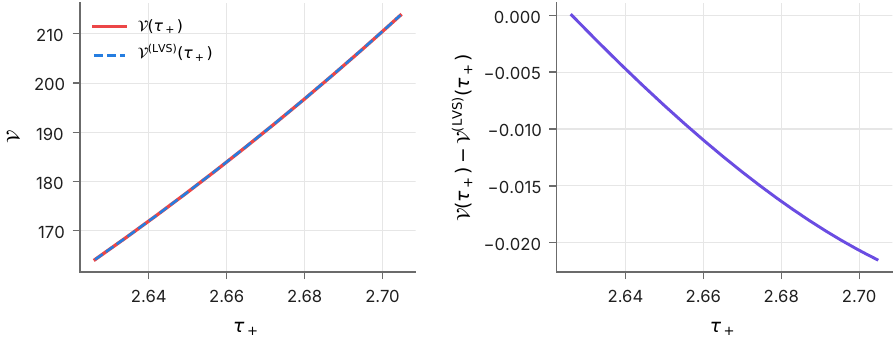}
\caption{Plots of $\mathcal{V}$ at the minimum for $V_{(8/3)}$. Left: $\mathcal{V}(\tau_+)$ (red) compared to $\mathcal{V}^{\rm (LVS)}(\tau_+)$ (blue dashed). Right: Difference $\mathcal{V}(\tau_+) - \mathcal{V}^{\rm (LVS)}(\tau_+)$.}
    \label{fig:VolTau83}
\end{figure}

\begin{figure}[!htbp]
    \centering
    \includegraphics[width=\textwidth]{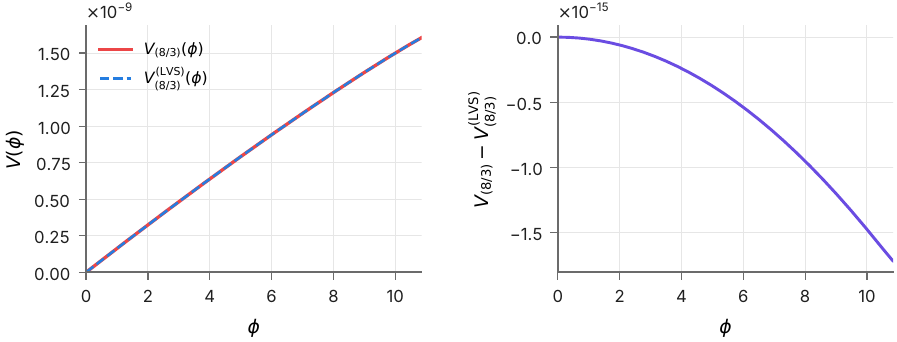}
\caption{Left: $V_{(8/3)}(\phi)$ (red) compared to $V_{(8/3)}^{\rm (LVS)}(\phi)$ (blue dashed). Right: Difference $V_{(8/3)}(\phi) - V_{(8/3)}^{\rm (LVS)}(\phi)$.}
    \label{fig:VTau83}
\end{figure}

Let us now verify the validity of the LVS approximation for $V^{(8/3)}_{\rm up}$. Following the same procedure described in the main text, we report the results obtained from the full minimisation, which are close to those obtained in the LVS approximation:
\begin{equation*}
    \begin{array}{ccc}
        \epsilon & = & 6.4616 \times 10^{-13}\\
        u & = & 1.9809 \times 10^{-1}
    \end{array} \qquad
    \begin{array}{rclcrcl}
        \tau_{+}(\phi=0)& \simeq & 2.626 & & \;\;\;\;\;\;\mathcal{V}(\phi=0) & \simeq & 164.2\\
        \tau_{+}(\phi=10.85)& \simeq & 2.705 & & \;\;\;\;\;\;\mathcal{V}(\phi=10.85) & \simeq & 213.8
    \end{array}
\end{equation*}
As in the other cases, we compare the exact numerical results with those obtained in the LVS approximation in Figs.~\ref{fig:VolTau83} and~\ref{fig:VTau83}, finding a discrepancy analogous to that observed for the other uplift mechanisms.

\section{Stability against quantum diffusion}

\begin{figure}[!htbp]
    \begin{subfigure}[b]{0.49\textwidth}
        \includegraphics[width=\linewidth]{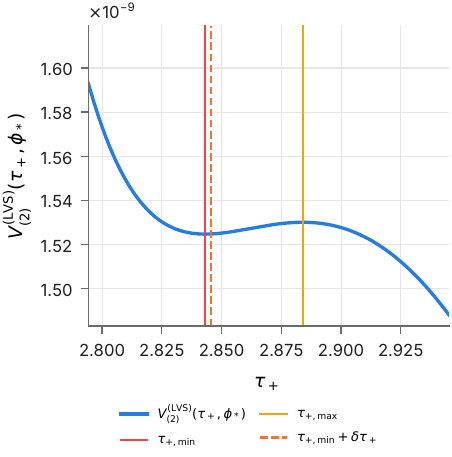}
        \subcaption{Plot of $V_{(2)}^{\rm (LVS)}(\tau_+, \phi_*)$.}
        \label{fig:Plot13}
    \end{subfigure}
    \hfill
    \begin{subfigure}[b]{0.49\textwidth}
        \centering
        \includegraphics[width=\linewidth]{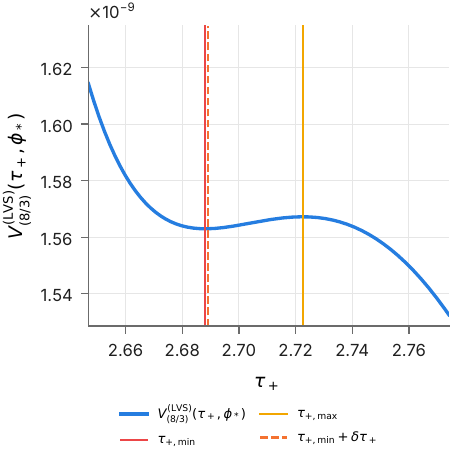}
        \subcaption{Plot of $V_{(8/3)}^{\rm (LVS)}(\tau_+, \phi_*)$ }
        \label{fig:V83Stable}
    \end{subfigure}
    \caption{Plots of $V_{(a)}^{\rm (LVS)}(\tau_+, \phi_*)$ (blue). The local maximum and minimum are highlighted by the yellow and red vertical lines, respectively. The orange dashed line indicates $\tau_{+,{\rm min}}(\phi_*)$ shifted by the displacement $\delta\tau_+$.}
\end{figure}

In this appendix we show the stability of the minimum in the $\tau_+$ direction against quantum diffusion at horizon exit, $\phi=\phi_*$, for $a=2$ and $a=8/3$ in Figs.~\ref{fig:Plot13} and~\ref{fig:V83Stable}, respectively.

\section{Fitting $n_s\simeq 0.973$}
\label{app:Extending the Region of Validity of the Model}

In this appendix we present the numerical analysis performed for the uplift mechanisms corresponding to $a=2$ and $a=8/3$, in order to match $n_s \simeq 0.973$.

\subsection{$V^{(2)}_{\rm up}$}
\label{app:Extending the Region of Validity of the ModelV^{(2)}_{up}}

Let us consider the $a=2$ uplift of the potential and choose the parameters such that our model matches the value of the spectral index in \eqref{eq:spectralindex}: we keep $g_s=0.25$, $|W_0|=5$ and $\xi=0.32$, set $A_+=5.254$ and fix the decompactification point at $\phi_{\rm dec}=12.93$. Following the same procedure described in the main text, we present in Tab. \ref{tab:97min2} the results obtained from minimising the potential using the LVS approximation and from the full minimisation without assuming any approximation, while keeping the same warp factor $\epsilon$.

\begin{table}[!h]
    \centering
    \setlength{\tabcolsep}{2.5pt}
    \renewcommand{\arraystretch}{1.2}
    \begin{tabular}{c|c|c|c|c|c|c}
        & $\epsilon$ & $u$ & $\tau_+(\phi=0)$ & $\tau_+(\phi=12.93)$ & $\mathcal{V}(\phi=0)$ & $\mathcal{V}(\phi=12.93)$ \\
        \hline
        $V^{\rm (LVS)}_{2}$ & \multirow{2}{*}{$1.3188 \times 10^{-10}$} & $1.3278 \times 10^{-2}$ & $2.775$ & $2.863$ & $702.6$ & $943.0$ \\
        \cline{1-1}\cline{3-7}
        $V_{2}$ & & $1.3278 \times 10^{-2}$ & $2.775$ & $2.863$ & $702.6$ & $943.0$
    \end{tabular}
    \caption{Results of the minimisation of $V_{(2)}$ for $n_s\simeq 0.973$ ($A_+=5.254$, $\phi_{\rm dec}=12.93$), in the LVS approximation and for the full minimisation with the same warp factor $\epsilon$.}
    \label{tab:97min2}
\end{table}

\begin{figure}[!htbp]
    \centering
    \begin{subfigure}[b]{0.46\textwidth}
        \includegraphics[width=\linewidth]{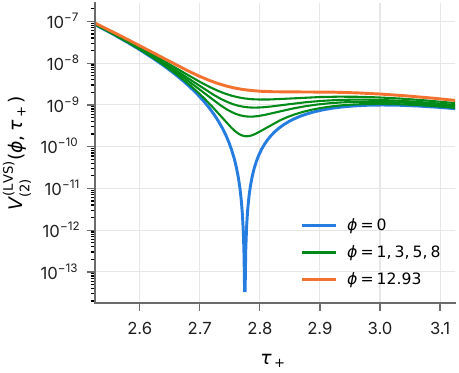}
        \subcaption{The blue line shows $V_{(2)}^{\rm (LVS)}(\phi=0, \tau_+)$, and the orange line corresponds to $V_{(2)}^{\rm (LVS)}(\phi=12.93, \tau_+)$. The remaining green lines correspond, from bottom to top, to $V_{(2)}^{\rm (LVS)}(\phi=1,3,5,8 \,\, , \tau_+)$.}
    \end{subfigure}
    \hfill
    \begin{subfigure}[b]{0.46\textwidth}
        \includegraphics[width=\linewidth]{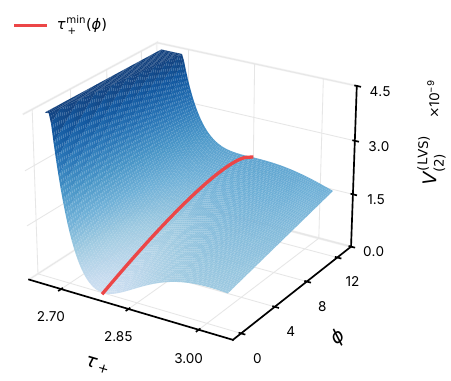}
        \caption{Plot of the potential $V_{(2)}^{\rm (LVS)}$ as a function of the cycle volume $\tau_+$ and the axion $\phi$. The red line follows the minimum $\tau_+^{\rm min}(\phi)$.}
    \end{subfigure}
    \caption{Plots of the potential $V_{(2)}^{\rm (LVS)}$}
    \label{fig:972Plot2}
\end{figure}

\begin{figure}[!htbp]
    \centering
    \includegraphics[width=\textwidth]{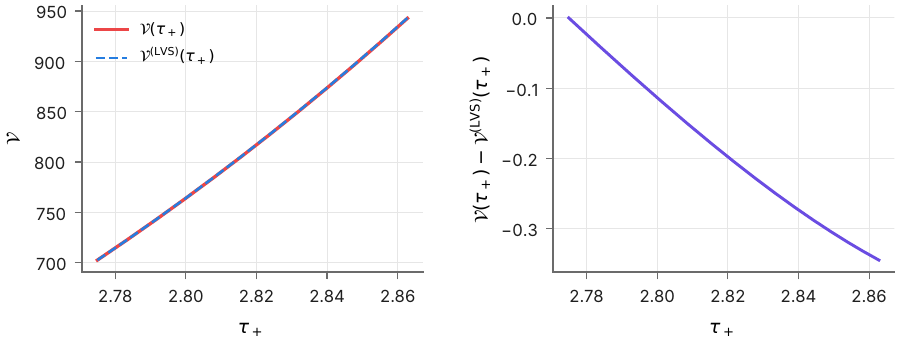}
\caption{Plots of $\mathcal{V}$ at the minimum for $V_{(2)}$. Left: $\mathcal{V}(\tau_+)$ (red) compared to $\mathcal{V}^{\rm (LVS)}(\tau_+)$ (blue dashed). Right: Difference $\mathcal{V}(\tau_+) - \mathcal{V}^{\rm (LVS)}(\tau_+)$.}
    \label{fig:972Plot6}
\end{figure}

In this case as well, the discrepancy with respect to the complete minimisation is almost negligible, as already tested in the previous cases. Fig.~\ref{fig:972Plot2} summarises the results for the LVS minimisation, while in Fig.~\ref{fig:972Plot6} we compare the relation between $\tau_{+}$ and the volume $\mathcal{V}$ in the LVS approximation and in the complete minimisation.

\begin{figure}[!htbp]
    \centering
    \includegraphics[width=0.7\textwidth]{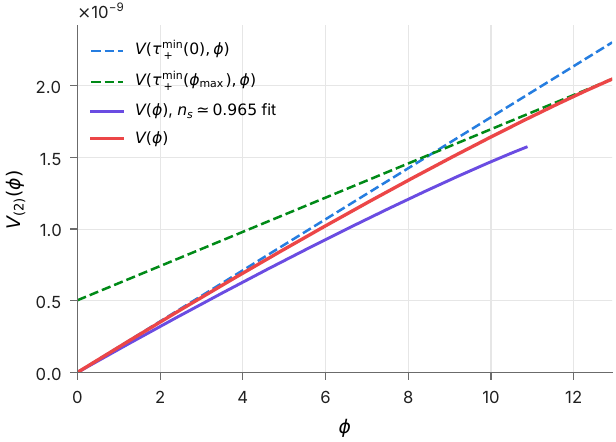}
\caption{Plot of the potential $V_{(2)}(\phi)$ viewed as a function of $\phi$ only. The red curve is obtained by interpolating the potential evaluated at different values of $\phi$, with $\tau_+$ fixed at its minimum. The blue dashed curve corresponds to $V^{\rm (LVS)}_{(2)}\big(\tau_+(0),\phi\big)$, the green dashed curve corresponds to $V^{\rm (LVS)}_{(2)}\big(\tau_{+}(\phi_{\rm max}),\phi\big)$, while the purple curve corresponds to $V_{(2)}(\phi)$ fitting $n_s\simeq 0.965$.}
    \label{fig:972Plot3}
\end{figure}

As in the previous analyses, once the parameters in the potential are fixed, we can express the potential solely as a function of the inflaton field $\phi$. In Fig.~\ref{fig:972Plot3}, we see that we obtain a steeper potential (red curve), with less flattening compared to the previous case (purple curve).

\begin{figure}[!htbp]
    \centering
    \includegraphics[width=\textwidth]{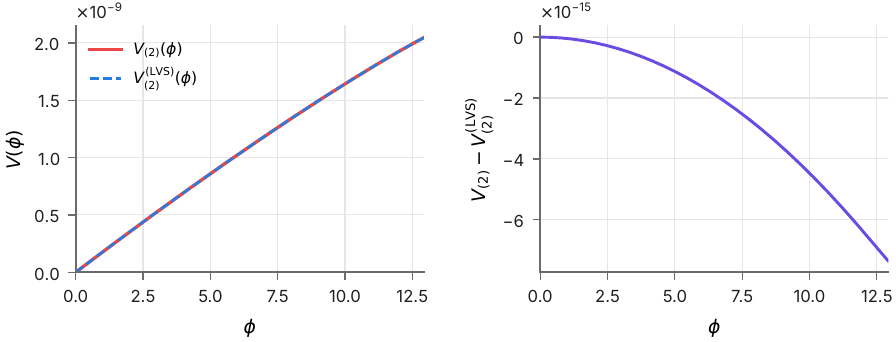}
\caption{Left: $V_{(2)}(\phi)$ (red) compared to $V_{(2)}^{\rm (LVS)}(\phi)$ (blue dashed). Right: Difference $V_{(2)}(\phi) - V_{(2)}^{\rm (LVS)}(\phi)$.}
    \label{fig:972Plot5}
\end{figure}

The comparison between the LVS result and the full minimisation is shown in Fig.~\ref{fig:972Plot5}.

As in the $a=4/3$ case, the potential is slightly closer to a linear one, and this increases the tensor-to-scalar ratio $r$, as shown in Tab. \ref{tab:97inf}.

\begin{figure}[!htbp]
    \centering
    \includegraphics[width=0.7\textwidth]{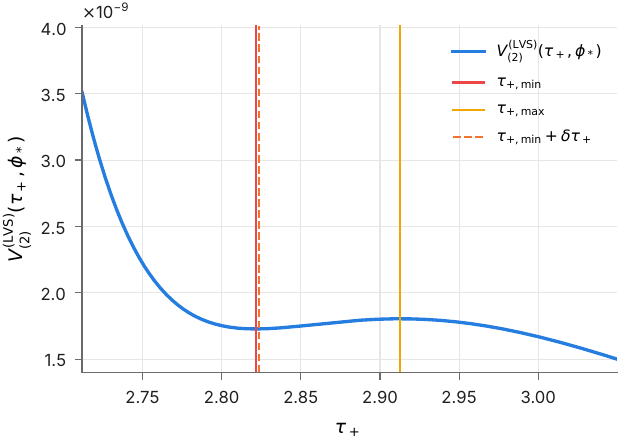}
    \caption{Plot of $V_{(2)}^{\rm (LVS)}(\tau_+, \phi_*)$ (blue). The local maximum and minimum are highlighted by the yellow and red vertical lines, respectively. The orange dashed line indicates $\tau_{+,{\rm min}}(\phi_*)$ shifted by the displacement $\delta\tau_+$.}
    \label{fig:972Plot4}
\end{figure}

In this case as well, we checked the stability of our potential under quantum fluctuations at horizon exit, $\phi=\phi_*$, and stability is again maintained, as shown in Fig.~\ref{fig:972Plot4}.

The displacement values are presented in Tab. \ref{tab:97stab}.

\subsection{$V^{(8/3)}_{\rm up}$}
\label{app:Extending the Region of Validity of the ModelV^{(8/3)}_{up}}

Let us consider the $a=8/3$ uplift of the potential and choose the parameters such that our model matches the value of the spectral index in \eqref{eq:spectralindex}: we keep $g_s=0.38$, $|W_0|=1$ and $\xi=0.32$ as in App.~\ref{app:V(8/3)_up}, set $A_+=2.957$ and fix the decompactification point at $\phi_{\rm dec}=12.75$.

\begin{figure}[!htbp]
    \centering
    \begin{subfigure}[b]{0.46\textwidth}
        \includegraphics[width=\linewidth]{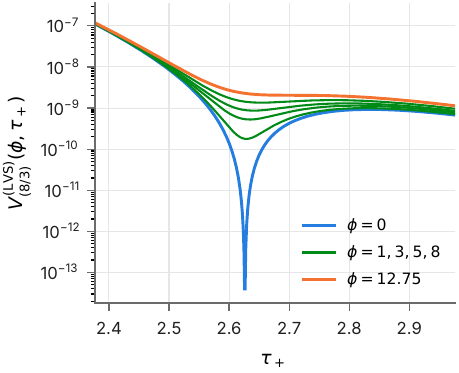}
        \subcaption{The blue line shows $V_{(8/3)}^{\rm (LVS)}(\phi=0, \tau_+)$, and the orange line corresponds to $V_{(8/3)}^{\rm (LVS)}(\phi=12.75, \tau_+)$. The remaining green lines correspond, from bottom to top, to $V_{(8/3)}^{\rm (LVS)}(\phi=1,3,5,8 \,\, , \tau_+)$.}
    \end{subfigure}
    \hfill
    \begin{subfigure}[b]{0.46\textwidth}
        \includegraphics[width=\linewidth]{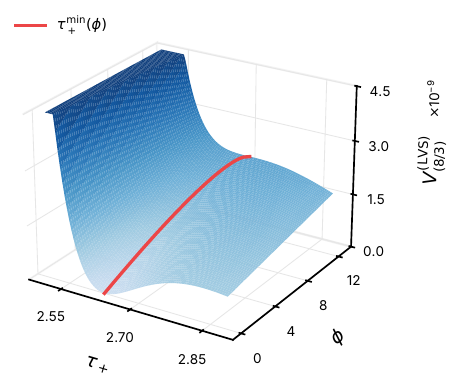}
        \caption{Plot of the potential $V_{(8/3)}^{\rm (LVS)}$ as a function of the cycle volume $\tau_+$ and the axion $\phi$. The red line follows the minimum $\tau_+^{\rm min}(\phi)$.}
    \end{subfigure}
    \caption{Plots of the potential $V_{(8/3)}^{\rm (LVS)}$.}
    \label{fig:9783Plot2}
\end{figure}

Following the same procedure described in the main text, we present in Tab. \ref{tab:97min83} the results obtained from minimising the potential using the LVS approximation and from the full minimisation without assuming any approximation, while keeping the same warp factor $\epsilon$.

\begin{table}[!h]
    \centering
    \setlength{\tabcolsep}{2.5pt}
    \renewcommand{\arraystretch}{1.2}
    \begin{tabular}{c|c|c|c|c|c|c}
        & $\epsilon$ & $u$ & $\tau_+(\phi=0)$ & $\tau_+(\phi=12.75)$ & $\mathcal{V}(\phi=0)$ & $\mathcal{V}(\phi=12.75)$ \\
        \hline
        $V^{\rm (LVS)}_{8/3}$ & \multirow{2}{*}{$6.1366 \times 10^{-13}$} & $2.0354 \times 10^{-1}$ & $2.626$ & $2.705$ & $151.4$ & $197.1$ \\
        \cline{1-1}\cline{3-7}
        $V_{8/3}$ & & $2.0354 \times 10^{-1}$ & $2.626$ & $2.705$ & $151.4$ & $197.1$
    \end{tabular}
    \caption{Results of the minimisation of $V_{(8/3)}$ for $n_s\simeq 0.973$ ($A_+=2.957$, $\phi_{\rm dec}=12.75$), in the LVS approximation and for the full minimisation with the same warp factor $\epsilon$.}
    \label{tab:97min83}
\end{table}

\begin{figure}[!htbp]
    \centering
    \includegraphics[width=\textwidth]{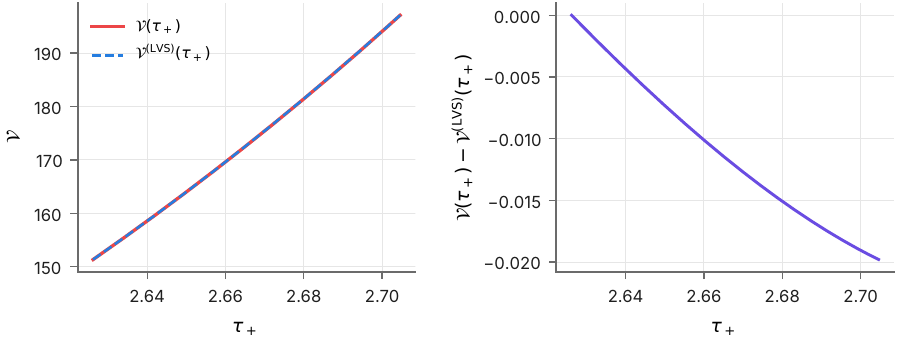}
\caption{Plots of $\mathcal{V}$ at the minimum for $V_{(8/3)}$. Left: $\mathcal{V}(\tau_+)$ (red) compared to $\mathcal{V}^{\rm (LVS)}(\tau_+)$ (blue dashed). Right: Difference $\mathcal{V}(\tau_+) - \mathcal{V}^{\rm (LVS)}(\tau_+)$.}
    \label{fig:9783Plot6}
\end{figure}

Again, the discrepancy with respect to the complete minimisation is almost negligible. Fig.~\ref{fig:9783Plot2} summarises the results for the LVS minimisation, while in Fig.~\ref{fig:9783Plot6} we compare the relation between $\tau_{+}$ and the volume $\mathcal{V}$ in the LVS approximation and in the complete minimisation.

\begin{figure}[!htbp]
    \centering
    \includegraphics[width=0.7\textwidth]{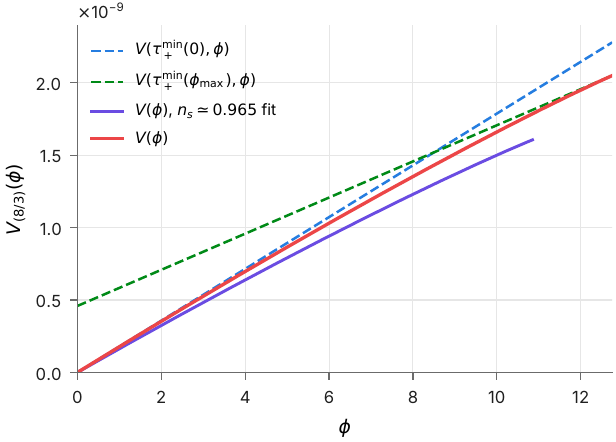}
\caption{Plot of the potential $V_{(8/3)}(\phi)$ viewed as a function of $\phi$ only. The red curve is obtained by interpolating the potential evaluated at different values of $\phi$, with $\tau_+$ fixed at its minimum. The blue dashed curve corresponds to $V^{\rm (LVS)}_{(8/3)}\big(\tau_+(0),\phi\big)$, the green dashed curve corresponds to $V^{\rm (LVS)}_{(8/3)}\big(\tau_{+}(\phi_{\rm max}),\phi\big)$, while the purple curve corresponds to $V_{(8/3)}(\phi)$ fitting $n_s\simeq 0.965$.}
    \label{fig:9783Plot3}
\end{figure}

As in the previous analyses, once the parameters in the potential are fixed, we can express the potential solely as a function of the inflaton field $\phi$. In Fig.~\ref{fig:9783Plot3}, we see that we obtain a steeper potential (red curve), with less flattening compared to the previous case (purple curve). This increases the tensor-to-scalar ratio $r$, as shown in Tab.~\ref{tab:97inf}.

\begin{figure}[!ht]
    \centering
    \includegraphics[width=\textwidth]{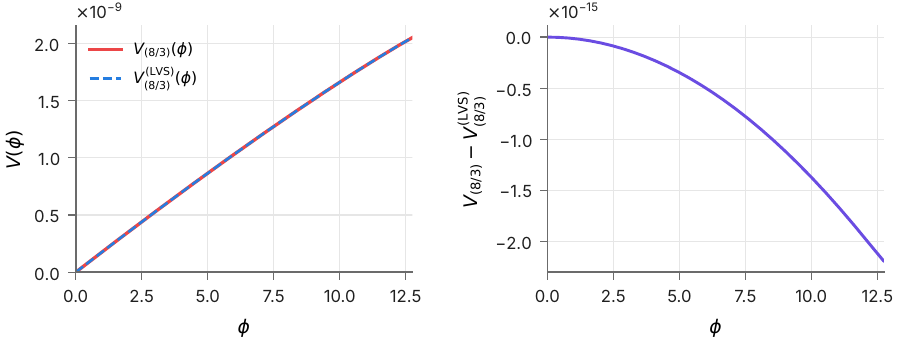}
    \caption{Left: $V_{(8/3)}(\phi)$ (red) compared to $V_{(8/3)}^{\rm (LVS)}(\phi)$ (blue dashed). Right: Difference $V_{(8/3)}(\phi) - V_{(8/3)}^{\rm (LVS)}(\phi)$.}
    \label{fig:9783Plot5}
\end{figure}

The comparison between the LVS result and the full minimisation is shown in Fig.~\ref{fig:9783Plot5}.

\begin{figure}[!htbp]
    \centering
    \includegraphics[width=0.7\textwidth]{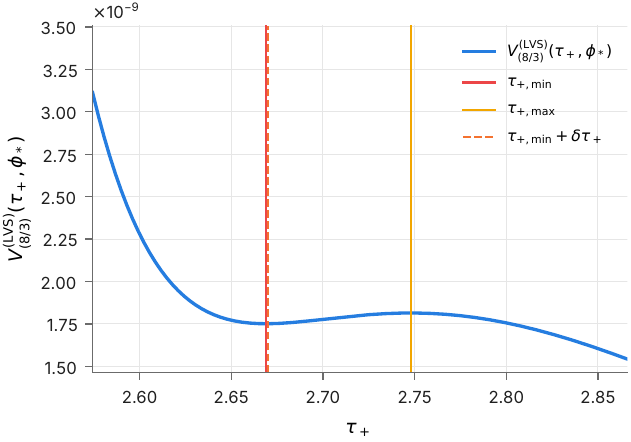}
    \caption{Plot of $V_{(8/3)}^{\rm (LVS)}(\tau_+, \phi_*)$ (blue). The local maximum and minimum are highlighted by the yellow and red vertical lines, respectively. The orange dashed line indicates $\tau_{+,{\rm min}}(\phi_*)$ shifted by the displacement $\delta\tau_+$.}
    \label{fig:9783Plot4}
\end{figure}

In this case as well, we checked the stability of our potential under quantum fluctuations at horizon exit, $\phi=\phi_*$, and stability is again maintained, as shown in Fig.~\ref{fig:9783Plot4}. The displacement values are presented in Tab. \ref{tab:97stab}.

\newpage

\bibliographystyle{utphys}
\bibliography{bibliography}

@book{1,
    title = {Supersymmetry and Supergravity},
    author = {J. Wess and J. Bagger},
    year = {1983},
    publisher = {Princeton University Press}
}

@book{2,
    title = {Supergravity},
    author = {D. Z. Freedman and A. Van Proyen},
    year = {2012},
    publisher = {Cambridge University Press}
}

@book{3,
    title = {A First Course in String Theory},
    author = {B. Zwiebach},
    year = {2004},
    publisher = {Cambridge University Press}
}

@book{4,
    title = {String Theory, vol. 1,2},
    author = {J. Polchinski},
    year = {1998},
    publisher = {Cambridge University Press}
}

@book{5,
    title = {Geometry, Topology and Physics},
    author = {M. Nakahara},
    year = {2003},
    publisher = {Institute of Physics publishing}
}

@book{6,
    title = {Cosmology},
    author = {D. Baumann},
    year = {2022},
    publisher = {Cambridge University Press}
}

@book{9,
    title = {String Theory and Particle Physics},
    author = {L. E. Ibanez and A. M. Uranga},
    year = {2012},
    publisher = {Cambridge University Press}
}

@article{Cicoli:2022vny,
    author = "Cicoli, Michele and Licheri, Matteo and Mahanta, Ratul and Maharana, Anshuman",
    title = "{Flux vacua with approximate flat directions}",
    eprint = "2209.02720",
    archivePrefix = "arXiv",
    primaryClass = "hep-th",
    doi = "10.1007/JHEP10(2022)086",
    journal = "JHEP",
    volume = "10",
    pages = "086",
    year = "2022"
}

@article{Cicoli:2015ylx,
    author = "Cicoli, Michele and Quevedo, Fernando and Valandro, Roberto",
    title = "{De Sitter from T-branes}",
    eprint = "1512.04558",
    archivePrefix = "arXiv",
    primaryClass = "hep-th",
    doi = "10.1007/JHEP03(2016)141",
    journal = "JHEP",
    volume = "03",
    pages = "141",
    year = "2016"
}

@article{Cicoli:2013mpa,
    author = "Cicoli, Michele and Krippendorf, Sven and Mayrhofer, Christoph and Quevedo, Fernando and Valandro, Roberto",
    title = "{D3/D7 Branes at Singularities: Constraints from Global Embedding and Moduli Stabilisation}",
    eprint = "1304.0022",
    archivePrefix = "arXiv",
    primaryClass = "hep-th",
    doi = "10.1007/JHEP07(2013)150",
    journal = "JHEP",
    volume = "07",
    pages = "150",
    year = "2013"
}

@article{Cicoli:2013cha,
    author = "Cicoli, Michele and Klevers, Denis and Krippendorf, Sven and Mayrhofer, Christoph and Quevedo, Fernando and Valandro, Roberto",
    title = "{Explicit de Sitter Flux Vacua for Global String Models with Chiral Matter}",
    eprint = "1312.0014",
    archivePrefix = "arXiv",
    primaryClass = "hep-th",
    doi = "10.1007/JHEP05(2014)001",
    journal = "JHEP",
    volume = "05",
    pages = "001",
    year = "2014"
}

@article{Giddings:2005ff,
    author = "Giddings, Steven B. and Maharana, Anshuman",
    title = "{Dynamics of warped compactifications and the shape of the warped landscape}",
    eprint = "hep-th/0507158",
    archivePrefix = "arXiv",
    doi = "10.1103/PhysRevD.73.126003",
    journal = "Phys. Rev. D",
    volume = "73",
    pages = "126003",
    year = "2006"
}

@article{Cicoli:2012vw,
    author = "Cicoli, Michele and Krippendorf, Sven and Mayrhofer, Christoph and Quevedo, Fernando and Valandro, Roberto",
    title = "{D-Branes at del Pezzo Singularities: Global Embedding and Moduli Stabilisation}",
    eprint = "1206.5237",
    archivePrefix = "arXiv",
    primaryClass = "hep-th",
    reportNumber = "DAMTP-2012-47, ZMP-HH-12-10",
    doi = "10.1007/JHEP09(2012)019",
    journal = "JHEP",
    volume = "09",
    pages = "019",
    year = "2012"
}

@article{Grimm:2004uq,
    author = "Grimm, Thomas W. and Louis, Jan",
    title = "{The Effective action of N = 1 Calabi-Yau orientifolds}",
    eprint = "hep-th/0403067",
    archivePrefix = "arXiv",
    reportNumber = "LPTENS-04-14",
    doi = "10.1016/j.nuclphysb.2004.08.005",
    journal = "Nucl. Phys. B",
    volume = "699",
    pages = "387--426",
    year = "2004"
}

@article{Giddings:2001yu,
    author = "Giddings, Steven B. and Kachru, Shamit and Polchinski, Joseph",
    title = "{Hierarchies from fluxes in string compactifications}",
    eprint = "hep-th/0105097",
    archivePrefix = "arXiv",
    reportNumber = "SLAC-PUB-8807, NSF-ITP-01-37, SU-ITP-01-16",
    doi = "10.1103/PhysRevD.66.106006",
    journal = "Phys. Rev. D",
    volume = "66",
    pages = "106006",
    year = "2002"
}

@article{Conlon:2005ki,
    author = "Conlon, Joseph P. and Quevedo, Fernando and Suruliz, Kerim",
    title = "{Large-volume flux compactifications: Moduli spectrum and D3/D7 soft supersymmetry breaking}",
    eprint = "hep-th/0505076",
    archivePrefix = "arXiv",
    reportNumber = "DAMTP-2005-48",
    doi = "10.1088/1126-6708/2005/08/007",
    journal = "JHEP",
    volume = "08",
    pages = "007",
    year = "2005"
}

@article{Cicoli:2008va,
    author = "Cicoli, Michele and Conlon, Joseph P. and Quevedo, Fernando",
    title = "{General Analysis of LARGE Volume Scenarios with String Loop Moduli Stabilisation}",
    eprint = "0805.1029",
    archivePrefix = "arXiv",
    primaryClass = "hep-th",
    reportNumber = "DAMTP-2008-16",
    doi = "10.1088/1126-6708/2008/10/105",
    journal = "JHEP",
    volume = "10",
    pages = "105",
    year = "2008"
}

@article{Becker:2002nn,
    author = "Becker, Katrin and Becker, Melanie and Haack, Michael and Louis, Jan",
    title = "{Supersymmetry breaking and alpha-prime corrections to flux induced potentials}",
    eprint = "hep-th/0204254",
    archivePrefix = "arXiv",
    reportNumber = "CALT-68-2379, UMD-PP-02-042, ROM2F-2002-10",
    doi = "10.1088/1126-6708/2002/06/060",
    journal = "JHEP",
    volume = "06",
    pages = "060",
    year = "2002"
}

@article{Balasubramanian:2005zx,
    author = "Balasubramanian, Vijay and Berglund, Per and Conlon, Joseph P. and Quevedo, Fernando",
    title = "{Systematics of moduli stabilisation in Calabi-Yau flux compactifications}",
    eprint = "hep-th/0502058",
    archivePrefix = "arXiv",
    reportNumber = "DAMTP-2005-10, UNH-05-01, UPR-1109-T",
    doi = "10.1088/1126-6708/2005/03/007",
    journal = "JHEP",
    volume = "03",
    pages = "007",
    year = "2005"
}

@article{Flauger:2009ab,
    author = "Flauger, Raphael and McAllister, Liam and Pajer, Enrico and Westphal, Alexander and Xu, Gang",
    title = "{Oscillations in the CMB from Axion Monodromy Inflation}",
    eprint = "0907.2916",
    archivePrefix = "arXiv",
    primaryClass = "hep-th",
    reportNumber = "SLAC-PUB-14821",
    doi = "10.1088/1475-7516/2010/06/009",
    journal = "JCAP",
    volume = "06",
    pages = "009",
    year = "2010"
}

@article{McAllister:2008hb,
    author = "McAllister, Liam and Silverstein, Eva and Westphal, Alexander",
    title = "{Gravity Waves and Linear Inflation from Axion Monodromy}",
    eprint = "0808.0706",
    archivePrefix = "arXiv",
    primaryClass = "hep-th",
    reportNumber = "SLAC-PUB-13357, SU-ITP-08-15",
    doi = "10.1103/PhysRevD.82.046003",
    journal = "Phys. Rev. D",
    volume = "82",
    pages = "046003",
    year = "2010"
}

@article{McAllister:2014mpa,
    author = "McAllister, Liam and Silverstein, Eva and Westphal, Alexander and Wrase, Timm",
    title = "{The Powers of Monodromy}",
    eprint = "1405.3652",
    archivePrefix = "arXiv",
    primaryClass = "hep-th",
    reportNumber = "SU/ITP-14/13, SLAC-PUB-15962, DESY-14-078, SU-ITP-14-13",
    doi = "10.1007/JHEP09(2014)123",
    journal = "JHEP",
    volume = "09",
    pages = "123",
    year = "2014"
}

@article{Klebanov:2000hb,
    author = "Klebanov, Igor R. and Strassler, Matthew J.",
    title = "{Supergravity and a confining gauge theory: Duality cascades and chi SB resolution of naked singularities}",
    eprint = "hep-th/0007191",
    archivePrefix = "arXiv",
    reportNumber = "IASSNS-HEP-00-56, PUPT-1944",
    doi = "10.1088/1126-6708/2000/08/052",
    journal = "JHEP",
    volume = "08",
    pages = "052",
    year = "2000"
}

@article{Cicoli:2021tzt,
    author = "Cicoli, Michele and Schachner, Andreas and Shukla, Pramod",
    title = "{Systematics of type IIB moduli stabilisation with odd axions}",
    eprint = "2109.14624",
    archivePrefix = "arXiv",
    primaryClass = "hep-th",
    doi = "10.1007/JHEP04(2022)003",
    journal = "JHEP",
    volume = "04",
    pages = "003",
    year = "2022"
}

@article{Kachru:2002gs,
    author = "Kachru, Shamit and Pearson, John and Verlinde, Herman L.",
    title = "{Brane / flux annihilation and the string dual of a nonsupersymmetric field theory}",
    eprint = "hep-th/0112197",
    archivePrefix = "arXiv",
    reportNumber = "SLAC-PUB-9083, SU-ITP-01-50, PUPT-2019",
    doi = "10.1088/1126-6708/2002/06/021",
    journal = "JHEP",
    volume = "06",
    pages = "021",
    year = "2002"
}

@article{Dong:2010in,
    author = "Dong, Xi and Horn, Bart and Silverstein, Eva and Westphal, Alexander",
    title = "{Simple exercises to flatten your potential}",
    eprint = "1011.4521",
    archivePrefix = "arXiv",
    primaryClass = "hep-th",
    reportNumber = "SU-ITP-10-33, SLAC-PUB-14305, NSF-KITP-10-141, DESY-10-201",
    doi = "10.1103/PhysRevD.84.026011",
    journal = "Phys. Rev. D",
    volume = "84",
    pages = "026011",
    year = "2011"
}

@article{Landete:2017amp,
    author = "Landete, Aitor and Marchesano, Fernando and Shiu, Gary and Zoccarato, Gianluca",
    title = "{Flux Flattening in Axion Monodromy Inflation}",
    eprint = "1703.09729",
    archivePrefix = "arXiv",
    primaryClass = "hep-th",
    reportNumber = "IFT-UAM-CSIC-17-027, MAD-TH-17-02",
    doi = "10.1007/JHEP06(2017)071",
    journal = "JHEP",
    volume = "06",
    pages = "071",
    year = "2017"
}

@article{Kaloper:2008fb,
    author = "Kaloper, Nemanja and Sorbo, Lorenzo",
    title = "{A Natural Framework for Chaotic Inflation}",
    eprint = "0811.1989",
    archivePrefix = "arXiv",
    primaryClass = "hep-th",
    doi = "10.1103/PhysRevLett.102.121301",
    journal = "Phys. Rev. Lett.",
    volume = "102",
    pages = "121301",
    year = "2009"
}

@article{DAmico:2017cda,
    author = "D'Amico, Guido and Kaloper, Nemanja and Lawrence, Albion",
    title = "{Monodromy Inflation in the Strong Coupling Regime of the Effective Field Theory}",
    eprint = "1709.07014",
    archivePrefix = "arXiv",
    primaryClass = "hep-th",
    reportNumber = "BRX-TH-6323, CERN-TH-2017-181, Brandeis preprint BRX-TH 6323, CERN preprint CERN-TH-2017-181",
    doi = "10.1103/PhysRevLett.121.091301",
    journal = "Phys. Rev. Lett.",
    volume = "121",
    number = "9",
    pages = "091301",
    year = "2018"
}

@article{DAmico:2021vka,
    author = "D'Amico, Guido and Kaloper, Nemanja and Westphal, Alexander",
    title = "{Double Monodromy Inflation: A Gravity Waves Factory for CMB-S4, LiteBIRD and LISA}",
    eprint = "2101.05861",
    archivePrefix = "arXiv",
    primaryClass = "hep-th",
    reportNumber = "DESY 21-004",
    doi = "10.1103/PhysRevD.104.L081302",
    journal = "Phys. Rev. D",
    volume = "104",
    number = "8",
    pages = "L081302",
    year = "2021"
}

@article{DAmico:2021fhz,
    author = "D'Amico, Guido and Kaloper, Nemanja and Westphal, Alexander",
    title = "{General double monodromy inflation}",
    eprint = "2112.13861",
    archivePrefix = "arXiv",
    primaryClass = "hep-th",
    doi = "10.1103/PhysRevD.105.103527",
    journal = "Phys. Rev. D",
    volume = "105",
    number = "10",
    pages = "103527",
    year = "2022"
}

@article{Kachru:2003aw,
    author = "Kachru, Shamit and Kallosh, Renata and Linde, Andrei D. and Trivedi, Sandip P.",
    title = "{De Sitter vacua in string theory}",
    eprint = "hep-th/0301240",
    archivePrefix = "arXiv",
    reportNumber = "SLAC-PUB-9630, SU-ITP-03-01, TIFR-TH-03-03",
    doi = "10.1103/PhysRevD.68.046005",
    journal = "Phys. Rev. D",
    volume = "68",
    pages = "046005",
    year = "2003"
}

@article{McDonough:2025lzo,
    author = "McDonough, Evan and Ferreira, Elisa G. M.",
    title = "{Constraints on primordial power spectrum parameters from DESI and CMB data}",
    eprint = "2512.05108",
    archivePrefix = "arXiv",
    primaryClass = "astro-ph.CO",
    doi = "10.1103/9fjv-tl3l",
    journal = "Phys. Rev. D",
    volume = "114",
    number = "2",
    pages = "023559",
    year = "2026"
}

@article{Guth:1980zm,
    author = "Guth, Alan H.",
    editor = "Fang, Li-Zhi and Ruffini, R.",
    title = "{The Inflationary Universe: A Possible Solution to the Horizon and Flatness Problems}",
    reportNumber = "SLAC-PUB-2576",
    doi = "10.1103/PhysRevD.23.347",
    journal = "Phys. Rev. D",
    volume = "23",
    pages = "347--356",
    year = "1981"
}

@article{Linde:1981mu,
    author = "Linde, Andrei D.",
    editor = "Fang, Li-Zhi and Ruffini, R.",
    title = "{A New Inflationary Universe Scenario: A Possible Solution of the Horizon, Flatness, Homogeneity, Isotropy and Primordial Monopole Problems}",
    reportNumber = "LEBEDEV-81-229",
    doi = "10.1016/0370-2693(82)91219-9",
    journal = "Phys. Lett. B",
    volume = "108",
    pages = "389--393",
    year = "1982"
}

@article{Albrecht:1982wi,
    author = "Albrecht, Andreas and Steinhardt, Paul J.",
    editor = "Fang, Li-Zhi and Ruffini, R.",
    title = "{Cosmology for Grand Unified Theories with Radiatively Induced Symmetry Breaking}",
    reportNumber = "UPR-0185T",
    doi = "10.1103/PhysRevLett.48.1220",
    journal = "Phys. Rev. Lett.",
    volume = "48",
    pages = "1220--1223",
    year = "1982"
}

@article{Mukhanov:1981xt,
    author = "Mukhanov, Viatcheslav F. and Chibisov, G. V.",
    title = "{Quantum Fluctuations and a Nonsingular Universe}",
    journal = "JETP Lett.",
    volume = "33",
    pages = "532--535",
    year = "1981"
}

@article{Hawking:1982cz,
    author = "Hawking, S. W.",
    title = "{The Development of Irregularities in a Single Bubble Inflationary Universe}",
    reportNumber = "Print-83-0015 (CAMBRIDGE)",
    doi = "10.1016/0370-2693(82)90373-2",
    journal = "Phys. Lett. B",
    volume = "115",
    pages = "295",
    year = "1982"
}

@article{Starobinsky:1982ee,
    author = "Starobinsky, Alexei A.",
    title = "{Dynamics of Phase Transition in the New Inflationary Universe Scenario and Generation of Perturbations}",
    doi = "10.1016/0370-2693(82)90541-X",
    journal = "Phys. Lett. B",
    volume = "117",
    pages = "175--178",
    year = "1982"
}

@article{Guth:1982ec,
    author = "Guth, Alan H. and Pi, S. Y.",
    title = "{Fluctuations in the New Inflationary Universe}",
    doi = "10.1103/PhysRevLett.49.1110",
    journal = "Phys. Rev. Lett.",
    volume = "49",
    pages = "1110--1113",
    year = "1982"
}

@article{Bardeen:1983qw,
    author = "Bardeen, James M. and Steinhardt, Paul J. and Turner, Michael S.",
    title = "{Spontaneous Creation of Almost Scale - Free Density Perturbations in an Inflationary Universe}",
    reportNumber = "UPR-0202T, EFI-83-13-CHICAGO",
    doi = "10.1103/PhysRevD.28.679",
    journal = "Phys. Rev. D",
    volume = "28",
    pages = "679",
    year = "1983"
}

@article{Planck:2018jri,
    author = "Akrami, Y. and others",
    collaboration = "Planck",
    title = "{Planck 2018 results. X. Constraints on inflation}",
    eprint = "1807.06211",
    archivePrefix = "arXiv",
    primaryClass = "astro-ph.CO",
    doi = "10.1051/0004-6361/201833887",
    journal = "Astron. Astrophys.",
    volume = "641",
    pages = "A10",
    year = "2020"
}

@article{BICEP:2021xfz,
    author = "Ade, P. A. R. and others",
    collaboration = "BICEP, Keck",
    title = "{Improved Constraints on Primordial Gravitational Waves using Planck, WMAP, and BICEP/Keck Observations through the 2018 Observing Season}",
    eprint = "2110.00483",
    archivePrefix = "arXiv",
    primaryClass = "astro-ph.CO",
    doi = "10.1103/PhysRevLett.127.151301",
    journal = "Phys. Rev. Lett.",
    volume = "127",
    number = "15",
    pages = "151301",
    year = "2021"
}

@article{DESI:2025zgx,
    author = "Abdul Karim, M. and others",
    collaboration = "DESI",
    title = "{DESI DR2 results. II. Measurements of baryon acoustic oscillations and cosmological constraints}",
    eprint = "2503.14738",
    archivePrefix = "arXiv",
    primaryClass = "astro-ph.CO",
    reportNumber = "FERMILAB-PUB-25-0169-PPD",
    doi = "10.1103/tr6y-kpc6",
    journal = "Phys. Rev. D",
    volume = "112",
    number = "8",
    pages = "083515",
    year = "2025"
}

@book{Baumann:2014nda,
    author = "Baumann, Daniel and McAllister, Liam",
    title = "{Inflation and String Theory}",
    eprint = "1404.2601",
    archivePrefix = "arXiv",
    primaryClass = "hep-th",
    doi = "10.1017/CBO9781316105733",
    isbn = "978-1-107-08969-3, 978-1-316-23718-2",
    publisher = "Cambridge University Press",
    series = "Cambridge Monographs on Mathematical Physics",
    month = "5",
    year = "2015"
}

@article{Lyth:1996im,
    author = "Lyth, David H.",
    title = "{What would we learn by detecting a gravitational wave signal in the cosmic microwave background anisotropy?}",
    eprint = "hep-ph/9606387",
    archivePrefix = "arXiv",
    reportNumber = "LANCASTER-TH-9612",
    doi = "10.1103/PhysRevLett.78.1861",
    journal = "Phys. Rev. Lett.",
    volume = "78",
    pages = "1861--1863",
    year = "1997"
}

@article{Linde:1983gd,
    author = "Linde, Andrei D.",
    title = "{Chaotic Inflation}",
    doi = "10.1016/0370-2693(83)90837-7",
    journal = "Phys. Lett. B",
    volume = "129",
    pages = "177--181",
    year = "1983"
}

@article{Freese:1990rb,
    author = "Freese, Katherine and Frieman, Joshua A. and Olinto, Angela V.",
    title = "{Natural Inflation with Pseudo - Nambu-Goldstone Bosons}",
    reportNumber = "FERMILAB-PUB-90-177-A",
    doi = "10.1103/PhysRevLett.65.3233",
    journal = "Phys. Rev. Lett.",
    volume = "65",
    pages = "3233--3236",
    year = "1990"
}

@article{Westphal:2014ana,
    author = "Westphal, Alexander",
    title = "{String cosmology {\textemdash} Large-field inflation in string theory}",
    eprint = "1409.5350",
    archivePrefix = "arXiv",
    primaryClass = "hep-th",
    reportNumber = "DESY-14-149",
    doi = "10.1142/S0217751X15300240",
    journal = "Int. J. Mod. Phys. A",
    volume = "30",
    number = "09",
    pages = "1530024",
    year = "2015"
}

@article{Cicoli:2023opf,
    author = "Cicoli, Michele and Conlon, Joseph P. and Maharana, Anshuman and Parameswaran, Susha and Quevedo, Fernando and Zavala, Ivonne",
    title = "{String cosmology: From the early universe to today}",
    eprint = "2303.04819",
    archivePrefix = "arXiv",
    primaryClass = "hep-th",
    doi = "10.1016/j.physrep.2024.01.002",
    journal = "Phys. Rept.",
    volume = "1059",
    pages = "1--155",
    year = "2024"
}

@article{Silverstein:2008sg,
    author = "Silverstein, Eva and Westphal, Alexander",
    title = "{Monodromy in the CMB: Gravity Waves and String Inflation}",
    eprint = "0803.3085",
    archivePrefix = "arXiv",
    primaryClass = "hep-th",
    reportNumber = "SU-ITP-08-07, SLAC-PUB-13183",
    doi = "10.1103/PhysRevD.78.106003",
    journal = "Phys. Rev. D",
    volume = "78",
    pages = "106003",
    year = "2008"
}

@article{Marchesano:2014mla,
    author = "Marchesano, Fernando and Shiu, Gary and Uranga, Angel M.",
    title = "{F-term Axion Monodromy Inflation}",
    eprint = "1404.3040",
    archivePrefix = "arXiv",
    primaryClass = "hep-th",
    reportNumber = "IFT-UAM-CSIC-14-032, MAD-TH-04-01",
    doi = "10.1007/JHEP09(2014)184",
    journal = "JHEP",
    volume = "09",
    pages = "184",
    year = "2014"
}

@article{Blumenhagen:2014gta,
    author = "Blumenhagen, Ralph and Plauschinn, Erik",
    title = "{Towards Universal Axion Inflation and Reheating in String Theory}",
    eprint = "1404.3542",
    archivePrefix = "arXiv",
    primaryClass = "hep-th",
    doi = "10.1016/j.physletb.2014.08.007",
    journal = "Phys. Lett. B",
    volume = "736",
    pages = "482--487",
    year = "2014"
}

@article{Hebecker:2014eua,
    author = "Hebecker, Arthur and Kraus, Sebastian C. and Witkowski, Lukas T.",
    title = "{D7-Brane Chaotic Inflation}",
    eprint = "1404.3711",
    archivePrefix = "arXiv",
    primaryClass = "hep-th",
    doi = "10.1016/j.physletb.2014.08.028",
    journal = "Phys. Lett. B",
    volume = "737",
    pages = "16--22",
    year = "2014"
}

@article{Retolaza:2015sta,
    author = "Retolaza, Ander and Uranga, Angel M. and Westphal, Alexander",
    title = "{Bifid Throats for Axion Monodromy Inflation}",
    eprint = "1504.02103",
    archivePrefix = "arXiv",
    primaryClass = "hep-th",
    reportNumber = "IFT-UAM-CSIC-15-030, FTUAM-15-9, DESY-15-048",
    doi = "10.1007/JHEP07(2015)099",
    journal = "JHEP",
    volume = "07",
    pages = "099",
    year = "2015"
}

@article{Buchmuller:2015oma,
    author = "Buchmuller, Wilfried and Dudas, Emilian and Heurtier, Lucien and Westphal, Alexander and Wieck, Clemens and Winkler, Martin Wolfgang",
    title = "{Challenges for Large-Field Inflation and Moduli Stabilization}",
    eprint = "1501.05812",
    archivePrefix = "arXiv",
    primaryClass = "hep-th",
    reportNumber = "DESY-15-014, CPHT-RR002.0115",
    doi = "10.1007/JHEP04(2015)058",
    journal = "JHEP",
    volume = "04",
    pages = "058",
    year = "2015"
}

@article{Pajer:2024ckd,
    author = "Pajer, Enrico and Wang, Dong-Gang and Zhang, Bowei",
    title = "{The UV sensitivity of axion monodromy inflation}",
    eprint = "2412.05762",
    archivePrefix = "arXiv",
    primaryClass = "hep-th",
    doi = "10.21468/SciPostPhys.20.4.097",
    journal = "SciPost Phys.",
    volume = "20",
    number = "4",
    pages = "097",
    year = "2026"
}

@article{AtacamaCosmologyTelescope:2025blo,
    author = "Louis, Thibaut and others",
    collaboration = "Atacama Cosmology Telescope",
    title = "{The Atacama Cosmology Telescope: DR6 power spectra, likelihoods and {\ensuremath{\Lambda}}CDM parameters}",
    eprint = "2503.14452",
    archivePrefix = "arXiv",
    primaryClass = "astro-ph.CO",
    reportNumber = "FERMILAB-PUB-25-0071-PPD",
    doi = "10.1088/1475-7516/2025/11/062",
    journal = "JCAP",
    volume = "11",
    pages = "062",
    year = "2025"
}

@article{Hebecker:2018yxs,
    author = "Hebecker, Arthur and Leonhardt, Sascha and Moritz, Jakob and Westphal, Alexander",
    title = "{Thraxions: Ultralight Throat Axions}",
    eprint = "1812.03999",
    archivePrefix = "arXiv",
    primaryClass = "hep-th",
    reportNumber = "DESY 18-212, DESY-18-212",
    doi = "10.1007/JHEP04(2019)158",
    journal = "JHEP",
    volume = "04",
    pages = "158",
    year = "2019"
}

@article{Carta:2020ohw,
    author = "Carta, Federico and Moritz, Jakob and Westphal, Alexander",
    title = "{A landscape of orientifold vacua}",
    eprint = "2003.04902",
    archivePrefix = "arXiv",
    primaryClass = "hep-th",
    reportNumber = "DESY-20-046",
    doi = "10.1007/JHEP05(2020)107",
    journal = "JHEP",
    volume = "05",
    pages = "107",
    year = "2020"
}

@article{Carta:2021uwv,
    author = "Carta, Federico and Mininno, Alessandro and Righi, Nicole and Westphal, Alexander",
    title = "{Thraxions: towards full string models}",
    eprint = "2110.02963",
    archivePrefix = "arXiv",
    primaryClass = "hep-th",
    reportNumber = "IFT-UAM/CSIC-21-106, ZMP-HH/21-18, DESY-21-152",
    doi = "10.1007/JHEP01(2022)082",
    journal = "JHEP",
    volume = "01",
    pages = "082",
    year = "2022"
}

@article{AtacamaCosmologyTelescope:2025nti,
    author = "Calabrese, Erminia and others",
    collaboration = "Atacama Cosmology Telescope",
    title = "{The Atacama Cosmology Telescope: DR6 constraints on extended cosmological models}",
    eprint = "2503.14454",
    archivePrefix = "arXiv",
    primaryClass = "astro-ph.CO",
    reportNumber = "FERMILAB-PUB-25-0157-PPD",
    doi = "10.1088/1475-7516/2025/11/063",
    journal = "JCAP",
    volume = "11",
    pages = "063",
    year = "2025"
}

@article{Burgess:2005jx,
    author = "Burgess, C. P. and Escoda, C. and Quevedo, F.",
    title = "{Nonrenormalization of flux superpotentials in string theory}",
    eprint = "hep-th/0510213",
    archivePrefix = "arXiv",
    reportNumber = "DAMTP-2005-82",
    doi = "10.1088/1126-6708/2006/06/044",
    journal = "JHEP",
    volume = "06",
    pages = "044",
    year = "2006"
}

@article{Gukov:1999ya,
    author = "Gukov, Sergei and Vafa, Cumrun and Witten, Edward",
    title = "{CFT's from Calabi-Yau four folds}",
    eprint = "hep-th/9906070",
    archivePrefix = "arXiv",
    reportNumber = "HUTP-99-A034, IASSNS-HEP-99-52, PUPT-1864",
    doi = "10.1016/S0550-3213(00)00373-4",
    journal = "Nucl. Phys. B",
    volume = "584",
    pages = "69--108",
    year = "2000",
    note = "[Erratum: Nucl.Phys.B 608, 477--478 (2001)]"
}

@article{Cicoli:2021gss,
    author = "Cicoli, Michele and Guidetti, Veronica and Righi, Nicole and Westphal, Alexander",
    title = "{Fuzzy Dark Matter candidates from string theory}",
    eprint = "2110.02964",
    archivePrefix = "arXiv",
    primaryClass = "hep-th",
    reportNumber = "DESY-21-153",
    doi = "10.1007/JHEP05(2022)107",
    journal = "JHEP",
    volume = "05",
    pages = "107",
    year = "2022"
}

@article{Kachru:2003sx,
    author = "Kachru, Shamit and Kallosh, Renata and Linde, Andrei D. and Maldacena, Juan Martin and McAllister, Liam P. and Trivedi, Sandip P.",
    title = "{Towards inflation in string theory}",
    eprint = "hep-th/0308055",
    archivePrefix = "arXiv",
    reportNumber = "SLAC-PUB-9669, SU-ITP-03-18, TIFR-TH-03-06",
    doi = "10.1088/1475-7516/2003/10/013",
    journal = "JCAP",
    volume = "10",
    pages = "013",
    year = "2003"
}

@book{Polchinski:1998rq,
    author = "Polchinski, J.",
    title = "{String theory. Vol. 1: An introduction to the bosonic string}",
    doi = "10.1017/CBO9780511816079",
    isbn = "978-0-511-25227-3, 978-0-521-67227-6, 978-0-521-63303-1",
    publisher = "Cambridge University Press",
    series = "Cambridge Monographs on Mathematical Physics",
    month = "12",
    year = "2007"
}

@book{Polchinski:1998rr,
    author = "Polchinski, J.",
    title = "{String theory. Vol. 2: Superstring theory and beyond}",
    doi = "10.1017/CBO9780511618123",
    isbn = "978-0-511-25228-0, 978-0-521-63304-8, 978-0-521-67228-3",
    publisher = "Cambridge University Press",
    series = "Cambridge Monographs on Mathematical Physics",
    month = "12",
    year = "2007"
}

@article{Conlon:2011qp,
    author = "Conlon, Joseph P.",
    title = "{Brane-Antibrane Backreaction in Axion Monodromy Inflation}",
    eprint = "1110.6454",
    archivePrefix = "arXiv",
    primaryClass = "hep-th",
    doi = "10.1088/1475-7516/2012/01/033",
    journal = "JCAP",
    volume = "01",
    pages = "033",
    year = "2012"
}

@article{Crino:2020qwk,
    author = "Crin{\`o}, Chiara and Quevedo, Fernando and Valandro, Roberto",
    title = "{On de Sitter String Vacua from Anti-D3-Branes in the Large Volume Scenario}",
    eprint = "2010.15903",
    archivePrefix = "arXiv",
    primaryClass = "hep-th",
    doi = "10.1007/JHEP03(2021)258",
    journal = "JHEP",
    volume = "03",
    pages = "258",
    year = "2021"
}

@article{Gallego:2017dvd,
    author = "Gallego, Diego and Marsh, M. C. David and Vercnocke, Bert and Wrase, Timm",
    title = "{A New Class of de Sitter Vacua in Type IIB Large Volume Compactifications}",
    eprint = "1707.01095",
    archivePrefix = "arXiv",
    primaryClass = "hep-th",
    doi = "10.1007/JHEP10(2017)193",
    journal = "JHEP",
    volume = "10",
    pages = "193",
    year = "2017"
}

@article{Burgess:2003ic,
    author = "Burgess, C. P. and Kallosh, R. and Quevedo, F.",
    title = "{De Sitter string vacua from supersymmetric D terms}",
    eprint = "hep-th/0309187",
    archivePrefix = "arXiv",
    reportNumber = "NSF-KITP-03-81, DAMTP-2003-90, MCGILL-03-21, SU-ITP-03-26",
    doi = "10.1088/1126-6708/2003/10/056",
    journal = "JHEP",
    volume = "10",
    pages = "056",
    year = "2003"
}

@article{Linde:1982uu,
    author = "Linde, Andrei D.",
    title = "{Scalar Field Fluctuations in Expanding Universe and the New Inflationary Universe Scenario}",
    reportNumber = "Print-82-0555 (LEBEDEV INST)",
    doi = "10.1016/0370-2693(82)90293-3",
    journal = "Phys. Lett. B",
    volume = "116",
    pages = "335--339",
    year = "1982"
}

@article{Starobinsky:1986fx,
    author = "Starobinsky, Alexei A.",
    title = "{STOCHASTIC DE SITTER (INFLATIONARY) STAGE IN THE EARLY UNIVERSE}",
    doi = "10.1007/3-540-16452-9_6",
    journal = "Lect. Notes Phys.",
    volume = "246",
    pages = "107--126",
    year = "1986"
}

@article{Hardwick:2017fjo,
    author = "Hardwick, Robert J. and Vennin, Vincent and Byrnes, Christian T. and Torrado, Jes{\'u}s and Wands, David",
    title = "{The stochastic spectator}",
    eprint = "1701.06473",
    archivePrefix = "arXiv",
    primaryClass = "astro-ph.CO",
    doi = "10.1088/1475-7516/2017/10/018",
    journal = "JCAP",
    volume = "10",
    pages = "018",
    year = "2017"
}

@article{Planck:2018vyg,
    author = "Aghanim, N. and others",
    collaboration = "Planck",
    title = "{Planck 2018 results. VI. Cosmological parameters}",
    eprint = "1807.06209",
    archivePrefix = "arXiv",
    primaryClass = "astro-ph.CO",
    doi = "10.1051/0004-6361/201833910",
    journal = "Astron. Astrophys.",
    volume = "641",
    pages = "A6",
    year = "2020",
    note = "[Erratum: Astron.Astrophys. 652, C4 (2021)]"
}

@article{SPT-3G:2025bzu,
    author = "Camphuis, E. and others",
    collaboration = "SPT-3G",
    title = "{SPT-3G D1: CMB temperature and polarization power spectra and cosmology from 2019 and 2020 observations of the SPT-3G main field}",
    eprint = "2506.20707",
    archivePrefix = "arXiv",
    primaryClass = "astro-ph.CO",
    reportNumber = "FERMILAB-PUB-25-0144-PPD",
    doi = "10.1103/7wt3-9v2y",
    journal = "Phys. Rev. D",
    volume = "113",
    number = "8",
    pages = "083504",
    year = "2026"
}

@article{Ferreira:2025lrd,
    author = "Ferreira, Elisa G. M. and McDonough, Evan and Balkenhol, Lennart and Kallosh, Renata and Knox, Lloyd and Linde, Andrei",
    title = "{BAO-CMB tension and implications for inflation}",
    eprint = "2507.12459",
    archivePrefix = "arXiv",
    primaryClass = "astro-ph.CO",
    doi = "10.1103/lq71-b84v",
    journal = "Phys. Rev. D",
    volume = "113",
    number = "4",
    pages = "043524",
    year = "2026"
}

@article{Balkenhol:2025wms,
    author = "Balkenhol, L. and others",
    title = "{Inflation at the End of 2025: Constraints on $r$ and $n_s$ Using the Latest CMB and BAO Data}",
    eprint = "2512.10613",
    archivePrefix = "arXiv",
    primaryClass = "astro-ph.CO",
    doi = "10.33232/001c.164435",
    month = "12",
    year = "2025"
}

@article{McAllister:2016vzi,
    author = "McAllister, Liam and Schwaller, Pedro and Servant, Geraldine and Stout, John and Westphal, Alexander",
    title = "{Runaway Relaxion Monodromy}",
    eprint = "1610.05320",
    archivePrefix = "arXiv",
    primaryClass = "hep-th",
    reportNumber = "DESY-16-159, MITP-16-108",
    doi = "10.1007/JHEP02(2018)124",
    journal = "JHEP",
    volume = "02",
    pages = "124",
    year = "2018"
}

\end{document}